\documentclass[11pt,a4paper]{article}
\usepackage[T1]{fontenc}
\usepackage[utf8]{inputenc}
\usepackage[UKenglish]{babel}
\usepackage{lmodern,amsmath,amssymb,amsthm,mathtools}
\usepackage[margin=25mm]{geometry}
\usepackage[dvipsnames]{xcolor}
\usepackage{array,booktabs,needspace,enumitem}
\usepackage[colorlinks=true,linkcolor=blue,citecolor=blue,urlcolor=blue]{hyperref}
\usepackage{microtype}

\newtheorem{theorem}{Theorem}[section]
\newtheorem{proposition}[theorem]{Proposition}
\newtheorem{lemma}[theorem]{Lemma}
\newtheorem{corollary}[theorem]{Corollary}
\theoremstyle{definition}

\newtheorem{remark}[theorem]{Remark}
\newtheorem{example}[theorem]{Example}
\theoremstyle{plain}
\newtheorem{mainthm}{Theorem}

\numberwithin{equation}{section}

\newcommand*{\pd}
[2]{\mathchoice{\frac{\partial#1}{\partial#2}}
  {\partial#1/\partial#2}{\partial#1/\partial#2}
  {\partial#1/\partial#2}}
\newcommand*{\fd}
[2]{\mathchoice{\frac{\delta#1}{\delta#2}}
  {\delta #1/\delta#2}{\delta#1/\delta#2}{\delta#1/\delta#2}}
\newcommand{\ddx}[1]{\partial_x^{#1}}

\newcommand{\cD}{\mathcal{D}}
\newcommand{\Dx}{\partial_x}
\newcommand{\Dy}{\partial_y}

\newcommand{\tpsi}{\tilde\psi}

\allowdisplaybreaks[3]
\hypersetup{pdftitle={Hamiltonian operators of the first and higher orders: compatibility and reciprocal invariance}}

\providecommand{\cprime}{$'$}
\begin{document}

\title{Hamiltonian operators of the first and higher orders:\\
  compatibility and reciprocal invariance}
\author{Paolo Lorenzoni$^{1}$ \and
  Stanislav Opanasenko$^{2}$ \and Raffaele Vitolo$^{3}$}
\maketitle
\begin{center}\small
  $^{1}$Department of Mathematics and Applications, University of Milano
  Bicocca, Via Roberto Cozzi 55, 20125 Milano, Italy,\\
  and INFN Sezione di Milano-Bicocca\\
  \texttt{paolo.lorenzoni@unimib.it}\\[3pt]
  $^{2}$Institute of Mathematics of NAS of Ukra\"\i{}ne, 3 Tereshchenkivska
  Str., 01024 Kyiv, Ukra\"\i{}ne\\
  \texttt{stanislav.opanasenko@le.infn.it}\\[3pt]
  $^{3}$Dipartimento di Matematica e Fisica ``E. De Giorgi'', Universit\`a
  del Salento,\\
  via per Arnesano, 73100 Lecce, Italy, and INFN Sezione di Lecce\\
  \texttt{raffaele.vitolo@unisalento.it}
\end{center}

\begin{abstract}
  We study the compatibility of a first-order Hamiltonian operator of
  Ferapontov type with a homogeneous Hamiltonian operator of order two or
  three in Doyle--Pot\"emin form. We first prove that the variational
  Schouten bracket of weakly nonlocal bivectors transforms as a trivector
  under Miura-reciprocal transformations, and we show that a reciprocal
  transformation maps an operator of Ferapontov type into an operator of
  the same type when its density is conserved by the flows of the tails.
  As a consequence, compatible pairs are preserved by projective reciprocal
  transformations, which motivates the study of the problem in
  projectively invariant terms. In the
  second-order case we derive the compatibility conditions and a structure
  formula for the metric; in the third-order case we show that one of the
  known conditions is redundant and another is independent. Finally, we
  interpret the conditions in terms of projective geometry, prove that all
  the geometric data are mapped into data of the same nature by projective
  reciprocal transformations, and compare the two cases.
\end{abstract}


\tableofcontents

\section{Introduction}
\label{sec:introduction}

Bi-Hamiltonian structures are one of the most effective tools for the
construction and the study of integrable hierarchies of partial differential
equations. If $A_1$ and $A_2$ are two compatible Hamiltonian operators,
\emph{i.e.} every linear combination $\lambda A_1+\mu A_2$ is again a
Hamiltonian operator, then Magri's theorem~\cite{Magri:SMInHEq} provides, under
suitable cohomological assumptions, an infinite sequence of conserved
quantities in involution with respect to both Poisson brackets, obtained by
solving the recursion relations
\begin{equation*}
  A_1\left(\fd{H_{n+1}}{u}\right) = A_2\left(\fd{H_n}{u}\right).
\end{equation*}

Many of the bi-Hamiltonian pairs that appeared in the early days of the theory
of integrable systems are built from \emph{homogeneous} operators, in the sense
of Dubrovin and Novikov~\cite{DubrovinNovikov:PBHT}: the coefficients of such
operators are homogeneous with respect to the number of $x$-derivatives. A
particularly rich class of examples is given by the pairs of
\emph{KdV-type}~\cite{LorenzoniSavoldiVitolo2018}
\begin{equation*}
  A_1 = P_1 + R_k,\qquad A_2 = Q_1,
\end{equation*}
where $P_1$, $Q_1$ are homogeneous first-order operators, $R_k$ is a
homogeneous operator of order $k$, and all operators are mutually
compatible. Equations of this type include the KdV, AKNS, Kaup--Broer,
dispersive water waves and Harry Dym equations; pairs of homogeneous
operators of the first and third orders also occur in the bi-Hamiltonian
description of the WDVV equations.

Pairs of operators of different orders
also arise in the study of integrable couplings and of their bi-Hamiltonian
structures, see \emph{e.g.}~\cite{ZongWangZhang2026}. New examples of
operators to which our results apply continue to emerge in the literature.
For instance, the bi-Hamiltonian pair of the isospectral C-KdV integrable
couplings in~\cite{ZongWangZhang2026} consists of a first-order operator and
of the sum of a first-order operator and a second-order operator with
constant coefficients, and the three operators are mutually compatible, as
one can check by a computer algebra calculation with the software tools
of~\cite{m.20:_weakl_poiss}.

It is then natural to
ask for a systematic description of the conditions under which a first-order
homogeneous operator is compatible with a homogeneous operator of higher
order. Second-order operators with constant coefficients,
$R^{ij}=\eta^{ij}\ddx{2}$, were considered in~\cite{LorenzoniVitolo2024},
where cyclic Frobenius algebras appear, and the case of a third-order operator
was studied in~\cite{LorenzoniVitolo2023,LorenzoniOpanasenkoVitolo2026}.
In particular, most of the work on the compatibility conditions between a
third-order operator and a first-order operator of Ferapontov type was done
in~\cite{LorenzoniOpanasenkoVitolo2026}, where a complete set of necessary
and sufficient conditions was computed; in the present paper we reduce these
conditions to a minimal set and study their geometric meaning.
The compatibility of local first-order operators with third-order operators
with constant coefficients, $R^{ij}=f^{ij}\ddx{3}$, was considered
in~\cite{bolsinov:_applic_nijen_iii,konyaev:_geomet_poiss}.

In this paper we consider a first-order homogeneous Hamiltonian operator $P$
of Ferapontov type~\cite{ferapontov91:_nloc_hamil,F95:_nl_ho,CLV19,LorenzoniVitolo2020},
\begin{equation}\label{eq:P-intro}
  P^{ij}=g^{ij}\ddx{} + \Gamma^{ij}_s u^s_x
  + c^{\alpha\beta}w^i_{\alpha s}u^s_x\ddx{-1}w^j_{\beta t}u^t_x,
  \qquad \alpha,\beta=1,\ldots,m,
\end{equation}
and a homogeneous Hamiltonian operator $R$ of order two or three. By the
classical results of Doyle and Pot\"emin~\cite{doyle93:_differ_poiss,potemin86:_poiss,potemin97:_poiss}, in the non-degenerate case $R$ can be
brought to the canonical forms
\begin{equation*}
  R^{ij}=\ddx{}\eta^{ij}\ddx{},\qquad
  R^{ij}=\ddx{}\big(f^{ij}\ddx{}+c^{ij}_ku^k_x\big)\ddx{},
\end{equation*}
respectively. In the first case $\eta^{ij}$ is skew-symmetric and
$\eta_{ij}=(\eta^{ij})^{-1}$ depends linearly on the dependent variables; in
the second case $f_{ij}=(f^{ij})^{-1}$ is a Monge metric, \emph{i.e.} a
quadratic polynomial in the dependent variables with
$f_{ij,k}+f_{jk,i}+f_{ki,j}=0$.

The geometry of these operators is intrinsically projective. The canonical
forms are preserved not only by affine transformations of the dependent
variables, but also by projective reciprocal
transformations~\cite{vergallo22:_projec_hamil,FPV14,lorenzoni23:_miura_poiss}.

Let $\mathbb{P}^n=\mathbb{P}(\mathbb{R}^{n+1})$ be the projective space
whose affine coordinates are the dependent variables~$(u^i)$. The
coefficients of $\eta_{ij}$ define an alternating three-form on~$\mathbb{R}^{n+1}$, which defines a linear line congruence of~$\mathbb{P}^n$~\cite{DePoiFaenziMezzettiRanestad2017,vergallo22:_projec_hamil}, while a Monge metric is the
same as a quadratic line complex of
$\mathbb{P}^n$~\cite{FPV14,FPV16}; both are subvarieties of the Grassmannian
of lines, in the Pl\"ucker embedding. The first-order systems of
conservation laws that are Hamiltonian with respect to~$R$ are described by
constant tensors on the same vector space~$\mathbb{R}^{n+1}$: two-forms,
\emph{i.e.} linear line complexes, in the second-order
case~\cite{vergallo22:_projec_hamil}, and linear forms subject to linear
constraints in the third-order case~\cite{FPV17:_system_cl,LorenzoniOpanasenkoVitolo2026}.

All these objects are acted upon linearly by~$\mathrm{GL}(n+1)$, and this is the
point of view adopted in the paper: the geometric data of the operators,
and of the compatible pairs, are constant tensors on~$\mathbb{R}^{n+1}$
(forms of degree one, two and three, and quadratic forms), the dependent
variables enter only through the vector~$e$ of homogeneous
coordinates of the point~$u$ and through Pl\"ucker vectors~$e\wedge e'$, and projective
reciprocal transformations act through $\mathrm{GL}(n+1)$. Statements and proofs
are therefore pure multilinear algebra, while the language of line
geometry (points, lines, linear and quadratic line complexes, linear
congruences, systems of quadrics) provides their interpretation, according
to the dictionary in Table~\ref{tab:dictionary}.

\begin{table}[ht]
\centering
\small
\renewcommand{\arraystretch}{1.25}
\begin{tabular}{>{\raggedright\arraybackslash}p{0.45\textwidth}|>{\raggedright\arraybackslash}p{0.42\textwidth}}
  tensor on $\mathbb{R}^{n+1}$ & projective object\\
  \hline
  vector $e$, up to scale & point of $\mathbb{P}^n$\\
  decomposable bivector $p=e\wedge e'$ & line of $\mathbb{P}^n$ (Pl\"ucker vector)\\
  one-form $z\in(\mathbb{R}^{n+1})^*$ & hyperplane $\{z=0\}$\\
  two-form $\mathcal{A}\in\wedge^2(\mathbb{R}^{n+1})^*$ & linear line complex $\{p\mid\mathcal{A}(p)=0\}$\\
  three-form $\omega\in\wedge^3(\mathbb{R}^{n+1})^*$ & linear line congruence $\{p\mid i_p\omega=0\}$\\
  quadratic form on $\wedge^2\mathbb{R}^{n+1}$, modulo the Pl\"ucker quadrics & quadratic line complex\\
  symmetric bilinear forms on $\mathbb{R}^{n+1}$ & linear system of quadrics\\
  $L\in \mathrm{GL}(n+1)$, acting by $L_*$ & projective transformation
\end{tabular}
\caption{Dictionary between multilinear algebra on $\mathbb{R}^{n+1}$ and
line geometry of $\mathbb{P}^n=\mathbb{P}(\mathbb{R}^{n+1})$; $L_*$ denotes
the action on forms, $(L_*\mu)(x_1,\ldots)=\mu(L^{-1}x_1,\ldots)$.}
\label{tab:dictionary}
\end{table}

Since projective reciprocal
transformations do not preserve locality, it is natural to allow for a
nonlocal first-order operator, which motivates our choice of operators of
Ferapontov type. It was known that weakly nonlocal operators of
localizable shape preserve their shape under reciprocal
transformations~\cite{FerapontovPavlov2003} (see
also~\cite{lorenzoni23:_miura_poiss}). The invariance of the class of
operators of Ferapontov type with arbitrary tails is new: we show that it is
preserved by every reciprocal transformation whose density $B$ is conserved
by the flows of the tails (Theorem~\ref{thm:C}). For projective reciprocal
transformations this amounts to requiring that the tails are fluxes of
systems of conservation laws, and this is the case for all the first-order
operators compatible with $R$; hence the class of compatible pairs is itself
invariant (Theorem~\ref{thm:D}). This is why Theorems~\ref{thm:C}
and~\ref{thm:D} play a central role in our approach.

Our aim is threefold: to reduce the compatibility conditions to a minimal
set, to prove that the class of compatible pairs is invariant under
projective reciprocal transformations, and to understand the geometric
meaning of the conditions. Our main results are summarised in the
following four theorems. In Theorems~\ref{thm:A} and~\ref{thm:B}, $P$ is
the Hamiltonian operator~\eqref{eq:P-intro}, with $\det(g^{ij})\neq0$ and
$\det(c^{\alpha\beta})\neq0$, and by a \emph{Hamiltonian flux} of $R$ we
mean a vector function $V(u)$ such that the system of conservation laws
$u_t=\partial_x V$ is Hamiltonian with respect to $R$.

\begin{mainthm}[$R$ of order two]\label{thm:A}
  Let $R=\ddx{}\eta^{ij}\ddx{}$ be a second-order Hamiltonian operator in
  Doyle--Pot\"emin form. Then $P$ and $R$ are compatible if and only if
  \begin{enumerate}
  \item the tails are total derivatives, $w^i_{\alpha s}u^s_x=\Dx
    W^i_\alpha$, of Hamiltonian fluxes $W_\alpha$ of $R$;
  \item there is a matrix $r^{ij}(u)$, each of whose columns is a
    Hamiltonian flux of $R$, such that
    \[
      g^{ij}=r^{ij}+r^{ji}-c^{\alpha\beta}W^i_\alpha W^j_\beta,\qquad
      \Gamma^{ij}_k=r^{ij}_{,k}-c^{\alpha\beta}W^i_{\alpha,k}W^j_\beta ;
    \]
  \item the algebraic condition~\eqref{eq:26} holds:
    $\Gamma^{ij}_{k}\eta^{kp}+\Gamma^{jp}_{k}\eta^{ki}+\Gamma^{pi}_{k}\eta^{kj}
    =\eta^{ij}_{,k}g^{kp}+\eta^{jp}_{,k}g^{ki}+\eta^{pi}_{,k}g^{kj}$.
  \end{enumerate}
  The Hamiltonian fluxes of $R$ are $V^i=\eta^{ik}(A_{kh}u^h+B_k)$ with
  constant $A_{kh}=-A_{hk}$, $B_k$~\cite{vergallo22:_projec_hamil}, so that
  conditions~1--3 are a finite system of polynomial equations for constants;
  condition~3 is independent of conditions~1 and~2. If $P$ and $R$ are
  compatible, then $\eta_{ai}\eta_{bj}g^{ij}$ is a Monge metric, given by a
  quadratic line complex built from the three-form of $R$ and from the
  linear line complexes of the fluxes. In the conditions obtained by direct
  computation, the only one containing second derivatives of $g$ can be
  replaced by the commutativity of the matrices $(\Gamma^{ij}_k)_{i,k}$,
  which is automatic when the affinor $\eta^{ik}g_{kj}$ is non-derogatory.
\end{mainthm}

\begin{mainthm}[$R$ of order three]\label{thm:B}
  Let $R=\ddx{}\big(f^{ij}\ddx{}+c^{ij}_ku^k_x\big)\ddx{}$ be a third-order
  Hamiltonian operator in Doyle--Pot\"emin form. Then $P$ and $R$ are
  compatible if and only if
  \begin{enumerate}
  \item the tails are total derivatives, $w^i_{\alpha s}u^s_x=\Dx
    W^i_\alpha$, of Hamiltonian fluxes $W_\alpha$ of $R$;
  \item there is a matrix $r^{ij}(u)$, each of whose columns is a
    Hamiltonian flux of $R$, such that
    \[
      g^{ij}=r^{ij}+r^{ji}-c^{\alpha\beta}W^i_\alpha W^j_\beta,\qquad
      \Gamma^{ij}_k=r^{ij}_{,k}-c^{\alpha\beta}W^i_{\alpha,k}W^j_\beta ;
    \]
  \item the algebraic condition~\eqref{eq:L17b} holds:
    $(\Gamma^{ij}_k-\Gamma^{ji}_k)f^{kp}+(\Gamma^{pj}_k-\Gamma^{jp}_k)f^{ki}
    +(c^{pi}_kg^{kj}-c^{pj}_kg^{ki})+(c^{ip}_kg^{kj}-c^{ij}_kg^{kp})=0$.
  \end{enumerate}
  Condition~3 is independent of conditions~1 and~2, while the last
  condition of~\cite{LorenzoniOpanasenkoVitolo2026}, \eqref{eq:L17d}, is a
  consequence of the others. Given conditions~1 and~2, condition~3 means
  that the Christoffel symbols, with indices lowered by the Monge metric
  $f_{ij}$, are a totally symmetric tensor up to an explicit correction.
\end{mainthm}

\begin{mainthm}[reciprocal transformations of operators of Ferapontov
  type]\label{thm:C}
  Let $P$ be a Hamiltonian operator of Ferapontov type~\eqref{eq:P-intro},
  and let $\mathrm dy=B\,\mathrm{d}x $, $\tilde u=Q(u)$ be a reciprocal transformation, with
  $B(u)\neq0$ and $\det(\partial Q^i/\partial u^j)\neq0$. If $B$ is a density
  of conservation laws for each of the flows $u_t=w_{\alpha s}(u)u^s_x$
  defined by the tails, then the transformed operator is again a
  Hamiltonian operator of Ferapontov type. In particular, if the tails are
  in conservation form, $w_{\alpha s}u^s_x=\Dx W_\alpha$ with
  $W_\alpha=W_\alpha(u)$, this holds for every projective reciprocal
  transformation.
\end{mainthm}

\begin{mainthm}[projective invariance of compatible pairs]\label{thm:D}
  Let $(P,R)$ be a compatible pair as in Theorem~\ref{thm:A}
  or~\ref{thm:B} (in particular, by condition~1, the tails of $P$ are in
  conservation form), and let
  \[
    \mathrm dy=a^0\,\mathrm{d}x ,\qquad \tilde u^i=\frac{a^i}{a^0},\qquad
    a^I=a^I_ju^j+a^I_0,\quad \det(a^I_J)\neq0,
  \]
  be a projective reciprocal transformation. Then the transformed operators
  $(\tilde P,\tilde R)$ are again a compatible pair of the same type: $\tilde
  R$ is in Doyle--Pot\"emin form, and $\tilde P$ is of Ferapontov type, with
  explicit tails, namely the transformed tails of $P$ and two new ones.
  Consequently, the geometric data of the pair (the three-form of $R$, or
  the two-forms of its coframe; the linear forms of the Hamiltonian fluxes;
  the quadratic forms describing the metric of $P$) are mapped into data of
  the same nature for $(\tilde P,\tilde R)$.
\end{mainthm}

The paper is organised as follows. After the preliminaries
(Section~\ref{sec:preliminaries}), in Section~\ref{part:recip} we prove that
the Schouten bracket of two weakly nonlocal bivectors transforms as a
trivector under Miura-reciprocal transformations, provided the transformed
bivectors are again weakly nonlocal (Theorem~\ref{sr:thm:main}). The proof
is based on the classical relation between the Schouten bracket and the
Jacobi identity for the Poisson brackets of functionals, which are invariant
under changes of coordinates; to make it rigorous for weakly nonlocal
operators we evaluate all expressions on compactly supported functions, with
a symmetric realization of $\partial_x^{-1}$. The result was known for
localisable multivectors under reciprocal transformations~\cite{LiuZhang2011},
and the coordinate change formula for variational multivectors (and hence
Hamiltonian operators and the Schouten bracket) was stated
in~\cite[Remark~2.6]{lorenzoni23:_miura_poiss}. In the same Section we prove
Theorem~\ref{thm:C} (Theorem~\ref{sr:prop:general} and
Corollary~\ref{sr:cor:projFer}).

Theorem~\ref{thm:A} is proved in Section~\ref{part:second}, starting
from the direct computation of $[P,R]$ (Theorem~\ref{th:allcond}): see
Theorems~\ref{th:structure}, \ref{th:compcond_integrated}
and~\ref{th:replacement}, Lemma~\ref{lem:G26} and
Example~\ref{prop:independence}; Example~\ref{ex:projective} shows that
the two sides of~\eqref{eq:26} need not vanish separately.
Theorem~\ref{thm:B} is proved in
Section~\ref{part:third}, starting from the conditions
of~\cite{LorenzoniOpanasenkoVitolo2026}: see Theorems~\ref{th:L-structure}
and~\ref{t3:th:direct}, Lemma~\ref{t3:lem:sigma} and
Example~\ref{t3:prop:17b}.

Theorem~\ref{thm:D} is proved in
Subsection~\ref{sr:sec:ferapontov} (Theorem~\ref{sr:thm:ferapontov}). In
Section~\ref{part:geometry} we give the geometric interpretation of the
results (Theorem~\ref{th:quadratic-complex}), we explain why the geometric
data are mapped into data of the same nature by projective reciprocal
transformations, and we compare the projective-geometric objects of the two
cases (Subsection~\ref{sec:proj-covariance} and Table~\ref{tab:comparison}).

\section{Preliminaries}
\label{sec:preliminaries}

\subsection{First-order Hamiltonian operators of Ferapontov type}
\label{sec:first-order-hamilt}

In this Subsection we fix the notation for the first-order operators and
recall the conditions under which they are Hamiltonian. These conditions are used throughout the paper.

Throughout the paper, $u^i=u^i(t,x)$, $i=1,\ldots,n$, are the dependent
variables, and a comma denotes partial derivatives with respect to them,
\emph{e.g.} $g^{ij}_{,k}=\pd{g^{ij}}{u^k}$.

The operator~\eqref{eq:P-intro}, a nonlocal generalisation of a
Dubrovin--Novikov Hamiltonian operator, was introduced by Ferapontov in~\cite{F95:_nl_ho}; for the computation of
Schouten brackets of operators of this type see~\cite{CLV19,LorenzoniVitolo2020}.
We always assume the
non-degeneracy conditions $\det (g^{ij})\neq 0$ and $\det(c^{\alpha\beta})\neq
0$. The last summand is the \emph{nonlocal tail} of $P$; when it is
absent ($m=0$), $P$ is a local operator of Dubrovin--Novikov type. The operator~$P$ is Hamiltonian if and only if the following conditions are
fulfilled:
\begin{subequations}\label{eq:172}
  \begin{gather}
    \label{eq:2}
    g^{ij}=g^{ji},
    \quad
    g^{ij}_{,k} = \Gamma^{ij}_k + \Gamma^{ji}_k,
    \quad
    g^{is}\Gamma^{jk}_s = g^{js}\Gamma^{ik}_s,
    \\
    g^{is}w^j_{\alpha s} = g^{js}w^i_{\alpha s},\label{eq:185}
    \\
    \nabla_k w^i_{\alpha j} = \nabla_j w^i_{\alpha k},\label{eq:187}
    \\
    [w_\alpha,w_\beta] = 0,\label{eq:191}
    \\
    c^{\alpha\beta}=c^{\beta\alpha},\label{eq:191.5}
    \\
    R^{ij}_{kl} = c^{\alpha\beta}\Big( w^i_{\alpha l}w^j_{\beta k} - w^i_{\alpha k}w^j_{\beta l}\Big),\label{eq:20}
  \end{gather}
\end{subequations}
where $w_\alpha=(w^i_{\alpha j})$ is the matrix of the $\alpha$-th tail,
$[w_\alpha,w_\beta]^i_j=w^i_{\alpha k}w^k_{\beta j}-w^i_{\beta k}w^k_{\alpha j}$, $\nabla$ is the
Levi-Civita connection of the metric $g$ and $R^{ij}_{kl}$ is its curvature
tensor with one index raised by means of $g$ (see below).

The tails define the flows
$u^i_t=w^i_{\alpha j}u^j_x$. Geometrically, flows are generalized
(evolutionary) vector fields on the jet
space~\cite{KrasilshchikVinogradov:SCLDEqMP}, and two flows commute if and
only if their Jacobi bracket vanishes. For systems of conservation laws
$u_t=\partial_xV(u)$ and $u_\tau=\partial_xU(u)$, with velocity matrices
$V'=(V^i_{,j})$ and $U'=(U^i_{,j})$, the Jacobi bracket is
\begin{equation*}
  \ell_{\partial_xU}(\partial_xV)-\ell_{\partial_xV}(\partial_xU)
  =\partial_x\big((U^i_{,k}V^k_{,j}-V^i_{,k}U^k_{,j})u^j_x\big),
\end{equation*}
so that the two flows commute if and only if the matrices $U'$ and $V'$
commute. In particular, when the tails are in conservation form,
$w^i_{\alpha j}u^j_x=\partial_xW^i_\alpha$, condition~\eqref{eq:191} means
that the flows of the tails commute. This is the case when $P$ is compatible
with a second- or third-order operator (Corollary~\ref{cor:tails} and
Theorem~\ref{th:L-compat}).

The operator $P$ is invariant
with respect to local diffeomorphisms of the dependent variables,
$\tilde{u}=\tilde{U}(u)$: under such transformations, $g^{ij}$ transform as the
components of a contravariant $2$-tensor, and $\Gamma^{ij}_k$ transform as the
contravariant Christoffel symbols of a linear connection. Geometrically, the
conditions~\eqref{eq:2} mean that, if $(g_{ij})=(g^{ij})^{-1}$, then
$\Gamma^i_{jk}=-g_{jh}\Gamma^{hi}_k$ are the Christoffel symbols of the
Levi-Civita connection of the metric~$g_{ij}$. In particular, the last
condition in~\eqref{eq:2} is the vanishing of the torsion. The curvature
\begin{equation*}
  R^i_{jkl} = \Gamma^i_{lj,k} - \Gamma^i_{kj,l} + \Gamma^i_{kr}\Gamma^r_{lj}
    - \Gamma^i_{lr}\Gamma^r_{kj}
\end{equation*}
admits the expansion~\eqref{eq:20}, which, in terms of the contravariant
Christoffel symbols, reads
\begin{equation}
  \label{eq:curv}
  g^{is}(\partial_l\Gamma^{jk}_{s} - \partial_s\Gamma^{jk}_{l})
  + \Gamma^{ij}_s\Gamma^{sk}_{l} -\Gamma^{sj}_l\Gamma^{ik}_{s} =
  g^{is}c^{\alpha\beta}\Big( w^j_{\alpha l}w^k_{\beta s} - w^j_{\alpha
    s}w^k_{\beta l}\Big).
\end{equation}

The equations~\eqref{eq:185}--\eqref{eq:20} are the Gauss--Peterson--Codazzi
equations for a submanifold~$M^n$ with flat normal connection in a
pseudo-Euclidean space of dimension~$n+m$: the metric~$g$ plays the role of the
first fundamental form of~$M^n$, and the $w_\alpha$ are the Weingarten
operators corresponding to a field of pairwise orthogonal unit
normals~\cite{F95:_nl_ho}.

\subsection{The variational Schouten bracket}
\label{sec:conj-struct-g_1}

A Hamiltonian operator $A$ is a variational bivector, \emph{i.e.} a
bi-differential operator taking two covectors as arguments, with values in
densities; $A(\psi^1,\psi^2)$ is defined up to total $x$-derivatives. The
variational Schouten bracket of two variational bivectors is the variational
three-vector defined, up to total divergences, by the
formula~\cite{dubrovin01:_normal_pdes_froben_gromov_witten}
\begin{gather*}
  [A_1,A_2](\psi^1,\psi^2)(\psi^3) =
  \left[\ell_{A_1,\psi^1}(A_2(\psi^2))(\psi^3)
    + \ell_{A_2,\psi^1}(A_1(\psi^2))(\psi^3)  +
      \text{cyclic}(\psi^1,\psi^2,\psi^3)\right],
\end{gather*}
where the square brackets denote the equivalence class up to total
$x$-derivatives and $\ell_{A,\psi}$ is the linearisation of the
expression $A(\psi)$ with respect to the dependent variables, recalled
below. In what follows we omit the brackets in order to simplify the
notation; of course, all expressions are still defined up to total
$x$-derivatives. The linearisation of an operator
$A(\psi)= a^{ij\sigma}\partial_\sigma\psi_j$ is
\begin{gather*}
  \ell_{A,\psi}(\phi) = \frac{\partial a^{ij\sigma}}{\partial u^k_\tau}
  \partial_\sigma\psi_j\partial_\tau\phi^k.
\end{gather*}
Here $\sigma$, $\tau$ are non-negative integers, $u^k_\tau$ is the
$x$-derivative of order $\tau$ of $u^k$ and $\partial_\sigma=\ddx{\sigma}$ is
the total $x$-derivative of order $\sigma$.

Throughout the paper $\partial_x$
denotes the total $x$-derivative and $\ddx{-1}$ its formal inverse; after a
reciprocal transformation, $\partial_y$ and $\partial_y^{-1}$ are defined in
the same way.

\section{Invariance under reciprocal transformations}
\label{part:recip}

In this Section we prove that the Schouten bracket of two (possibly weakly
nonlocal) variational bivectors transforms as a variational trivector under
Miura-reciprocal transformations (Theorem~\ref{sr:thm:main}), and we apply
this result to operators of Ferapontov type (Subsection~\ref{sr:sec:ferop})
and to projective reciprocal transformations
(Subsection~\ref{sr:sec:projective}).

In this Section we follow the notation
of~\cite{lorenzoni23:_miura_poiss} for the transformations: $B$ and $Q^i$ are
the functions defining the transformation and $w^i$ are the new dependent
variables.

\subsection{Miura-reciprocal transformations and the Schouten bracket}
\label{sr:sec:setting}

We use jet coordinates $(x,u^i_\sigma)$,
$i=1,\dots,n$, $u^i_\sigma=\Dx^\sigma u^i$. Following~\cite[Definition~1.2]{lorenzoni23:_miura_poiss},
a \emph{Miura-reciprocal transformation} is
\begin{equation}\label{sr:eq:miura-recip}
  \mathrm dy=B\,\mathrm{d}x,\qquad w^i=Q^i,\qquad
  B=\sum_{k\ge0}\epsilon^kH_k,\qquad Q^i=\sum_{k\ge0}\epsilon^kK^i_k,
\end{equation}
with $H_k,K^i_k$ differential polynomials of degree~$k$, $H_0\neq0$,
$\det(\partial K^i_0/\partial u^j)\neq0$. All the arguments below work, with
no change, for an arbitrary \emph{reciprocal differential substitution}
$\mathrm dy=B\,\mathrm{d}x $, $w^i=Q^i$, where $B\neq0$ and $Q^i$ are differential functions of
$u$ that do not depend explicitly on $x$; the formal parameter $\epsilon$ plays
no role (see Remark~\ref{sr:rem:final}). We
therefore state the results in this generality. Special cases are reciprocal
transformations ($Q^i=u^i$), Miura transformations ($B=1$) and differential
substitutions $y=P$, $w=Q$ ($B=\Dx P$).

The new total derivative, its inverse, the new independent variable and the
new jet coordinates are
\begin{equation}\label{sr:eq:Dy}
  \Dy=\frac1B\,\Dx,\qquad \partial_y^{-1}=\partial_x^{-1}\circ B,\qquad
  y=\partial_x^{-1}B,\qquad w^i_\sigma=\Dy^\sigma Q^i .
\end{equation}
Any expression in the new coordinates (a possibly weakly nonlocal
differential function of $w$, and of the other fields introduced below, with
respect to $y$) is rewritten in the old coordinates by means
of~\eqref{sr:eq:Dy}; we use the same symbol for an expression and for its
rewriting.

As usual, $\partial_x^{-1}$ is a formal
inverse of $\Dx$, $\Dx\partial_x^{-1}=\partial_x^{-1}\Dx=\mathrm{id}$ on the
class of (nonlocal) differential functions under consideration, and the
integration by parts rules
\[
  a\,\Dx b\simeq-(\Dx a)\,b,\qquad
  a\,\partial_x^{-1}b\simeq-(\partial_x^{-1}a)\,b
\]
hold, where $F\simeq G$ means $F-G\in\operatorname{Im}\Dx$. For densities we
write $F\,\mathrm{d}x \simeq G\,\mathrm{d}x $ in the same sense. Since
$(\Dy F)\,\mathrm dy=\frac1B(\Dx F)\,B\,\mathrm{d}x =(\Dx F)\,\mathrm{d}x $, total $y$-derivatives and
total $x$-derivatives give the same trivial densities: the equivalence
$\simeq$ of densities does not depend on the coordinate system.
For the evaluation of these expressions on actual functions, which is
needed in the proofs, $\partial_x^{-1}$ is realized as a symmetric integral
operator on a suitable functional class
(Subsection~\ref{app:setting}).

Following~\cite[Corollary~2.2]{lorenzoni23:_miura_poiss},
put
\begin{equation}\label{sr:eq:cD}
  \cD=B\,\ell_Q-\Dx Q\circ\partial_x^{-1}\circ\ell_B,\qquad
  \cD^*\tpsi=\ell_Q^*(B\,\tpsi)
  +\ell_B^*\big(\partial_x^{-1}(\Dx Q^k\,\tpsi_k)\big),
\end{equation}
that is, $\cD X=B\,\ell_Q(X)-\Dx Q\,\sigma_X$, where
$\sigma_X:=\partial_x^{-1}\ell_B(X)$. For $Q=u$ this is the operator
$\cD=B-u_x\partial_x^{-1}\circ\ell_B$ of reciprocal transformations. We use
the following formulae of~\cite[Proposition~2.1, Corollary~2.4 and Proposition~2.5]{lorenzoni23:_miura_poiss}:
\begin{align}
  &\tilde\varphi=\frac1B\cD\varphi
  &&\text{(variation, or evolutionary, fields)},\label{sr:eq:vf}\\
  &\psi=\cD^*\tpsi
  &&\text{(covector-valued densities)},\label{sr:eq:cv}\\
  &\tilde J\tpsi=\frac1B\cD\big(J(\cD^*\tpsi)\big)
  &&\text{(variational bivectors)}.\label{sr:eq:bv}
\end{align}
These
formulae imply the invariance of the pairing: for every vector $X$ and
covector $\tpsi$,
\begin{equation}\label{sr:eq:pairing}
  \tilde X^i\tpsi_i\,\mathrm dy=\frac1B(\cD X)^i\tpsi_i\,B\,\mathrm{d}x
  \simeq X^i(\cD^*\tpsi)_i\,\mathrm{d}x =X^i\psi_i\,\mathrm{d}x  .
\end{equation}

We use the definition of Subsection~\ref{sec:conj-struct-g_1}. For a bivector $J$, $J(\psi)^i=J^{ij}\psi_j$, and
$\ell_{J,\psi}(\varphi)$ is the linearization of the coefficients of $J$ in
the direction~$\varphi$, the covector $\psi$ being kept fixed. Then
\begin{equation}\label{sr:eq:schouten}
  [J_1,J_2](\psi^1,\psi^2,\psi^3)
  =\ell_{J_1,\psi^1}(J_2\psi^2)^i\psi^3_i
  +\ell_{J_2,\psi^1}(J_1\psi^2)^i\psi^3_i
  +\text{cyclic}(\psi^1,\psi^2,\psi^3),
\end{equation}
as a density $(\cdot)\,\mathrm{d}x $ up to $\simeq$. In the new coordinates the same
formula defines $[\tilde J_1,\tilde J_2](\tpsi^1,\tpsi^2,\tpsi^3)\,\mathrm dy$, where
now the linearization is with respect to $w$ and the covectors $\tpsi^a$ are
kept fixed \emph{as functions of $y$}.

\subsection{Functional setting}

To make the argument rigorous for weakly nonlocal bivectors we evaluate all
expressions on actual functions.
\label{app:setting}

Let $\mathcal{K}=C^\infty_c(\mathbb{R})$ be the space of smooth functions with
compact support. The fields are of the form $u=u_0+\mathcal{K}^n$, with $u_0\in\mathbb{R}^n$ constant and
$B_0:=B[u_0]\neq0$. We realize the inverse of $\Dx$ in the symmetric way
\begin{equation}\label{sr:eq:dinv}
  \partial_x^{-1}G(x)=\frac12\Big(\int_{-\infty}^xG(s)\,ds
  -\int_x^{+\infty}G(s)\,ds\Big)
  =\frac12\int_{\mathbb{R}}\operatorname{sgn}(x-s)\,G(s)\,ds,
  \qquad G\in\mathcal{K}.
\end{equation}
Let $\mathcal{C}$ be the space of smooth functions $a$ that are
\emph{odd at infinity}, \emph{i.e.} such that $a=k$ on $(\rho,+\infty)$ and
$a=-k$ on $(-\infty,-\rho)$ for some constant $k$ and some $\rho>0$. Then
$\mathcal{K}\subset\mathcal{C}$ and $\partial_x^{-1}\mathcal{K}\subset\mathcal{C}$.
The product of two functions in $\mathcal{C}$ takes the same constant value
near $+\infty$ and near $-\infty$, hence
\begin{equation}\label{sr:eq:exact-ibp}
  \int_{\mathbb{R}}a\,\Dx b\,\mathrm{d}x =-\int_{\mathbb{R}}(\Dx a)\,b\,\mathrm{d}x \quad
  (a,b\in\mathcal{C}),\qquad
  \int_{\mathbb{R}}a\,\partial_x^{-1}b\,\mathrm{d}x =-\int_{\mathbb{R}}(\partial_x^{-1}a)\,b\,\mathrm{d}x
  \quad(a,b\in\mathcal{K}),
\end{equation}
without boundary terms: the integration by parts rules of
Subsection~\ref{sr:sec:setting} become identities after integration over
$\mathbb{R}$. Covectors take values in $\mathcal{C}$, and, by~\eqref{sr:eq:exact-ibp},
$\int\psi_i(J\psi')^i\,\mathrm{d}x =-\int(J\psi)^i\psi'_i\,\mathrm{d}x $ for
$\psi,\psi'\in\mathcal{C}$ and every bivector $J$.

The transformation $\mathrm dy=B\,\mathrm{d}x $ is defined only where $B\neq0$ (for a
projective reciprocal transformation~\eqref{sr:eq:projective}, where
$a^0\neq0$, \emph{i.e.} in the affine chart of $\mathbb{P}^n$ in which the
transformation is written), so we consider fields such that
$B[u](x)\neq0$ for every $x$. Since $x\mapsto B[u](x)$ is continuous, $B$
has then constant sign, namely the sign of $B_0$. The new independent
variable is $y(x)=B_0\,x+\partial_x^{-1}(B-B_0)$; since $\Dx y=B$ has
constant sign, $y$ is a diffeomorphism of $\mathbb{R}$, affine
outside a compact set, and $w-Q[u_0]\in\mathcal{K}$ as a function of $y$. Realizing $\partial_y^{-1}$
by~\eqref{sr:eq:dinv} in the variable $y$, the substitution $y'=y(s)$ gives
$\operatorname{sgn}(y(x)-y(s))\,\mathrm dy'=\operatorname{sgn}(x-s)\,B(s)\,ds$
whatever the sign of $B$, hence $\partial_y^{-1}=\partial_x^{-1}\circ B$
holds exactly. Moreover, for $\tpsi\in\mathcal{K}$ and $X\in\mathcal{K}$ we
have $\cD X\in\mathcal{K}$, $\cD^*\tpsi\in\mathcal{C}$ (the summand
$\ell_B^*\big(\partial_x^{-1}(\Dx Q^k\,\tpsi_k)\big)$ takes opposite constant
values near $\pm\infty$), and, by~\eqref{sr:eq:exact-ibp},
\begin{equation}\label{sr:eq:exact-adj}
  \int_{\mathbb{R}}\tpsi_i(\cD X)^i\,\mathrm{d}x =\int_{\mathbb{R}}(\cD^*\tpsi)_iX^i\,\mathrm{d}x  .
\end{equation}

A functional is a smooth function $F$ on the space of
fields. Its linearization at $u$ in the direction~$\varphi\in\mathcal{K}^n$ is
$\ell_F(\varphi)=\partial_\tau|_{\tau=0}F[u+\tau\varphi]$; we say that $F$ has
variational derivative $\delta F\in\mathcal{C}$ if $\ell_F(\varphi)=\int(\delta F)_i\varphi^i\,\mathrm{d}x $
for every $\varphi$. In this case the linearization of $\delta F$
defines an operator~$H_F$, $\ell_{\delta F}(\varphi)=H_F\varphi$,
which is symmetric, $\int(H_F\varphi)_i\chi^i\,\mathrm{d}x =\int\varphi^i(H_F\chi)_i\,\mathrm{d}x $,
because both sides equal the second derivative
$\partial_\tau\partial_\sigma|_{\tau=\sigma=0}F[u+\tau\varphi+\sigma\chi]$. For a
bivector $J$, a functional $\Phi$ and a functional $H$ that has a variational derivative, we put
\[
  \{\Phi,H\}_J:=\ell_\Phi\big(J\,\delta H\big);
\]
if $\Phi$ has a variational derivative, $\{\Phi,H\}_J=\int(\delta\Phi)_iJ^{ij}(\delta H)_j\,\mathrm{d}x $.
Not every smooth functional has a variational derivative in $\mathcal{C}$:
for instance, $u\mapsto u^1(0)$ has none, and $\int(u^1-u^1_0)\,\mathrm{d}x $ has
$\delta F=e_1\notin\mathcal{C}$. Only $H$ is required to have one, since
$J\,\delta H$ is a direction of differentiation, while for $\Phi$ the
linearization suffices. This is needed in Lemma~\ref{sr:lem:cyclic}, where
$\Phi$ is itself a bracket $\{F^1,F^2\}_{J_1}$, whose variational
derivative need not belong to $\mathcal{C}$.
The same definitions are made in the coordinates~$(y,w)$.

In this setting~\eqref{sr:eq:vf} holds for $u_\tau=u+\tau\varphi$,
$\varphi\in\mathcal{K}^n$, $w_\tau$ being regarded as a function of $y$: the
proof of~\cite[Proposition~2.1]{lorenzoni23:_miura_poiss} only uses
$\partial_\tau y_\tau=\partial_x^{-1}\ell_B(\varphi)$, which holds for
$y_\tau=B_0x+\partial_x^{-1}(B[u_\tau]-B_0)$. Consequently, if $\tilde F$ is
a functional of $w$ with variational derivative $\delta\tilde F\in\mathcal{K}$ and $F$ is
the same functional expressed in terms of $u$, then, by the chain rule
and~\eqref{sr:eq:exact-adj},
\begin{equation}\label{sr:eq:grad}
  \ell_F(\varphi)=\ell_{\tilde F}\big(\frac1B\cD\varphi\big),\qquad
  \delta F=\cD^*\delta\tilde F .
\end{equation}

\begin{lemma}\label{sr:lem:brackets}
  Let $J$ be a bivector and $\tilde J=\frac1B\cD J\cD^*$ its expression in
  the new coordinates~\eqref{sr:eq:bv}. Let $\Phi$ be a functional and $H$ a
  functional whose variational derivative in the new coordinates belongs
  to~$\mathcal{K}$,
  and denote by $\tilde\Phi$, $\tilde H$ the same functionals expressed in
  terms of $w$. Then $\{\Phi,H\}_J=\{\tilde\Phi,\tilde H\}_{\tilde J}$.
\end{lemma}

\begin{proof}
  By~\eqref{sr:eq:grad}, $\delta H=\cD^*\delta\tilde H$, hence
  $\frac1B\cD(J\,\delta H)=\tilde J\,\delta\tilde H$, and
  $\ell_\Phi(J\,\delta H)=\ell_{\tilde\Phi}\big(\frac1B\cD J\,\delta H\big)
  =\ell_{\tilde\Phi}(\tilde J\,\delta\tilde H)$, again by~\eqref{sr:eq:grad}.
\end{proof}

\subsection{Invariance of the Schouten bracket}

The following identity is classical for local differential operators. For a
single skew-adjoint operator it is the computation that reduces the Jacobi
identity to the form~(7.11) in~\cite[Section~7.1]{Olver}, and the mixed case
follows by polarization, see~\cite[Lemma~7.20 and~(7.30)]{Olver}; see also
the proof of~\cite[Theorem~2.1(c)]{Dorfman}, together with formulas~(2.20)
and~(2.31) there.

Recall that a variational multivector is determined by
its values on the variational derivatives of functionals: for local
operators this is the substitution principle of~\cite[Exercise~5.42]{Olver},
which allows one to pass from~(7.11) to~\cite[Proposition~7.4]{Olver}. Thus
the cyclic sum in Lemma~\ref{sr:lem:cyclic}, evaluated on all functionals,
determines the Schouten bracket. For weakly nonlocal operators, the equivalence between the
vanishing of the Schouten bracket and the Jacobi identity tested on
arbitrary test functions is discussed in~\cite[Section~2]{CLV19}.

\begin{lemma}\label{sr:lem:cyclic}
  Let $J_1$, $J_2$ be bivectors, skew-adjoint in the sense of
  Subsection~\ref{app:setting}, and let $F^1,F^2,F^3$ be functionals with
  variational derivatives $\psi^a=\delta F^a\in\mathcal{C}$ which are
  differentiable. Then
  \[
    \sum_{\mathrm{cyc}(1,2,3)}\Big(\big\{\{F^1,F^2\}_{J_1},F^3\big\}_{J_2}
    +\big\{\{F^1,F^2\}_{J_2},F^3\big\}_{J_1}\Big)
    =\int_{\mathbb{R}}[J_1,J_2](\psi^1,\psi^2,\psi^3)\,\mathrm{d}x  ,
  \]
  where the right-hand side is~\eqref{sr:eq:schouten}, with the covectors
  $\psi^a$ kept fixed in the linearizations.
\end{lemma}

The usual proof applies verbatim in the functional setting of
Subsection~\ref{app:setting}: the terms containing the derivatives $H_{F^a}$
of the variational derivatives cancel in the cyclic sum by the symmetry of $H_{F^a}$ and
the skew-adjointness of $J_1$, $J_2$, which holds exactly on $\mathcal{C}$
by~\eqref{sr:eq:exact-ibp}. No Jacobi identity is assumed.

\begin{theorem}\label{sr:thm:main}
  Let $J_1$, $J_2$ be variational bivectors (skew-adjoint, possibly weakly
  nonlocal), and let $\tilde J_1$, $\tilde J_2$ be their expressions in the
  coordinates $(y,w^i_\sigma)$ obtained by the Miura-reciprocal
  transformation~\eqref{sr:eq:miura-recip} (or by any reciprocal differential
  substitution $\mathrm dy=B\,\mathrm{d}x $, $w=Q$), and assume that $\tilde J_1$, $\tilde J_2$
  are weakly nonlocal. For all covectors $\tpsi^1,\tpsi^2,\tpsi^3$
  in the new coordinates and $\psi^a=\cD^*\tpsi^a$,
  \begin{equation}\label{sr:eq:main}
    [\tilde J_1,\tilde J_2](\tpsi^1,\tpsi^2,\tpsi^3)\,\mathrm dy
    \;\simeq\;[J_1,J_2](\psi^1,\psi^2,\psi^3)\,\mathrm{d}x  .
  \end{equation}
\end{theorem}

\begin{proof}
Apply Lemma~\ref{sr:lem:cyclic} to the linear functionals
$\tilde F^a=\int\tpsi^a_i\,(w^i-Q^i[u_0])\,\mathrm dy$, $\tpsi^a\in\mathcal{K}^n$, whose
variational derivatives are $\tpsi^a$, and to their expressions $F^a$ in terms of $u$,
whose variational derivatives are $\psi^a=\cD^*\tpsi^a$ by~\eqref{sr:eq:grad}.
By Lemma~\ref{sr:lem:brackets} the left-hand sides coincide, hence
$\int[\tilde J_1,\tilde J_2](\tpsi^1,\tpsi^2,\tpsi^3)\,\mathrm dy
=\int[J_1,J_2](\psi^1,\psi^2,\psi^3)\,\mathrm{d}x $ for arbitrary $\tpsi^a$; since a
variational trivector is determined by its values on arbitrary test
covectors~\cite[Section~2.1]{CLV19}, this is~\eqref{sr:eq:main}.
\end{proof}

\begin{corollary}\label{sr:cor:components}
  Let $T=[J_1,J_2]$ and $\tilde T=[\tilde J_1,\tilde J_2]$, and write
  $T(\psi^1,\psi^2,\psi^3)=T(\psi^1,\psi^2)^i\psi^3_i$, where
  $T(\psi^1,\psi^2)^i=T^{ijk}(\psi^1_j,\psi^2_k)$, and similarly for
  $\tilde T$. Then, as variational trivectors,
  \begin{equation}\label{sr:eq:components}
    \tilde T^{ijk}=\frac1B\,\cD^i_m\,T^{mnp}\big(\cD^*{}^j_n,\cD^*{}^k_p\big).
  \end{equation}
\end{corollary}

\begin{proof}
  By Theorem~\ref{sr:thm:main} and the invariance of the pairing
  \eqref{sr:eq:pairing},
  \[
    \tilde T(\tpsi^1,\tpsi^2)^i\tpsi^3_i\,\mathrm dy
    \simeq T(\psi^1,\psi^2)^i(\cD^*\tpsi^3)_i\,\mathrm{d}x
    \simeq\frac1B\cD\big(T(\cD^*\tpsi^1,\cD^*\tpsi^2)\big)^i\tpsi^3_i\,\mathrm dy
  \]
  for every $\tpsi^3$. This is \eqref{sr:eq:components}, the equality being
  understood, as for every variational trivector, modulo the ambiguity in the
  choice of a representative.
\end{proof}

\begin{remark}\label{sr:rem:final}
  \begin{enumerate}
  \item The assumption on $\tilde J_1$, $\tilde J_2$ is needed for the
    left-hand side of~\eqref{sr:eq:main} to be a weakly nonlocal trivector:
    since $\cD$ and $\cD^*$ contain $\partial_x^{-1}$, the operator
    $\tilde J=\frac1B\cD J\cD^*$ may contain terms of the form
    $\partial_y^{-1}\circ(\dots)\circ\partial_y^{-1}$, for which the Schouten
    bracket of~\cite{CLV19,LorenzoniVitolo2020} is not defined. Without this
    assumption the proof still gives the equality of the integrals
    $\int[\tilde J_1,\tilde J_2](\tpsi^1,\tpsi^2,\tpsi^3)\,\mathrm dy
    =\int[J_1,J_2](\psi^1,\psi^2,\psi^3)\,\mathrm{d}x $, with the left-hand side
    computed by~\eqref{sr:eq:schouten} in the functional setting of
    Subsection~\ref{app:setting}. For the operators of
    Subsection~\ref{sr:sec:ferapontov} the assumption is verified directly
    (Theorem~\ref{sr:prop:general}).
  \item Only the skew-adjointness of $J_1$ and $J_2$ is used in the proof
    (Lemma~\ref{sr:lem:cyclic}). In particular, the result holds for
    non-Poisson bivectors, and the Jacobi identity $[J,J]=0$ and the
    compatibility $[J_1,J_2]=0$ are preserved by Miura-reciprocal
    transformations whenever the transformed operators are weakly nonlocal.
  \item For a Miura-reciprocal transformation all the identities are
    identities between formal series in $\epsilon$; they hold order by order,
    since each truncation is a reciprocal differential substitution. A term
    $A\,\mathrm dt$ in $\mathrm dy=B\,\mathrm{d}x +A\,\mathrm dt$ plays no role, as all the objects are
    evaluated at a fixed time.
  \end{enumerate}
\end{remark}

\subsection{Operators of Ferapontov type}
\label{sr:sec:ferop}

Since in this Section the new dependent variables are denoted by $w^i$, the
affinors of the tails of a first-order operator are denoted by
$\varpi^i_{\alpha s}$. An operator of Ferapontov type is
\begin{equation}\label{sr:eq:Pfer}
  P=P_{\mathrm{loc}}+P_{\mathrm{nl}},\qquad
  P_{\mathrm{loc}}^{ij}=g^{ij}\Dx+\Gamma^{ij}_su^s_x,\qquad
  P_{\mathrm{nl}}^{ij}=c^{\alpha\beta}W^i_\alpha\,\partial_x^{-1}\circ
  W^j_\beta,
\end{equation}
with $W^i_\alpha=\varpi^i_{\alpha s}(u)u^s_x$, $g^{ij}=g^{ji}$,
$\det(g^{ij})\neq0$, and $(c^{\alpha\beta})$ a constant symmetric
non-degenerate matrix. Here and below, for two vectors $X$, $Y$ we
write $X\,\partial_x^{-1}\circ Y$ for the operator $\psi\mapsto
X\,\partial_x^{-1}(Y^j\psi_j)$, whose components are
$X^i\,\partial_x^{-1}\circ Y^j$. Adjoints are taken with respect to the pairing
$\int\psi_iX^i\,\mathrm{d}x $ (or $\mathrm dy$).

By Remark~\ref{sr:rem:final}, the transformed operator $\tilde
P=\frac1B\cD P\cD^*$ may contain double nonlocal terms. The next
Theorem shows that the only obstruction comes from the tails of $P$.

\begin{theorem}\label{sr:prop:general}
  Let $P=L+N$ be a skew-adjoint operator of the form~\eqref{sr:eq:Pfer},
  with $L^{ij}=g^{ij}\Dx+\Gamma^{ij}_su^s_x$,
  $N^{ij}=c^{\alpha\beta}W^i_\alpha\,\partial_x^{-1}\circ W^j_\beta$ and
  $(c^{\alpha\beta})$ constant and symmetric, and let $\mathrm dy=B\,\mathrm{d}x $, $w=Q(u)$
  be a reciprocal transformation with $B=B(u)\neq0$, $Q=Q(u)$,
  $\det(Q^i_{,k})\neq0$. Assume that $B$ is a density of conservation laws
  for each of the flows $u_t=W_\alpha$ defined by the tails, that is,
  \begin{equation}\label{sr:eq:Bcons}
    \ell_B(W_\alpha)=B_{,i}\,\varpi^i_{\alpha s}u^s_x=\Dx\varphi_\alpha,
    \qquad \varphi_\alpha=\varphi_\alpha(u),\qquad \varphi_\alpha(u_0)=0 .
  \end{equation}
  Put $h:=g^{kl}B_{,k}B_{,l}$, $\chi:=c^{\alpha\beta}\varphi_\alpha\varphi_\beta$,
  and let
  \[
    P^{kl}(B_{,l})=g^{kl}\Dx B_{,l}+\Gamma^{kl}_sB_{,l}u^s_x
    +c^{\alpha\beta}\varphi_\beta W^k_\alpha
  \]
  be the Hamiltonian vector field of $\int B\,\mathrm{d}x $. Then
  \begin{multline}\label{sr:eq:DPD}
    (\cD P\cD^*)^{ij}=BQ^i_{,k}\,L^{kl}\circ BQ^j_{,l}
    +BQ^i_{,k}g^{kl}B_{,l}\,Q^j_x-Q^i_x\,BQ^j_{,k}g^{kl}B_{,l}\\
    +c^{\alpha\beta}(\cD W_\alpha)^i\,\partial_x^{-1}\circ(\cD W_\beta)^j
    +\mathcal{X}^i\,\partial_x^{-1}\circ Q^j_x+Q^i_x\,\partial_x^{-1}\circ\mathcal{X}^j
    -h(u_0)\,Q^i_x\,\partial_x^{-1}\circ Q^j_x ,
  \end{multline}
  where $\cD W_\alpha$ and $\mathcal{X}=\cD P(B_{,\cdot})$ are the transformed
  vector fields:
  \[
    (\cD W_\alpha)^i=BQ^i_{,k}W^k_\alpha-\varphi_\alpha Q^i_x,\qquad
    \mathcal{X}^i=BQ^i_{,k}P^{kl}(B_{,l})-\tfrac12\big(h+\chi-h(u_0)\big)Q^i_x .
  \]
  Consequently, $\tilde P=\frac1B\cD P\cD^*$ is an operator of Ferapontov
  type in the coordinates $(y,w)$, with metric
  $\tilde g^{ij}=B^2Q^i_{,k}Q^j_{,l}g^{kl}$, tails
  $\frac1B\cD W_\alpha$, $w_y$, $\frac1B\mathcal{X}$ (all linear in $w_y$),
  and constant symmetric matrix
  $\operatorname{diag}\big(c,\left(\begin{smallmatrix}-h(u_0)&1\\1&0\end{smallmatrix}\right)\big)$.
  If moreover $P$ is Hamiltonian, then $\tilde P$ is Hamiltonian.
\end{theorem}

\begin{proof}
  \emph{Components.} By~\eqref{sr:eq:cD}, the operator $\cD$ and its
  adjoint have components
  \[
    \cD^i_k=BQ^i_{,k}-Q^i_x\,\partial_x^{-1}\circ B_{,k},\qquad
    (\cD^*)_l{}^j=BQ^j_{,l}+B_{,l}\,\partial_x^{-1}\circ Q^j_x ,
  \]
  where $Q^i_x=Q^i_{,m}u^m_x$, so that
  $(\cD P\cD^*)^{ij}=\cD^i_k\,(L^{kl}+N^{kl})\circ(\cD^*)_l{}^j$.

  \emph{Rules.} For a function $f=f(u)$ and functions with compact support,
  in the functional setting of Subsection~\ref{app:setting}:
  (R1) $\partial_x^{-1}(\Dx f)=f-f(u_0)$;
  (R2) $\partial_x^{-1}\circ\Dx f\circ\partial_x^{-1}
  =f\,\partial_x^{-1}-\partial_x^{-1}\circ f$;
  (R3) $\partial_x^{-1}\circ(f\Dx+\tfrac12\Dx f)\circ\partial_x^{-1}
  =\tfrac12(f\,\partial_x^{-1}+\partial_x^{-1}\circ f)$.
  (R1) and (R2) hold because both sides have the same derivative and are
  odd at infinity; (R3) follows from (R2) and
  $\partial_x^{-1}\circ f\Dx\circ\partial_x^{-1}=\partial_x^{-1}\circ f$.
  Moreover, from $g^{kl}_{,s}=\Gamma^{kl}_s+\Gamma^{lk}_s$ one obtains, for
  every covector $\psi$ and every function $f$,
  \begin{gather*}
    \text{(S1)}\quad B_{,k}L^{kl}\psi_l=\Dx\big(g^{lk}B_{,k}\psi_l\big)
    -L^{lk}(B_{,k})\,\psi_l,\qquad
    \text{(S2)}\quad B_{,k}L^{kl}(B_{,l}f)=h\,\Dx f+\tfrac12(\Dx h)f,
  \end{gather*}
  where $L^{lk}(B_{,k})=g^{lk}\Dx B_{,k}+\Gamma^{lk}_sB_{,k}u^s_x$.

  \emph{The eight terms.} Multiplying out
  $\cD(L+N)\cD^*$ gives
  \begin{align*}
    &\text{(1)}\ BQ^i_{,k}\,L^{kl}\circ BQ^j_{,l},\\
    &\text{(2)}\ c^{\alpha\beta}BQ^i_{,k}W^k_\alpha\,\partial_x^{-1}\circ BQ^j_{,l}W^l_\beta,\\
    &\text{(3)}\ BQ^i_{,k}\,L^{kl}\circ B_{,l}\,\partial_x^{-1}\circ Q^j_x,\\
    &\text{(4)}\ c^{\alpha\beta}BQ^i_{,k}W^k_\alpha\,\partial_x^{-1}\circ(B_{,l}W^l_\beta)\circ\partial_x^{-1}\circ Q^j_x,\\
    &\text{(5)}\ -Q^i_x\,\partial_x^{-1}\circ B_{,k}L^{kl}\circ BQ^j_{,l},\\
    &\text{(6)}\ -c^{\alpha\beta}Q^i_x\,\partial_x^{-1}\circ(B_{,k}W^k_\alpha)\circ\partial_x^{-1}\circ BQ^j_{,l}W^l_\beta,\\
    &\text{(7)}\ -Q^i_x\,\partial_x^{-1}\circ B_{,k}L^{kl}\circ B_{,l}\circ\partial_x^{-1}\circ Q^j_x,\\
    &\text{(8)}\ -c^{\alpha\beta}Q^i_x\,\partial_x^{-1}\circ(B_{,k}W^k_\alpha)\circ\partial_x^{-1}\circ(B_{,l}W^l_\beta)\circ\partial_x^{-1}\circ Q^j_x.
  \end{align*}
  Each of them is rewritten as a sum of pieces (3a), (3b), \dots:
  \begin{itemize}
  \item (3) $=$ (3a) $+$ (3b), with (3a) $=BQ^i_{,k}g^{kl}B_{,l}\,Q^j_x$ and
    (3b) $=BQ^i_{,k}L^{kl}(B_{,l})\,\partial_x^{-1}\circ Q^j_x$,
    since $L^{kl}(B_{,l}F)=g^{kl}B_{,l}\Dx F+L^{kl}(B_{,l})F$ with
    $F=\partial_x^{-1}(Q^j_x\psi_j)$;
  \item (4) $=$ (4a) $+$ (4b), with
    (4a) $=c^{\alpha\beta}\varphi_\beta BQ^i_{,k}W^k_\alpha\,\partial_x^{-1}\circ Q^j_x$
    and (4b) $=-c^{\alpha\beta}BQ^i_{,k}W^k_\alpha\,\partial_x^{-1}\circ\varphi_\beta Q^j_x$,
    by~\eqref{sr:eq:Bcons} and (R2);
  \item (5) $=$ (5a) $+$ (5b), with (5a) $=-Q^i_x\,BQ^j_{,l}g^{lk}B_{,k}$ and
    (5b) $=Q^i_x\,\partial_x^{-1}\circ BQ^j_{,l}L^{lk}(B_{,k})$, by (S1)
    applied to the covector $BQ^j_{,l}\theta_j$ and
    $\partial_x^{-1}\circ\Dx=\mathrm{id}$ on functions with compact support;
  \item (6) $=$ (6a) $+$ (6b), with
    (6a) $=-c^{\alpha\beta}\varphi_\alpha Q^i_x\,\partial_x^{-1}\circ BQ^j_{,l}W^l_\beta$
    and (6b) $=c^{\alpha\beta}Q^i_x\,\partial_x^{-1}\circ\varphi_\alpha BQ^j_{,l}W^l_\beta$,
    by~\eqref{sr:eq:Bcons} and (R2);
  \item (7) $=$ (7a) $+$ (7b), with (7a) $=-\frac12h\,Q^i_x\,\partial_x^{-1}\circ Q^j_x$
    and (7b) $=-\frac12Q^i_x\,\partial_x^{-1}\circ h\,Q^j_x$, by (S2) and (R3);
  \item (8) $=$ (8a) $+$ (8b) $+$ (8c), with (8a) $=-\frac12\chi\,Q^i_x\,\partial_x^{-1}\circ Q^j_x$,
    (8b) $=-\frac12Q^i_x\,\partial_x^{-1}\circ\chi\,Q^j_x$ and
    (8c) $=c^{\alpha\beta}\varphi_\alpha Q^i_x\,\partial_x^{-1}\circ\varphi_\beta Q^j_x$,
    by~\eqref{sr:eq:Bcons} and
    \[
      c^{\alpha\beta}\partial_x^{-1}\circ\Dx\varphi_\alpha\circ\partial_x^{-1}\circ
      \Dx\varphi_\beta\circ\partial_x^{-1}
      =\tfrac12\big(\chi\,\partial_x^{-1}+\partial_x^{-1}\circ\chi\big)
      -c^{\alpha\beta}\varphi_\alpha\,\partial_x^{-1}\circ\varphi_\beta ,
    \]
    which follows from (R2) applied three times, with $f=\varphi_\alpha$,
    $f=\varphi_\beta$ and $f=\chi$, using
    $c^{\alpha\beta}\varphi_\alpha\Dx\varphi_\beta=\frac12\Dx\chi$.
  \end{itemize}
  No double nonlocal term is left.

  \emph{Combination.} (1) $+$ (3a) $+$ (5a) is the local part
  of~\eqref{sr:eq:DPD}. The four pieces (2), (4b), (6a), (8c) are
  the expansion of
  $c^{\alpha\beta}(BQ^i_{,k}W^k_\alpha-\varphi_\alpha Q^i_x)\,\partial_x^{-1}\circ
  (BQ^j_{,l}W^l_\beta-\varphi_\beta Q^j_x)$. Since
  $L^{kl}(B_{,l})+c^{\alpha\beta}\varphi_\beta W^k_\alpha=P^{kl}(B_{,l})$,
  (3b) $+$ (4a) $=BQ^i_{,k}P^{kl}(B_{,l})\,\partial_x^{-1}\circ Q^j_x$ and
  (5b) $+$ (6b) $=Q^i_x\,\partial_x^{-1}\circ BQ^j_{,l}P^{lk}(B_{,k})$. Finally,
  (7a) $+$ (8a) and (7b) $+$ (8b) are
  $-\frac12(h+\chi)Q^i_x\,\partial_x^{-1}\circ Q^j_x$ and
  $-\frac12Q^i_x\,\partial_x^{-1}\circ(h+\chi)Q^j_x$. The last four groups
  add up to
  $\mathcal{X}^i\,\partial_x^{-1}\circ Q^j_x+Q^i_x\,\partial_x^{-1}\circ\mathcal{X}^j
  -h(u_0)\,Q^i_x\,\partial_x^{-1}\circ Q^j_x$, because $\chi(u_0)=0$. This
  proves~\eqref{sr:eq:DPD}. By (R1), $\partial_x^{-1}(B_{,k}W^k_\alpha)=\varphi_\alpha$
  and $\partial_x^{-1}\big(B_{,k}P^{kl}(B_{,l})\big)=\frac12\big(h+\chi-h(u_0)\big)$,
  since $B_{,k}P^{kl}(B_{,l})=\frac12\Dx(h+\chi)$ by (S2)
  and~\eqref{sr:eq:Bcons}; hence, by the formula for $\cD^i_k$, the vectors
  in~\eqref{sr:eq:DPD} are $\cD W_\alpha$ and $\cD P(B_{,\cdot})$.

  \emph{Conclusion.} Using $\Dx=B\Dy$, $\partial_x^{-1}=\partial_y^{-1}\circ\frac1B$
  and $Q^i_x=Bw^i_y$, we have
  $\frac1BX^i\,\partial_x^{-1}\circ Z^j=(\frac1BX^i)\,\partial_y^{-1}\circ(\frac1BZ^j)$,
  and dividing~\eqref{sr:eq:DPD} by $B$ gives the tails and the matrix of the
  statement; the tails are linear in $w_y$, since
  $u^s_x=B\,\frac{\partial u^s}{\partial w^l}w^l_y$, and the local part
  $\frac1B\big(BQ^i_{,k}L^{kl}\circ BQ^j_{,l}+\dots\big)$ is a homogeneous
  first-order operator with leading coefficient $B^2Q^i_{,k}Q^j_{,l}g^{kl}$.
  Finally, $\tilde P$ is skew-adjoint by~\eqref{sr:eq:pairing}, and if $P$ is
  Hamiltonian, then $[\tilde P,\tilde P]=0$ by Theorem~\ref{sr:thm:main}.
\end{proof}

\begin{remark}\label{sr:rem:general}
  Condition~\eqref{sr:eq:Bcons} concerns only the tails. It is empty for
  local operators, in agreement with~\cite{FerapontovPavlov2003}
  and~\cite[Proposition~2.8]{lorenzoni23:_miura_poiss}, where local
  Hamiltonian operators are transformed into nonlocal ones; for weakly
  nonlocal operators of localizable
  shape~\cite[Proposition~2.10]{lorenzoni23:_miura_poiss}, whose tails are
  built from $u_x$ and from a single further vector, the double nonlocal
  terms can always be removed. For operators with arbitrary tails, the
  term $Q^i_x\,\partial_x^{-1}\circ\ell_B(W_\alpha)\,\partial_x^{-1}\circ
  W^j_\beta$ cannot be reduced in general
  without~\eqref{sr:eq:Bcons}.
\end{remark}

\subsection{Projective reciprocal transformations}
\label{sr:sec:projective}

Following~\cite[Definition~1.4]{lorenzoni23:_miura_poiss}, a
projective reciprocal transformation is
\begin{equation}\label{sr:eq:projective}
  \mathrm dy=a^0\,\mathrm{d}x ,\qquad Q^i=\frac{a^i}{a^0},\qquad
  a^I=a^I_ju^j+a^I_0,\quad I=0,1,\dots,n,
\end{equation}
with $\det(a^I_J)\neq0$. It is a Miura-reciprocal transformation of the first
kind, so all the previous results apply with
\[
  B=a^0,\qquad \ell_B(X)=a^0_jX^j,\qquad \ell_Q=Q',
\]
where $Q'=(Q^i_{,k})$ is the Jacobian matrix,
\begin{equation}\label{sr:eq:Qprime}
  Q^i_{,k}=\frac{a^i_k-Q^ia^0_k}{a^0},
\end{equation}
which is invertible because $\det(a^I_J)\neq0$.

\begin{corollary}\label{sr:cor:projFer}
  Let $P$ be a skew-adjoint operator of Ferapontov
  type~\eqref{sr:eq:Pfer} whose tails are total derivatives of functions of
  $u$, $W_\alpha=\Dx V_\alpha$. Then, for every projective reciprocal
  transformation~\eqref{sr:eq:projective}, $\tilde P$ is a weakly nonlocal
  operator of Ferapontov type, which is Hamiltonian if $P$ is.
\end{corollary}
\begin{proof}
  Since the coefficients $B_{,i}=a^0_i$ are constant,
  $\ell_B(W_\alpha)=a^0_iW^i_\alpha=\Dx\varphi_\alpha$ with
  $\varphi_\alpha=a^0_i\big(V^i_\alpha-V^i_\alpha(u_0)\big)$,
  so that~\eqref{sr:eq:Bcons} holds and Theorem~\ref{sr:prop:general}
  applies.
\end{proof}

In other words, if the flows of the tails are systems of conservation laws
in the coordinates $u$, every affine function of $u$ is a density of
conservation laws for them.

\section{Compatibility with second-order operators}
\label{part:second}

\subsection{Second-order Hamiltonian operators}
\label{sec:hamilt-struct}

In this Section, $R:=R_2$ denotes a second-order homogeneous Hamiltonian operator.
In this Subsection we recall its canonical form, the description of the
systems of conservation laws that are Hamiltonian with respect to it, and the
projective interpretation of both. These are the ingredients of the structure
formula of Subsection~\ref{sec:structure-g} and of its geometric interpretation
in Subsection~\ref{sec:projective}.

\subsubsection{Second-order homogeneous Hamiltonian operators}
\label{sec:second-order-homog}

Second-order homogeneous Hamiltonian operators were introduced
in~\cite{DubrovinNovikov:PBHT}. Their general form is
\begin{equation}
  \label{eq:7}
  R^{ij} = \eta^{ij}\partial_x^2 + b^{ij}_k u^k_x \partial_x +
  c^{ij}_{k}u^k_{xx} + c^{ij}_{kh}u^k_xu^h_x.
\end{equation}
In the non-degenerate case $\det(\eta^{ij})\neq 0$, the coefficients
$c^{j}_{ik} = - \eta_{ip}c^{pj}_{k}$ transform as the Christoffel symbols of a
linear connection. A conjecture by S.P.~Novikov, proved independently
in~\cite{doyle93:_differ_poiss,potemin86:_poiss}, states that the Hamiltonian
property of $R$ implies that this connection is symmetric and flat. In flat
coordinates the operator takes the \emph{Doyle--Pot\"emin canonical form}
\begin{equation}
  \label{eq:10}
  R^{ij}=\partial_x\eta^{ij}\partial_x,
\end{equation}
and the Hamiltonian property reduces to the following two
conditions~\cite{doyle93:_differ_poiss,potemin86:_poiss}:
\begin{enumerate}
\item the matrix $\eta=(\eta^{ij})$ is skew-symmetric;
\item the inverse matrix $(\eta_{ij})=(\eta^{ij})^{-1}$ is a matrix of linear
  functions,
  \begin{equation}
    \label{eq:12}
    \eta_{ij}=T_{ijk}u^k+T_{ij0},
  \end{equation}
  where $T_{ijk}$ is completely skew-symmetric with respect to all indices.
\end{enumerate}
In particular, the number $n$ of components is even. We will frequently use the
identity
\begin{equation}
  \label{eq:deta}
  \eta^{ij}_{,k}=-\eta^{ia}T_{abk}\eta^{bj},
\end{equation}
which follows from~\eqref{eq:12}. The operator~$R$ can also be written as
\begin{gather*}
  R(\psi)^i = \partial_x(\eta^{ij}\partial_x\psi_j)
  =\eta^{ij}\ddx{2}\psi_j +
  \eta^{ij}_{,k}u^k_x\partial_x\psi_j .
\end{gather*}

The canonical form~\eqref{eq:10} is preserved by the projective reciprocal
transformations~\eqref{sr:eq:projective}~\cite{vergallo22:_projec_hamil}; the
invariance was later extended to transformations that exchange $t$ and $x$
in~\cite{GubbiottivanGeemenVergallo2024}.

In the framework of a general method to find systems of PDEs that are
Hamiltonian with respect to a given homogeneous Hamiltonian operator, inspired
by~\cite{KerstenKrasilshchikVerbovetsky:HOpC}, it was shown
in~\cite{vergallo20:_homog_hamil} that a first-order system of conservation
laws
\begin{equation}
  \label{eq:15}
  u^i_t = (V^i)_x,\qquad V^i=V^i(u^j),\qquad i=1,\ldots,n,
\end{equation}
is Hamiltonian with respect to an operator $R$ of the form~\eqref{eq:10} if
and only if
\begin{subequations}
\begin{gather}
  V^p_{k}\eta^{kj} + \eta^{kp} V^j_{k}=0, \label{eq:18}
  \\
  V^j_{k,l}\eta^{lp} + V^p_{l}\eta^{lj}_{,k} + V^l_{k}\eta^{jp}_{,l}=0,
  \label{eq:21}
\end{gather}
\end{subequations}
where $V^i_k = V^i_{,k}$ and $V^j_{k,l} = \partial^2 V^j/\partial
u^k\partial u^l$. This system was integrated
in~\cite{vergallo22:_projec_hamil}: its solutions are
\begin{equation}
  \label{eq:25}
  V^i = \eta^{ik}(A_{kh}u^h + B_k),
\end{equation}
where $A_{kh}$, $B_k$ are constants and $A_{kh} = -A_{hk}$.

\subsubsection{Projective geometry of second-order operators}
\label{sec:proj-second-order}

Let us regard $(u^1,\ldots,u^n)$ as affine coordinates on the projective space
$\mathbb{P}^n=\mathbb{P}(\mathbb{R}^{n+1})$, the point $u$ corresponding to
$[e]$, where $e=(1,u^1,\ldots,u^n)$. We use capital indices
$A,B,C,\ldots=0,1,\ldots,n$ for the components in $\mathbb{R}^{n+1}$. A line
through the point $[e]$ with direction $\mathrm du$ is the projective line spanned by
$e$ and $e'=(0,\mathrm du^1,\ldots,\mathrm du^n)$; its Pl\"ucker coordinates are the components
of $p=e\wedge e'\in\wedge^2\mathbb{R}^{n+1}$,
\begin{equation}
  \label{eq:plucker}
  p^{0b}=\mathrm du^b,\qquad p^{ab}=u^a \mathrm du^b-u^b \mathrm du^a,\qquad a,b=1,\ldots,n.
\end{equation}

The coefficients in~\eqref{eq:12} define a three-form
$\omega_\eta\in\wedge^3(\mathbb{R}^{n+1})^*$ with components $T_{ABC}$, where
$T_{ij0}$ are the constant coefficients in~\eqref{eq:12} and $T_{ABC}$ is
extended to all indices by complete skew-symmetry. The contraction of
$\omega_\eta$ with a bivector $p$ is the one-form
$(i_p\omega_\eta)_A=\tfrac12 T_{ABC}p^{BC}$. It was shown
in~\cite{vergallo22:_projec_hamil} that the operators $R$ in canonical form are
classified, up to projective reciprocal transformations, by the orbits of
$\omega_\eta$, and that $\omega_\eta$ defines the linear line congruence
(see~\cite{DePoiFaenziMezzettiRanestad2017} for the algebraic geometry of
the congruences defined by alternating three-forms)
\begin{equation}
  \label{eq:3}
  X_\omega = \{p\in \mathbb{P}(\wedge^2\mathbb{R}^{n+1}) \mid i_p\omega_\eta = 0\}
  \cap \operatorname{Gr}(2,n+1).
\end{equation}
The following elementary observation connects the matrix $\eta_{ij}$ with the
three-form $\omega_\eta$.

\begin{lemma}\label{lem:eta-omega}
  Let $p$ be the Pl\"ucker vector~\eqref{eq:plucker} of the line through~$u$
  with direction $\mathrm du$. Then, for every $j=1,\ldots,n$,
  \begin{equation}
    \label{eq:eta-omega}
    (i_p\omega_\eta)_j=\eta_{kj}\,\mathrm du^k .
  \end{equation}
  Moreover, $i_p\omega_\eta$ vanishes on the two-plane spanned by~$e$
  and~$e'$.
\end{lemma}
\begin{proof}
  By~\eqref{eq:plucker} we have
  $\tfrac12 T_{jBC}p^{BC}=T_{j0b}\mathrm du^b+T_{jhb}u^h \mathrm du^b$. Moreover,
  $\eta_{kj}\mathrm du^k=(T_{kjh}u^h+T_{kj0})\mathrm du^k$, and the two expressions coincide
  because $T$ is invariant under cyclic permutations. The last claim follows
  from $i_p\omega_\eta(x)=\omega_\eta(e,e',x)$.
\end{proof}

Similarly, every Hamiltonian system~\eqref{eq:15} of $R$ defines a linear line
complex~\cite{vergallo22:_projec_hamil}. Indeed, by~\eqref{eq:25} we have
$\eta_{bi}V^i=A_{bk}u^k+B_b$, and the one-form
$\zeta_V:=\eta_{bi}V^i\,\mathrm du^b$ can be written as
\begin{equation}
  \label{eq:linear-complex}
  \zeta_V=(A_{bk}u^k+B_b)\mathrm du^b=\tfrac12\mathcal{A}_{BC}p^{BC},
  \qquad \mathcal{A}_{hb}=A_{bh},\quad \mathcal{A}_{0b}=B_b,
\end{equation}
where $\mathcal{A}\in\wedge^2(\mathbb{R}^{n+1})^*$. Hence $\zeta_V$ is a linear
function of the Pl\"ucker coordinates of the line, and $\{\zeta_V=0\}$ is a
linear line complex (see Table~\ref{tab:dictionary}). In what follows, these
objects will be the building blocks of the first-order operators that are
compatible with~$R$.

\subsection{Conditions of compatibility}
\label{sec:comp-betw-first}

This Subsection contains the computation of the Schouten bracket $[P,R]$,
and it is the technical core of Section~\ref{part:second}. After splitting the bracket
(Subsection~\ref{sec:splitting}) and recalling the
algorithm that brings a variational three-vector to a canonical form
(Subsection~\ref{sec:algorithm}), we compute the summands of $[P,R]$
(Subsection~\ref{sec:three-vector-p}) and we reduce separately its nonlocal
part (Subsection~\ref{sec:nonlocal-part}) and its local part
(Subsection~\ref{sec:local-part}). The vanishing of the nonlocal part is
equivalent to the requirement that the tail of $P$ consists of Hamiltonian
systems of $R$ (Theorem~\ref{th:nonlocal} and Corollary~\ref{cor:tails}); the
vanishing of the local part yields three further conditions
(Theorem~\ref{th:allcond}). The sufficiency of these
conditions is proved by checking that all the remaining coefficients of the
three-vector vanish as a consequence of them.

The reader who is not interested in
the details of the computation can go directly to these statements and to
Subsection~\ref{sec:first-consequences}, where the first consequences are
drawn.

\subsubsection{The splitting of $[P,R]$}
\label{sec:splitting}
Using the definition of the Schouten bracket recalled in
Subsection~\ref{sec:conj-struct-g_1}, it is convenient to split $P$ into its local and nonlocal parts, $P = L + N$,
where
\begin{gather*}
  L= g^{ij}\ddx{} + \Gamma^{ij}_k u^k_{x},\quad
  N= c^{\alpha\beta}N_{\alpha\beta}, \quad N_{\alpha\beta}=
  w^i_{\alpha k}u^k_{x}\ddx{-1}w^j_{\beta h}u^h_{x},
\end{gather*}
so that
\begin{gather*}
  [P,R] = [L,R] + [N,R],
\end{gather*}
with
\begin{align}
  \label{eq:8}
   &[L,R](\psi^1,\psi^2)(\psi^3) =
     \ell_{L,\psi^1}(R(\psi^2))(\psi^3) +  \ell_{R,\psi^1}(L(\psi^2))(\psi^3)
     + \text{cyclic}(\psi^1,\psi^2,\psi^3),
  \\
  \label{eq:9}
   &[N,R](\psi^1,\psi^2)(\psi^3) =
     \ell_{N,\psi^1}(R(\psi^2))(\psi^3) + \ell_{R,\psi^1}(N(\psi^2))(\psi^3) +
     \text{cyclic}(\psi^1,\psi^2,\psi^3).
\end{align}

The building blocks of the computation are the linearisations of $L$, $N$ and
$R$:
\begin{gather*}
  \ell_{L,\psi^1}(\varphi) = g^{ij}_{,k}\ddx{}\psi^1_j\varphi^k +
    (\Gamma^{ij}_{h,k}u^h_x\varphi^k + \Gamma^{ij}_{h}\ddx{}\varphi^h)\psi^1_j,
  \\
  \ell_{N_{\alpha\beta},\psi^1}(\varphi) = (w^i_{\alpha k,l}u^k_x\varphi^l +
    w^i_{\alpha k}\partial_x\varphi^k)
    \tilde \psi^1_\beta +
    (w^i_{\alpha h}u^h_x\partial_x^{-1}(w^j_{\beta h,l}u^h_x\varphi^l +
    w^j_{\beta h}\partial_x\varphi^h)\psi^1_j),
  \\
  \ell_{R,\psi^1}(\varphi) = \eta^{ij}_{,k}\varphi^k\ddx{2}\psi^1_j +
    \eta^{ij}_{,kh}u^h_x\varphi^k\partial_x\psi^1_j
    +  \eta^{ij}_{,h}\partial_x\varphi^h\partial_x\psi^1_j
\end{gather*}
where $\tilde{\psi}^i_\alpha := \ddx{-1}(w^j_{\alpha k} u^k_x \psi^i_j)$.

In order to compute the components of the three-vector~$[P,R]$ we use the
algorithm developed in~\cite{CLV19} (see also~\cite{m.20:_weakl_poiss}). Then
we gradually simplify the coefficients of the three-vector by means of the
Hamiltonian properties of~$P$ and~$R$. This leaves us with a set of conditions
whose vanishing is equivalent to the compatibility of~$P$ and~$R$.

\subsubsection{The algorithm}
\label{sec:algorithm}

Since the variational Schouten bracket is defined up to total $x$-derivatives,
the coefficients of the three-vector $[P,R]$ are not uniquely determined, and
we need to select a canonical representative. The algorithm of~\cite{CLV19}
consists of two steps.

In the first step, all summands linear in the $\tilde{\psi}^i_\alpha$'s are
brought by integration by parts to the canonical form
$c^{jp}\tilde{\psi}^a_{\alpha}\ddx{n}\psi^b_j\psi^c_p$, with
$(a,b,c)\in\{(1,2,3),(3,1,2),(2,3,1)\}$; the local terms created in the
process are added to the local part ($[P,R]$ contains no terms quadratic in
the $\tilde{\psi}^i_\alpha$'s). In the second step, the local part is brought,
again by integration by parts, to a form of order zero in~$\psi^3$, that is,
to a sum of terms $c^{ijp}\,\ddx{m}\psi^1_i\,\ddx{n}\psi^2_j\,\psi^3_p$.

\subsubsection{The three-vector \texorpdfstring{$[P,R]$}{[P,R]}:
  preparatory calculations}
\label{sec:three-vector-p}

The three-vector is the sum of the four summands
$\ell_{L,\psi^1}(R(\psi^2))(\psi^3)$, $\ell_{R,\psi^1}(L(\psi^2))(\psi^3)$,
$\ell_{N_{\alpha\beta},\psi^1}(R(\psi^2))(\psi^3)$,
$\ell_{R,\psi^1}(N_{\alpha\beta}(\psi^2))(\psi^3)$ and of their cyclic
permutations; each summand is obtained by substituting the expressions of
$R(\psi)$, $L(\psi)$, $N_{\alpha\beta}(\psi)$ in the linearisations above and
expanding the total derivatives.

\subsubsection{The nonlocal part}
\label{sec:nonlocal-part}

We now apply the algorithm. Its first step brings all summands that are
linear in nonlocal expressions, \emph{i.e.} the summands in $T_n=[N,R]$, to
the form
\begin{equation*}
  c(u^i,u^i_\sigma)^{jp}\, \tilde{\psi}^a\ddx{n}\psi^b_j\psi^c_p,
\end{equation*}
where $(a,b,c)$ is one of $(1,2,3)$, $(3,1,2)$, $(2,3,1)$. The result splits
as $T_n=T_{nn}+T_{ln}$, where $T_{nn}$ contains all nonlocal terms and
$T_{ln}$ contains all local terms obtained after the first step. In practice,
we proceed as follows:
\begin{enumerate}
\item we apply the first step of the algorithm to the purely nonlocal part of
  \begin{equation}
    \label{eq:11}
    \ell_{N_{\alpha\beta},\psi^1}(R(\psi^2))(\psi^3)
    + \ell_{R,\psi^1}(N_{\alpha\beta}(\psi^2))(\psi^3);
  \end{equation}
\item the local terms in~\eqref{eq:11} are added, after a cyclic permutation of
  their arguments, to $T_l=[L,R]$ for the second step of the algorithm;
\item the nonlocal terms in \eqref{eq:11} yield the nonlocal part of the
  three-vector.
\end{enumerate}

Since the canonical form of the nonlocal part is invariant under cyclic
permutations of the arguments, we reduce the nonlocal terms of~\eqref{eq:11}
to canonical form and add the cyclic permutations afterwards. The
coefficients of the nonlocal part of $[P,R]$ are the following:
\begin{itemize}
\item coefficient of $\tilde{\psi}^1_\alpha\ddx{3}\psi^2_j\psi^3_p$:
  \begin{gather*}
    c^{\alpha\beta}\big(w^p_{\beta k}\eta^{kj} + \eta^{kp} w^j_{\beta k}\big);
  \end{gather*}
\item coefficient of $\tilde{\psi}^1_\alpha\ddx{2}\psi^2_j\psi^3_p$:
  \begin{gather*}
  c^{\alpha\beta}\big( w^p_{\beta k,l}u^k_x\eta^{lj}
   + w^p_{\beta k}\partial_x(\eta^{kj})
   + w^p_{\beta k}\eta^{kj}_{,m}u^m_x
   - w^j_{\beta m,l}u^m_x\eta^{lp}
   \\
   -  w^j_{\beta h}\partial_x(\eta^{hp})
   + 3\partial_x\big(w^j_{\beta h}\eta^{hp}\big)
   - w^j_{\beta h}\eta^{hp}_{,m}u^m_x
   + \eta^{jp}_{,k} w^k_{\beta m}u^m_{x}\big);
  \end{gather*}
\item coefficient of $\tilde{\psi}^1_\alpha\ddx{}\psi^2_j\psi^3_p$:
  \begin{gather*}
   c^{\alpha\beta}\Big( w^p_{\beta k,l}u^k_x \eta^{lj}_{,h}u^h_x
   + w^p_{\beta k}\partial_x(\eta^{kj}_{,m}u^m_x)
     - 2\partial_x\big( w^j_{\beta m,l}u^m_x\eta^{lp}+w^j_{\beta h}\partial_x(\eta^{hp})\big)
    + w^j_{\beta m,l}u^m_x\eta^{lp}_{,k}u^k_x
    + 3\ddx{2}\big(w^j_{\beta h}\eta^{hp}\big)
  \\
   + w^j_{\beta h}\partial_x(\eta^{hp}_{,m}u^m_x)
   - 2\partial_x\big(w^j_{\beta h}\eta^{hp}_{,m}u^m_x\big)
   + 2 \partial_x\big(\eta^{jp}_{,k} w^k_{\beta m}u^m_{x}\big)
   -\eta^{jp}_{,kh}u^h_xw^k_{\beta m}u^m_{x}
   - \eta^{jp}_{,k}\partial_x(w^k_{\beta m}u^m_{x})\Big);
  \end{gather*}
\item coefficient of $\tilde{\psi}^1_\alpha\psi^2_j\psi^3_p$:
  \begin{gather*}
   c^{\alpha\beta}\Big(\ddx{2}\big(\eta^{jp}_{,k} w^k_{\beta m}u^m_{x}\big)
   - \ddx{2}\big( w^j_{\beta m,l}u^m_x\eta^{lp}\big)
    + \partial_x\big(w^j_{\beta m,l}u^m_x\eta^{lp}_{,k}u^k_x)
    -  \ddx{2}\big(w^j_{\beta h}\partial_x(\eta^{hp})\big)
  \\
    + \ddx{3}\big(w^j_{\beta h}\eta^{hp}\big)
    + \partial_x\big(w^j_{\beta h}\partial_x(\eta^{hp}_{,m}u^m_x)\big)
   - \partial^2_x\big(w^j_{\beta h}\eta^{hp}_{,m}u^m_x\big)
   -\partial_x\big( \eta^{jp}_{,kh}u^h_xw^k_{\beta m}u^m_{x}\big)
   -\partial_x\big(  \eta^{jp}_{,k}\partial_x(w^k_{\beta m}u^m_{x})\big)\Big).
  \end{gather*}
\end{itemize}

The three-vector vanishes if and only if all these coefficients vanish.
The first one yields the algebraic condition~\eqref{eq:w_eta} below. The
other coefficients are differential polynomials in $u$, and each of their
coefficients must vanish separately; we now show that this gives only two
further conditions. The coefficient of~$u^k_{xxx}$ in the coefficient of
$\tilde{\psi}^1_\alpha\psi^2_j\psi^3_p$ yields
\[
w^j_{\beta k,l}=w^j_{\beta l,k}.
\]
Then, the coefficient of~$u^k_{xx}$ in the coefficient of
$\tilde{\psi}^1_\alpha\ddx{}\psi^2_j\psi^3_p$ yields
\[
w^j_{\beta k,l}\eta^{lp}+w^p_{\beta l}\eta^{lj}_{,k}+w^l_{\beta k}\eta^{jp}_{,l}=0.
\]
As a consequence, the coefficient of $\tilde{\psi}^1_\alpha\ddx{2}\psi^2_j\psi^3_p$
vanishes identically, and so does the coefficient of~$u^k_xu^l_x$ in the
coefficient of $\tilde{\psi}^1_\alpha\ddx{}\psi^2_j\psi^3_p$.

Finally, the
coefficient of $\tilde{\psi}^1_\alpha\psi^2_j\psi^3_p$ is
$c^{\alpha\beta}\partial_x\Phi^{jp}_\beta$, where $\Phi^{jp}_\beta$ is the
expression in round brackets, and $\Phi^{jp}_\beta=0$ identically
by~\eqref{eq:w_kl}. Indeed, put $W^k:=w^k_{\beta m}u^m_x$. The three terms
of~$\Phi^{jp}_\beta$ containing $\eta^{jp}_{,k}$ cancel, since
$\partial_x(\eta^{jp}_{,k}W^k)=\eta^{jp}_{,kh}u^h_xW^k
+\eta^{jp}_{,k}\partial_xW^k$. Next,
$\ddx{2}(w^j_{\beta h}\eta^{hp})-\partial_x(w^j_{\beta h}\partial_x\eta^{hp})
=\partial_x(w^j_{\beta h,l}u^l_x\eta^{hp})$, which cancels with
$-\partial_x(w^j_{\beta m,l}u^m_x\eta^{lp})$ by~\eqref{eq:w_kl}. Finally,
$w^j_{\beta h}\partial_x(\eta^{hp}_{,m}u^m_x)
-\partial_x(w^j_{\beta h}\eta^{hp}_{,m}u^m_x)
=-w^j_{\beta h,l}u^l_x\eta^{hp}_{,m}u^m_x$, which cancels with
$w^j_{\beta m,l}u^m_x\eta^{lp}_{,k}u^k_x$, again by~\eqref{eq:w_kl}.
We have proved the following result.

\begin{theorem}\label{th:nonlocal}
  The nonlocal part of $[P,R]$ vanishes if and only if the coefficients
  $w^p_{\alpha k}$ fulfill the system
  \begin{subequations}\label{eq:29}
    \begin{gather}
      w^p_{\beta k}\eta^{kj} + \eta^{kp} w^j_{\beta k}=0,\label{eq:w_eta}\\
      w^j_{\beta k,l}=w^j_{\beta l,k},\label{eq:w_kl}\\
      w^j_{\beta k,l}\eta^{lp}+w^p_{\beta l}\eta^{lj}_{,k}+w^l_{\beta
        k}\eta^{jp}_{,l}=0\label{eq:w_der}.
    \end{gather}
  \end{subequations}
\end{theorem}

\begin{corollary}\label{cor:tails}
  For every~$p$ and~$\alpha$ there exists a function~$W^p_\alpha$ such that
  $w^p_{\alpha k}=W^p_{\alpha, k}$. The system of conservation laws
  $u^p_t=(W^p_\alpha)_x$ is Hamiltonian with respect to~$R$, hence
  \begin{equation}
    \label{eq:6}
    W^i_\alpha=\eta^{ij}(A_{\alpha jk}u^k+B_{\alpha j}),\qquad
    A_{\alpha jk}=-A_{\alpha kj}.
  \end{equation}
\end{corollary}
\begin{proof}
  The existence of $W^p_\alpha$ follows from~\eqref{eq:w_kl}. The remaining
  equations~\eqref{eq:w_eta} and~\eqref{eq:w_der} coincide
  with~\eqref{eq:18} and~\eqref{eq:21} for $V^i=W^i_\alpha$, whose general
  solution is~\eqref{eq:25}.
\end{proof}

In other words, the nonlocal tail of a first-order operator $P$ compatible
with~$R$ is built from Hamiltonian systems of~$R$, that is, in view of
Section~\ref{sec:proj-second-order}, from linear line complexes.

\subsubsection{The local part}
\label{sec:local-part}

The local part of the three-vector $[P,R]$ after the first step of the
algorithm is the sum of~$T_l=[L,R]$ and of the local part $T_{ln}$ of $[N,R]$.
We now carry out the second step of the algorithm, by integrating by parts all
terms of the type
\begin{equation*}
  c(u^i,u^i_\sigma)^{ijp}\partial_x^m\psi^1\partial_x^n\psi^2_j
  \partial^k_x\psi^3_p,\qquad k>0.
\end{equation*}
After this step the three-vector is a sum of terms of the form
$c^{ijp}\,\ddx{m}\psi^1_i\,\ddx{n}\psi^2_j\,\psi^3_p$, and it vanishes if and
only if all the coefficients $c^{ijp}$ vanish. Adding the cyclic permutations to the expressions computed in
Subsection~\ref{sec:three-vector-p}, we obtain
\begin{align*}
T_l= &\
  \left( \Gamma^{jp}_{k}\eta^{ki} -g^{jp}_{,k}\eta^{ki}  -\Gamma^{ij}_{k}\eta^{kp}\right)\ddx{3}\psi^1_i\psi^2_j\psi^3_p
   \\&  +\left(g^{ij}_{,k}\eta^{kp}+ \Gamma^{pi}_{k}\eta^{kj} -\Gamma^{ij}_{k}\eta^{kp}\right)\psi^1_i\ddx{3}\psi^2_j\psi^3_p
\\&  +\left(  g^{ij}_{,k}\eta^{kp}-g^{jp}_{,k}\eta^{ki} -3\Gamma^{ij}_{k}\eta^{kp}
 + \eta^{pi}_{,k}g^{kj}+ \eta^{jp}_{,k}g^{ki}+  \eta^{ij}_{,k}g^{kp}\right)\ddx{2}\psi^1_i\partial_x\psi^2_j\psi^3_p
\\& +\left(g^{pi}_{,k}\eta^{kj}+2g^{ij}_{,k}\eta^{kp}-3\Gamma^{ij}_{k}\eta^{kp}
+  \eta^{pi}_{,k}g^{kj} + \eta^{jp}_{,k}g^{ki}+\eta^{ij}_{,k}g^{kp}\right)\ddx{}\psi^1_i\ddx{2}\psi^2_j\psi^3_p
 \\&   + \left(
 (\eta^{ki}\Gamma^{jp}_{h,k}
{+} \eta^{kp}\Gamma^{ij}_{h,k}
 {+} \eta^{pi}_{,k}\Gamma^{kj}_h)u^h_x
 -\ddx{} (
    g^{jp}_{,k}\eta^{ki}
 +3\Gamma^{ij}_{k}\eta^{kp}
  )
 +(\Gamma^{jp}_{k}-\Gamma^{pj}_{k})\ddx{}(\eta^{ki})
 +2\Gamma^{ij}_{k}\ddx{}(\eta^{kp})
\right)\ddx{2}\psi^1_i\psi^2_j\psi^3_p
\\& + \left(
  (\eta^{kj}\Gamma^{pi}_{h,k}
{+} \eta^{kp}\Gamma^{ij}_{h,k}
  {+}\eta^{jp}_{,k}\Gamma^{ki}_h)u^h_x
+\ddx{} (2g^{ij}_{,k}\eta^{kp}
 -3\Gamma^{ij}_{k}\eta^{kp})
+(\Gamma^{ij}_{k}-\Gamma^{ji}_{k})\ddx{}(\eta^{kp})
 + 2\Gamma^{pi}_{k}\ddx{}(\eta^{kj})
\right)\psi^1_i\ddx{2}\psi^2_j\psi^3_p
\\&  +\Big(
\left(g^{pi}_{,k}\eta^{kj}_{,h}
-g^{jp}_{,k}\eta^{ki}_{,h}
-g^{ij}_{,k}\eta^{kp}_{,h}\right)u^h_x
+\left(\eta^{jp}_{,k}\Gamma^{ki}_h
+\eta^{pi}_{,k}\Gamma^{kj}_h
-\eta^{ij}_{,k}\Gamma^{kp}_h\right)u^h_x
\\&   \quad
-4\ddx{}( \Gamma^{ij}_{k})\eta^{kp}
+2\ddx{} (\Gamma^{ji}_{k}\eta^{kp})
+2 \Gamma^{ij}_{h,k}u^h_x\eta^{kp}
+\partial_x(\eta^{pi}_{,k}g^{kj}+\eta^{jp}_{,k}g^{ki}+\eta^{ij}_{,k}g^{kp})
\Big)\ddx{}\psi^1_i\ddx{}\psi^2_j\psi^3_p
\\&  +\Big(
 2 \ddx{}(\Gamma^{ij}_{h,k}u^h_x\eta^{kp})
 -3\ddx{}( \Gamma^{ij}_{k,h}u^h_x\eta^{kp})
 -\ddx{} (g^{jp}_{,k}\eta^{ki}_{,h}u^h_x)
+ \ddx{}(\eta^{pi}_{,k}\Gamma^{kj}_hu^h_x)
\\&   \quad
   + \Gamma^{jp}_{h,k}u^h_x\ddx{}(\eta^{ki})
 + \Gamma^{jp}_{k}\ddx{2}(\eta^{ki})
 +\left(\Gamma^{ij}_{k,h}-\Gamma^{ij}_{h,k}\right)u^h_x\ddx{}(\eta^{kp})
\Big)\partial_x\psi^1_i\psi^2_j\psi^3_p
\\&  +\Big(
2 \ddx{}(\Gamma^{ij}_{h,k}u^h_x\eta^{kp})
 -3\ddx{}(\Gamma^{ij}_{k,h}u^h_x\eta^{kp})
+\ddx{} (g^{ij}_{,kh}u^h_x\eta^{kp})
+ \partial_x(\eta^{jp}_{,k}\Gamma^{ki}_hu^h_x)
\\&   \quad
+ \Gamma^{pi}_{h,k}u^h_x\ddx{}(\eta^{kj})
 + \Gamma^{pi}_{k}\ddx{2}(\eta^{kj})
+\left(\Gamma^{ij}_{k,h}-\Gamma^{ij}_{h,k}\right)u^h_x\ddx{}(\eta^{kp})
\Big)\psi^1_i\partial_x\psi^2_j\psi^3_p
\\&
+\ddx{}\left(\ddx{}\left(\left(\Gamma^{ij}_{h,k}-\Gamma^{ij}_{k,h}\right)u^h_x\right)\eta^{kp}\right)\psi^1_i\psi^2_j\psi^3_p
\end{align*}
and the local part $T_{ln}$ of $[N,R]$ is described in the following
Lemma.

\begin{lemma}\label{lem:Tln}
  Assume that the conditions~\eqref{eq:29} of Theorem~\ref{th:nonlocal}
  hold, and let
  \begin{equation}
    \label{eq:KH}
    K^{ijp}:=-c^{\alpha\beta}w^i_{\alpha l}\eta^{lj}w^p_{\beta h}u^h_x,
    \qquad
    H^{ij}_k:=-c^{\alpha\beta}\big(w^i_{\alpha k}w^j_{\beta h}
    -w^j_{\alpha k}w^i_{\beta h}\big)u^h_x .
  \end{equation}
  Then the nonlocal terms of $[N,R]$ cancel, so that $[N,R]$ coincides with
  its local part $T_{ln}$, and
  \begin{equation}
    \label{eq:NR-local}
    [N,R](\psi^1,\psi^2)(\psi^3)\simeq\sum_{\mathrm{cyc}}\Big(
    K^{ijp}\,\psi^1_{i,x}\psi^2_{j,x}\psi^3_p
    +H^{ij}_k\,\partial_x\big(\eta^{kl}\psi^1_{l,x}\big)\,
    \psi^2_i\psi^3_j\Big),
  \end{equation}
  where the sum is extended to the cyclic permutations of the labels
  $(1,2,3)$ of the covectors and, as in the definition of
  Subsection~\ref{sec:conj-struct-g_1}, $\simeq$ denotes equality up to
  total $x$-derivatives. In reduced form,
  \begin{align*}
    T_{ln}={}&\big(-K^{pij}+H^{jp}_k\eta^{ki}+\eta^{kp}H^{ij}_k\big)
    \ddx{2}\psi^1_i\psi^2_j\psi^3_p
    +\big(-K^{jpi}+H^{pi}_k\eta^{kj}+\eta^{kp}H^{ij}_k\big)
    \psi^1_i\ddx{2}\psi^2_j\psi^3_p\\
    &+\big(K^{ijp}-K^{jpi}-K^{pij}+2\eta^{kp}H^{ij}_k\big)
    \partial_x\psi^1_i\partial_x\psi^2_j\psi^3_p\\
    &+\big(-\partial_x K^{pij}+H^{jp}_k\partial_x\eta^{ki}
    +\partial_x(\eta^{kp})H^{ij}_k+2\eta^{kp}\partial_xH^{ij}_k\big)
    \partial_x\psi^1_i\psi^2_j\psi^3_p\\
    &+\big(-\partial_x K^{jpi}+H^{pi}_k\partial_x\eta^{kj}
    +\partial_x(\eta^{kp})H^{ij}_k+2\eta^{kp}\partial_xH^{ij}_k\big)
    \psi^1_i\partial_x\psi^2_j\psi^3_p
    +\partial_x\big(\eta^{kp}\partial_xH^{ij}_k\big)
    \psi^1_i\psi^2_j\psi^3_p .
  \end{align*}
\end{lemma}
\begin{proof}
  Recall that Schouten bracket expressions are densities defined up to total
  $x$-derivatives (Subsection~\ref{sec:conj-struct-g_1}): every equality
  below holds up to total $x$-derivatives, which we write $\simeq$, and
  integrating by parts means using $a\,\partial_xb\simeq-(\partial_xa)\,b$
  and $a\,\partial_x^{-1}b\simeq-(\partial_x^{-1}a)\,b$. Throughout the
  proof we put
  \[
    \chi_a^k:=\eta^{kj}\psi^a_{j,x},\qquad
    q^a_\beta:=w^j_{\beta h}u^h_x\psi^a_j,\qquad
    Q^a_\beta:=\partial_x^{-1}q^a_\beta,\qquad a=1,2,3,
  \]
  so that $(N\psi^a)^i=c^{\alpha\beta}w^i_{\alpha k}u^k_xQ^a_\beta$; since
  $\eta$ is skew-symmetric, $\eta^{jk}\psi^a_{j,x}=-\chi^k_a$.

  By the definition of Subsection~\ref{sec:conj-struct-g_1}, after the
  relabelling $1\mapsto3$, $2\mapsto1$, $3\mapsto2$, which does not change
  the cyclic sum,
  \begin{equation*}
    [N,R](\psi^1,\psi^2)(\psi^3)\simeq\sum_{\mathrm{cyc}}\Big(
    \ell_{R,\psi^3}(N\psi^1)^i\psi^2_i+\ell_{N,\psi^3}(R\psi^1)^i\psi^2_i
    \Big).
  \end{equation*}

  \emph{The first summand.} Since $R(\psi)^i=\partial_x(\eta^{ij}\psi_{j,x})$,
  for every vector $\phi$, by~\eqref{eq:deta},
  \[
    \ell_{R,\psi^3}(\phi)^i\psi^2_i
    =\psi^2_i\,\partial_x\big(\eta^{ij}_{,m}\phi^m\psi^3_{j,x}\big)
    \simeq-\eta^{ij}_{,m}\psi^2_{i,x}\psi^3_{j,x}\phi^m
    =-T_{abm}\chi_2^a\chi_3^b\phi^m ;
  \]
  hence $\ell_{R,\psi^3}(N\psi^1)^i\psi^2_i\simeq-c^{\alpha\beta}T_{abm}
  w^m_{\alpha l}u^l_x\chi_2^a\chi_3^bQ^1_\beta$, which contains no local
  terms.

  \emph{The second summand.} Let $U^k:=(R\psi^1)^k=\partial_x\chi_1^k$. The
  linearization of $q^a_\alpha$ in the direction~$U$ is
  $\ell_{q^a_\alpha}(U)=\big(w^i_{\alpha l,k}u^l_xU^k
  +w^i_{\alpha k}\partial_xU^k\big)\psi^a_i$, and $\ell_{Q^a_\alpha}(U)
  =\partial_x^{-1}\ell_{q^a_\alpha}(U)$. Therefore, integrating by parts
  the operator $\partial_x^{-1}$ and using the symmetry of $c^{\alpha\beta}$,
  \[
    \ell_{N,\psi^3}(U)^i\psi^2_i
    =c^{\alpha\beta}\big(\ell_{q^2_\alpha}(U)\,Q^3_\beta
    +q^2_\alpha\,\partial_x^{-1}\ell_{q^3_\beta}(U)\big)
    \simeq c^{\alpha\beta}\big(\ell_{q^2_\alpha}(U)\,Q^3_\beta
    -\ell_{q^3_\alpha}(U)\,Q^2_\beta\big).
  \]
  We integrate by parts the terms containing $\partial_xU^k$, using
  $\partial_xQ^a_\beta=q^a_\beta$, and we use~\eqref{eq:w_kl}. The local
  terms so obtained are
  \begin{equation*}
    -c^{\alpha\beta}U^k\big(w^i_{\alpha k}\psi^2_iq^3_\beta
    -w^i_{\alpha k}\psi^3_iq^2_\beta\big)
    =H^{ij}_k\,\chi^k_{1,x}\,\psi^2_i\psi^3_j,
  \end{equation*}
  and the remaining terms are
  $-c^{\alpha\beta}U^kw^i_{\alpha k}\big(\psi^2_{i,x}Q^3_\beta
  -\psi^3_{i,x}Q^2_\beta\big)$. Let
  $\omega_{\alpha bk}:=\eta_{bi}w^i_{\alpha k}$, which is skew-symmetric
  in $b$, $k$ by~\eqref{eq:w_eta}. Since
  $-w^i_{\alpha k}\psi^a_{i,x}=\omega_{\alpha bk}\chi_a^b$, after the
  cyclic sum the terms containing~$Q^3_\beta$ are
  \begin{equation*}
    c^{\alpha\beta}\omega_{\alpha bk}\big(\chi^k_{1,x}\chi_2^b
    -\chi^k_{2,x}\chi_1^b\big)Q^3_\beta
    \simeq-c^{\alpha\beta}\Big(\omega_{\alpha bk,l}u^l_x\chi_1^k\chi_2^b
    Q^3_\beta+\omega_{\alpha bk}\chi_1^k\chi_2^b\,q^3_\beta\Big),
  \end{equation*}
  where we used
  $\omega_{\alpha bk}(\chi^k_{1,x}\chi_2^b-\chi^k_{2,x}\chi_1^b)
  =\omega_{\alpha bk}\partial_x(\chi_1^k\chi_2^b)$ and integrated by parts.
  By~\eqref{eq:w_eta}, the local term
  $-c^{\alpha\beta}\omega_{\alpha bk}\chi_1^k\chi_2^bq^3_\beta$ equals
  $K^{ijp}\psi^1_{i,x}\psi^2_{j,x}\psi^3_p$.

  \emph{The nonlocal terms.} The terms containing $Q^3_\beta$, together
  with the first summand after a cyclic permutation of the labels (these
  are all the nonlocal terms of $[N,R]$), add up to
  $-c^{\alpha\beta}\mathcal{V}_{\alpha bkl}u^l_x\chi_1^k\chi_2^bQ^3_\beta$,
  with $\mathcal{V}_{\alpha bkl}:=\omega_{\alpha bk,l}-T_{mbk}w^m_{\alpha l}$.
  Using~\eqref{eq:deta} and~\eqref{eq:w_eta}, one finds that the
  contraction of the left-hand side of~\eqref{eq:w_der}, written for the
  index $\alpha$, with $\eta_{bj}\eta_{lp}$ is $-\mathcal{V}_{\alpha bkl}$;
  hence these terms vanish. Thus $[N,R]$ has no nonlocal terms, it is equal
  to $T_{ln}$, and~\eqref{eq:NR-local} is proved.

  \emph{The reduced form} is obtained by integrating by parts the
  derivatives of $\psi^3$ in~\eqref{eq:NR-local}. The term
  $K^{ijp}\psi^1_{i,x}\psi^2_{j,x}\psi^3_p$ is already reduced. In the term
  with the labels $(2,3,1)$ we have
  $K^{ijp}\psi^2_{i,x}\psi^3_{j,x}\psi^1_p
  \simeq-\partial_x(K^{ijp}\psi^2_{i,x}\psi^1_p)\psi^3_j$, and similarly
  for the labels $(3,1,2)$. The term $H^{ij}_k\chi^k_{1,x}\psi^2_i\psi^3_j$
  is reduced, and so is the term with the labels $(2,3,1)$, while
  $H^{ij}_k\chi^k_{3,x}\psi^1_i\psi^2_j
  \simeq\psi^3_p\,\partial_x\big(\eta^{kp}\partial_x(H^{ij}_k\psi^1_i
  \psi^2_j)\big)$. Expanding the derivatives and renaming the indices
  we obtain the stated formula.
\end{proof}

\subsubsection{The compatibility conditions}

We can now state the main result of this Subsection. The conditions are of
two kinds: a condition on the nonlocal tail of $P$, and three equations
relating the Christoffel symbols of $P$ with the leading coefficient of $R$.
The first two equations are algebraic in the Christoffel symbols, the third
one contains their first derivatives.

\begin{theorem}\label{th:allcond}
  The Hamiltonian operators $P$ and~$R$ are compatible if and only if
  \begin{enumerate}
    \item the coefficients $w^i_{\alpha k}u^k_x$ are total $x$-derivatives of
    functions $W^i_\alpha$, which are fluxes of first-order systems of
    conservation laws
    \begin{equation}
      \label{eq:27}
      u^i_t = (W^i_\alpha)_x = w^i_{\alpha k}u^k_x,\qquad i=1,\ldots,n,
    \end{equation}
    that are Hamiltonian with respect to $R$, \emph{i.e.} $w^i_{\alpha k}$
    fulfill the conditions~\eqref{eq:29};
    \item the following conditions hold:
      \begin{subequations}\label{eq:31}
        \begin{gather}
          \label{eq:24}
          \Gamma^{ij}_{k}\eta^{kp}+\Gamma^{pj}_{k}\eta^{ki}=0,
          \\
          \label{eq:26}
          \Gamma^{ij}_{k}\eta^{kp}
          +\Gamma^{jp}_{k}\eta^{ki}+\Gamma^{pi}_{k}\eta^{kj}
          =\eta^{ij}_{,k}g^{kp}+ \eta^{jp}_{,k}g^{ki}+  \eta^{pi}_{,k}g^{kj},
          \\
          \label{eq:30}
          (\Gamma^{ij}_{k,l} + c^{\alpha\beta}w^i_{\alpha k}w^j_{\beta
            l})\eta^{kp}=\Gamma^{kj}_l\eta^{pi}_{,k}-\Gamma^{pj}_k\eta^{ki}_{,l}.
        \end{gather}
      \end{subequations}
    \end{enumerate}
\end{theorem}
\begin{proof}
  The first part of the statement is Theorem~\ref{th:nonlocal} and
  Corollary~\ref{cor:tails}. Let us consider the local part $T_l+T_{ln}$ of
  the three-vector. We first prove that the conditions~\eqref{eq:31} are necessary:
  the terms of order three in the derivatives of $\psi^1$ and $\psi^2$
  yield~\eqref{eq:24} and~\eqref{eq:26}, and two of the terms of lower
  order yield~\eqref{eq:30}. Then we prove that all the remaining
  coefficients vanish as a consequence of these conditions. By
  Theorem~\ref{th:nonlocal} we may assume~\eqref{eq:29}, so that $T_{ln}$
  is given by Lemma~\ref{lem:Tln}. We shall use the tensors
  \begin{gather*}
    E^{ijp}:=\Gamma^{ij}_{k}\eta^{kp}+\Gamma^{pj}_{k}\eta^{ki},\qquad
    \Omega^{pi}_\alpha:=w^p_{\alpha k}\eta^{ki}+\eta^{kp}w^i_{\alpha k},\\
    E^{ijp}_h:=(\Gamma^{ij}_{k,h}+c^{\alpha\beta}w^i_{\alpha k}w^j_{\beta h})
    \eta^{kp}-\Gamma^{kj}_h\eta^{pi}_{,k}+\Gamma^{pj}_k\eta^{ki}_{,h},\\
    F^{ij}_{hk}:=\Gamma^{ij}_{h,k}-\Gamma^{ij}_{k,h}
    -c^{\alpha\beta}\big(w^i_{\alpha k}w^j_{\beta h}
    -w^j_{\alpha k}w^i_{\beta h}\big),
  \end{gather*}
  which measure the failure of~\eqref{eq:24}, \eqref{eq:w_eta},
  \eqref{eq:30} and~\eqref{eq:diff_der_Chris} below; note that
  $F^{ij}_{hk}u^h_x=(\Gamma^{ij}_{h,k}-\Gamma^{ij}_{k,h})u^h_x+H^{ij}_k$.

We denote by $C^{ijp}_{mn}$ the coefficient of
  $\ddx{m}\psi^1_i\ddx{n}\psi^2_j\psi^3_p$ in $T_l+T_{ln}$. The coefficients of $\ddx{3}\psi^1_i\psi^2_j\psi^3_p$ and
  of $\psi^1_i\ddx{3}\psi^2_j\psi^3_p$ reduce to the same condition,
  \begin{equation*}
    \Gamma^{pj}_{k}\eta^{ki}
    +\Gamma^{ij}_{k}\eta^{kp}=0,
  \end{equation*}
  which is~\eqref{eq:24}. The coefficient of
  $\ddx{2}\psi^1_i\ddx{1}\psi^2_j\psi^3_p$ reduces to
  \begin{gather}
    -\Gamma^{jp}_{k}\eta^{ki}
    -\Gamma^{pi}_{k}\eta^{kj}
    -\Gamma^{ij}_{k}\eta^{kp}
    + \eta^{pi}_{,k}g^{kj}
    + \eta^{jp}_{,k}g^{ki}
    +  \eta^{ij}_{,k}g^{kp}=0\label{eq:49},
  \end{gather}
  while, by the skew-symmetry of the three-vector, the coefficient of
  $\ddx{}\psi^1_i\ddx{2}\psi^2_j\psi^3_p$ gives the same condition with
  $i$, $j$ exchanged. By~\eqref{eq:24},
  $\Gamma^{ip}_{k}\eta^{kj}+\Gamma^{ji}_{k}\eta^{kp}+\Gamma^{pj}_{k}\eta^{ki}
  =-(\Gamma^{ij}_{k}\eta^{kp}+\Gamma^{jp}_{k}\eta^{ki}+\Gamma^{pi}_{k}\eta^{kj})$,
  so both are equivalent to the single
  condition~\eqref{eq:26}. We stress that the two cyclic sums appearing
  in~\eqref{eq:26} cannot be required to vanish separately: in
  Example~\ref{ex:projective} below we exhibit compatible pairs for which
  both sides of~\eqref{eq:26} are different from zero.

By the formula for $T_l$ and Lemma~\ref{lem:Tln},
  \begin{equation}
    \label{eq:C00}
    C^{ijp}_{00}=\partial_x\big(\eta^{kp}\partial_x(F^{ij}_{hk}u^h_x)\big),
  \end{equation}
  whose coefficient of $u^h_{xxx}$ is $\eta^{kp}F^{ij}_{hk}$. Hence
  $F=0$, that is
  \begin{gather}\label{eq:diff_der_Chris}
    \Gamma^{ij}_{h,k}- \Gamma^{ij}_{k,h}
    = c^{\alpha\beta}\left(w^j_{\beta h}w^i_{\alpha k}
      - w^i_{\beta h}w^j_{\alpha k}\right).
  \end{gather}

The coefficient of $u^h_{xx}$ in $C^{ijp}_{10}$ is
  \begin{equation*}
    -2F^{ji}_{hk}\eta^{kp}-E^{ijp}_{,h}+E^{pji}_h
    -c^{\alpha\beta}\,\Omega^{pi}_\alpha w^j_{\beta h}.
  \end{equation*}
  Since $E^{ijp}_h+E^{pji}_h=E^{ijp}_{,h}
  +c^{\alpha\beta}\Omega^{pi}_\alpha w^j_{\beta h}$, as one checks
  directly, by~\eqref{eq:24}, \eqref{eq:diff_der_Chris}
  and~\eqref{eq:w_eta} this coefficient equals $-E^{ijp}_h$, and we
  obtain
  \begin{gather}\label{Gamma_der_ww}
    (\Gamma^{ij}_{k,h} + c^{\alpha\beta}w^i_{\alpha k}w^j_{\beta h})\eta^{kp}=\Gamma^{kj}_h\eta^{pi}_{,k}-\Gamma^{pj}_k\eta^{ki}_{,h},
  \end{gather}
  namely~\eqref{eq:30}.

Moreover, \eqref{Gamma_der_ww} implies the
  condition~\eqref{eq:diff_der_Chris}. Indeed, lowering indices
  in~\eqref{Gamma_der_ww} we have
  \begin{gather*}
    \Gamma^{ij}_{k,l} + c^{\alpha\beta}w^i_{\alpha k}w^j_{\beta l}=\Gamma^{sj}_l\eta^{pi}_{,s}\eta_{pk}-\Gamma^{pj}_s\eta^{si}_{,l}\eta_{pk}=
    -\Gamma^{sj}_l\eta^{pi}\eta_{pk,s}-\Gamma^{pj}_k\eta^{si}\eta_{ps,l},
  \end{gather*}
  hence
  \begin{gather*}
    (\Gamma^{ij}_{k,l}+c^{\alpha\beta}w^i_{\alpha k}w^j_{\beta l}-\Gamma^{ij}_{l,k}-c^{\alpha\beta}w^i_{\alpha l}w^j_{\beta k})\eta_{im}=
    \\
    (-\Gamma^{sj}_l\eta^{pi}\eta_{pk,s}-\Gamma^{pj}_k\eta^{si}\eta_{ps,l}
    +\Gamma^{sj}_k\eta^{pi}\eta_{pl,s}+\Gamma^{pj}_l\eta^{si}\eta_{ps,k})\eta_{im}=
    \\
    -\Gamma^{sj}_l\eta_{mk,s}-\Gamma^{sj}_k\eta_{sm,l}
    +\Gamma^{sj}_k\eta_{ml,s}+\Gamma^{sj}_l\eta_{sm,k}=
    \\
    -\Gamma^{sj}_l\eta_{mk,s}-\Gamma^{sj}_k\eta_{sm,l}
    +\Gamma^{sj}_k\eta_{sm,l}+\Gamma^{sj}_l\eta_{mk,s}=0.
  \end{gather*}
  This proves that the conditions~\eqref{eq:31} are necessary.

  \emph{Sufficiency.} Let us assume condition~1, \eqref{eq:24},
  \eqref{eq:26} and~\eqref{eq:30}, so that $E^{ijp}=0$, $E^{ijp}_h=0$,
  $\Omega^{pi}_\alpha=0$ and, as we have just shown, $F^{ij}_{hk}=0$. Let
  $D^{ijp}$ be the difference between the left-hand side and the
  right-hand side of~\eqref{eq:26}. Using only the identity
  $g^{ij}_{,k}=\Gamma^{ij}_k+\Gamma^{ji}_k$, a direct computation gives
  \begin{gather*}
    C^{ijp}_{30}=-E^{ijp},\qquad
    C^{ijp}_{21}=-D^{ijp}+E^{jip}-E^{ijp},\\
    C^{ijp}_{20}=\big(\eta^{ki}F^{jp}_{hk}+\eta^{kp}F^{ij}_{hk}
    -E^{ijp}_h+c^{\alpha\beta}\Omega^{pi}_\alpha w^j_{\beta h}\big)u^h_x
    -\partial_xE^{ijp},\\
    \begin{aligned}
      C^{ijp}_{01}={}&2\partial_x\big(F^{ij}_{hk}u^h_x\eta^{kp}\big)
      -F^{ij}_{hk}u^h_x\,\partial_x\eta^{kp}
      +F^{pi}_{hk}u^h_x\,\partial_x\eta^{kj}\\
      &+\partial_x^2E^{jip}-\partial_x\big(E^{pij}_hu^h_x\big)
      +c^{\alpha\beta}\partial_x\big(\Omega^{pj}_\alpha w^i_{\beta h}u^h_x
      \big),
    \end{aligned}
  \end{gather*}
  and $C^{ijp}_{00}$ is given by~\eqref{eq:C00}. For instance, in
  $C^{ijp}_{20}$ we replace the derivatives $\Gamma^{jp}_{h,k}$,
  $\Gamma^{ij}_{h,k}$ by means of the definition of $F$, the term
  $\Gamma^{pj}_{k,h}\eta^{ki}$ by means of $E^{ijp}_{,h}$, and the term
  $\Gamma^{ij}_{k,h}\eta^{kp}$ by means of $E^{ijp}_h$: all the terms
  containing the Christoffel symbols cancel, and the products of the $w$'s
  coming from $T_l$ and from $T_{ln}$ add up to
  $c^{\alpha\beta}\Omega^{pi}_\alpha w^j_{\beta h}u^h_x$. The computation
  of $C^{ijp}_{01}$ is similar: one uses~\eqref{eq:24} in the form
  $\Gamma^{ji}_k\eta^{kp}=E^{jip}-\Gamma^{pi}_k\eta^{kj}$, and the terms
  containing $H^{ij}_k$ cancel with those of $T_{ln}$. Hence
  $C_{30}$, $C_{21}$, $C_{20}$, $C_{01}$ and $C_{00}$ vanish.

  The remaining coefficients vanish by the skew-symmetry of the
  three-vector. Exchanging~$\psi^1$ and~$\psi^2$ we obtain
  $C^{ijp}_{mn}=-C^{jip}_{nm}$, hence $C_{03}$, $C_{12}$, $C_{02}$ and
  $C_{10}$ vanish. Exchanging~$\psi^1$ and~$\psi^3$, integrating by parts
  the derivatives of $\psi^3$ and comparing the coefficients of
  $\partial_x\psi^1\partial_x\psi^2\psi^3$, we obtain
  \begin{equation*}
    C^{pji}_{11}=C^{ijp}_{11}-2\partial_xC^{ijp}_{21}-2C^{ijp}_{20}
    +6\partial_xC^{ijp}_{30}=C^{ijp}_{11}.
  \end{equation*}
  Thus $S^{ijp}:=C^{ijp}_{11}$ is skew-symmetric with respect to $i$, $j$
  and symmetric with respect to $i$, $p$, and
  $S^{ijp}=S^{pji}=-S^{jpi}=-S^{ipj}=S^{pij}=S^{jip}=-S^{ijp}$, so that
  $C_{11}=0$. Therefore $[P,R]=0$.
\end{proof}

The following example shows that the two sides of~\eqref{eq:26} need not
vanish separately. It uses the projective reciprocal
transformations of Subsection~\ref{sr:sec:projective} and
Theorem~\ref{sr:thm:ferapontov}, which produces compatible pairs with
non-constant $\eta$ from pairs with constant coefficients.

\begin{example}\label{ex:projective}
  Let $n\ge4$ be even, let $\eta^0_{ij}$ be a constant non-degenerate
  skew-symmetric matrix, let $g_0^{ij}$ be a constant non-degenerate
  symmetric matrix, and let $b_i$ be a non-zero constant covector such that
  $g_0^{ij}b_ib_j=0$. Set $b^i:=g_0^{ij}b_j$, $s:=1-b_ku^k$,
  $y_i:=\eta^0_{ik}u^k$, and
  \begin{equation*}
    \eta_{ij}:=s\,\eta^0_{ij}-b_iy_j+b_jy_i,\qquad
    g^{ij}:=g_0^{ij}-b^iu^j-b^ju^i .
  \end{equation*}
  In a neighbourhood of $u=0$, let $R=\ddx{}\eta^{ij}\ddx{}$, where
  $(\eta^{ij})=(\eta_{ij})^{-1}$, and let $P$ be the local operator
  $P^{ij}=g^{ij}\ddx{}-b^ju^i_x$. Then $P$ and $R$ are compatible
  Hamiltonian operators, and both sides of~\eqref{eq:26} are different from
  zero.

  Indeed, consider the operators with constant coefficients
  $P_0=g_0^{ij}\ddx{}$ and $R_0=\ddx{}(\eta^0)^{ij}\ddx{}$, which are
  compatible, and the projective reciprocal
  transformation~\eqref{sr:eq:projective} with $a^0=1+b_ju^j$ and
  $Q=u/a^0$, so that $a^0_j=b_j$, $a^i=u^i$, $w=u/a^0$ and $1-b_kw^k=1/a^0$. Then
  $a^0Q^i_{,k}=\delta^i_k-w^ib_k$ and
  $\frac1{a^0}\frac{\partial u^i}{\partial w^k}=\delta^i_k+a^0\,w^ib_k$. By item~1 of
  Theorem~\ref{sr:thm:ferapontov}, $\tilde R=\Dy\circ\tilde S\circ\Dy$ with
  $\tilde S^{ij}=\frac1{a^0}(a^0)^2Q^i_{,k}\circ S^{kl}\circ(a^0)^2Q^j_{,l}$; comparing
  leading coefficients and using $\Dx=a^0\Dy$, the lower-index matrix of
  $\tilde R$ is $\tilde\eta_{ij}=(a^0)^{-3}\,\frac{\partial u^k}{\partial w^i}
  \frac{\partial u^l}{\partial w^j}\,\eta^0_{kl}$. Using
  $w^k\eta^0_{kl}w^l=0$, we get
  $\tilde\eta_{ij}=(a^0)^{-1}(\delta^k_i+a^0b_iw^k)(\delta^l_j+a^0w^lb_j)\eta^0_{kl}
  =s\,\eta^0_{ij}-b_iy_j+y_ib_j$, where now $s=1-b_kw^k$ and
  $y_i=\eta^0_{ik}w^k$. By~\eqref{sr:eq:gtilde},
  $\tilde g^{ij}=(\delta^i_k-w^ib_k)(\delta^j_l-w^jb_l)g_0^{kl}
  =g_0^{ij}-w^ib^j-b^iw^j+(g_0^{kl}b_kb_l)\,w^iw^j$.
  The structure formula of $P_0$ holds with
  $r^{ij}=\frac12g_0^{ij}$ and no tails, so that in~\eqref{sr:eq:Ptilde} there are no
  $G_\alpha$, and $G_r^i=\frac12b^i-\frac12(g_0^{kl}b_kb_l)\,w^i$
  by~\eqref{sr:eq:GF}; hence the nonlocal part of $\tilde P$ is
  $-(g_0^{ij}b_ib_j)\,w_y\,\partial_y^{-1}\circ w_y$. Under the assumption
  $g_0^{ij}b_ib_j=0$, after renaming $w$ as $u$, $\tilde R=R$ and $\tilde P$
  is the local operator with metric $g$; its Christoffel symbols are those
  of $P$, since $\Gamma^{ij}_k=-b^j\delta^i_k$ fulfil
  $\Gamma^{ij}_k+\Gamma^{ji}_k=g^{ij}_{,k}$ and
  $g^{is}\Gamma^{jk}_s=-g^{ij}b^k$ is symmetric in $i$, $j$. By
  Theorem~\ref{sr:thm:ferapontov}, $P$ and $R$ are compatible Hamiltonian
  operators, and~\eqref{eq:26} holds.

  It remains to show that the left-hand side of~\eqref{eq:26} does not
  vanish. We have $\eta_{xi}\eta_{yj}\Gamma^{ij}_k=-\eta_{xk}\nu_y$, where
  $\nu_y:=\eta_{yj}b^j$ is a non-zero covector. As in the proof of
  Theorem~\ref{th:allcond}, the left-hand side of~\eqref{eq:26}, contracted
  with $\eta_{xi}\eta_{yj}\eta_{kp}$, is
  $\eta_{xk}\nu_y+\eta_{yx}\nu_k+\eta_{ky}\nu_x$, \emph{i.e.} (up to a
  non-zero factor) the coefficient of the three-form $\omega\wedge\nu$,
  where $\omega=\eta_{ab}\,\mathrm{d}x ^a\wedge dx^b$ and $\nu=\nu_cdx^c$. This
  three-form does not vanish, because $\omega$ is non-degenerate and
  $n\ge4$.

  For instance, for $n=4$ one can take
  $g_0=\left(\begin{smallmatrix}0&I\\ I&0\end{smallmatrix}\right)$,
  $\eta^0=J^{-1}$ with
  $J=\left(\begin{smallmatrix}0&I\\-I&0\end{smallmatrix}\right)$ and
  $b=\mathrm du^1$, so that $b^i=\delta^i_3$ and $g_0^{ij}b_ib_j=0$.
\end{example}

\subsubsection{First consequences}
\label{sec:first-consequences}

We draw three consequences of Theorem~\ref{th:allcond}, which will be
used throughout Section~\ref{part:second}: the commutativity of a family of
matrices built from the Christoffel symbols
(Lemma~\ref{cor:assoc_alg}), a first-order identity for the metric
(Lemma~\ref{cor:dg}), and the fact that the metric of $P$, lowered by
means of $\eta$, is a Monge metric (Proposition~\ref{th:Monge}).

For every $j=1,\ldots,n$ let us introduce the matrix $M_{(j)}$ with entries
\begin{equation}
  \label{eq:Mj}
  (M_{(j)})^i{}_k := \Gamma^{ij}_k .
\end{equation}
Equivalently, the Christoffel symbols define a bilinear product on the
cotangent spaces of the space of dependent variables,
\begin{equation}
  \label{eq:product}
  (\xi\circ\zeta)_k := \xi_i\zeta_j\Gamma^{ij}_k .
\end{equation}

\begin{lemma}\label{cor:assoc_alg}
  If $P$ and $R$ are compatible, then
  \begin{equation}\label{eq:232}
    \Gamma^{ij}_s\Gamma^{sk}_l - \Gamma^{ik}_s \Gamma^{sj}_l = 0,
  \end{equation}
  \emph{i.e.} the matrices $M_{(j)}$ pairwise commute. Equivalently, the right multiplications of the
  product~\eqref{eq:product} commute:
  $(\xi\circ\zeta)\circ\theta=(\xi\circ\theta)\circ\zeta$.
\end{lemma}
\begin{proof}
  We recall that~\eqref{eq:diff_der_Chris} is a consequence
  of~\eqref{eq:30} (see the proof of Theorem~\ref{th:allcond}). Renaming
  the indices in~\eqref{eq:diff_der_Chris} and using the symmetry of
  $c^{\alpha\beta}$, we have
  \begin{equation*}
    \Gamma^{jk}_{s,l}-\Gamma^{jk}_{l,s}
    =c^{\alpha\beta}\big(w^j_{\alpha l}w^k_{\beta s}
    -w^j_{\alpha s}w^k_{\beta l}\big),
  \end{equation*}
  so that the terms containing the derivatives of the Christoffel symbols on
  the left-hand side of the curvature condition~\eqref{eq:curv} cancel with
  its right-hand side. What is left is
  $\Gamma^{ij}_s\Gamma^{sk}_{l}-\Gamma^{sj}_l\Gamma^{ik}_{s}=0$, which
  is~\eqref{eq:232}. The last
  statement follows from
  $((\xi\circ\zeta)\circ\theta)_l=\xi_i\zeta_j\theta_k\Gamma^{ij}_s\Gamma^{sk}_l$.
\end{proof}

\begin{lemma}\label{cor:dg}
  The following identity is a consequence of~\eqref{eq:26}:
  \begin{gather}\label{eq:53}
    g^{ij}_{,k}\eta^{kp}+g^{jp}_{,k}\eta^{ki}+g^{pi}_{,k}\eta^{kj}=0.
  \end{gather}
\end{lemma}
\begin{proof}
  It is enough to add~\eqref{eq:26} to the same equation with the indices $i$
  and $j$ exchanged, and to use $g^{ij}_{,k}=\Gamma^{ij}_k+\Gamma^{ji}_k$: the
  right-hand side of~\eqref{eq:26} is skew-symmetric with respect to $i$, $j$,
  because $\eta$ is skew-symmetric.
\end{proof}

We recall that a (pseudo-)metric $f_{ij}$ is said to be a \emph{Monge metric}
if $f_{ij,k}+f_{jk,i}+f_{ki,j}=0$. Monge metrics are quadratic polynomials in
the affine coordinates, and they correspond to quadratic line complexes in the
Pl\"ucker embedding~\cite{FPV14}.

\begin{proposition}\label{th:Monge}
  If~\eqref{eq:26} holds, then the metric $f_{kh}:=\eta_{ki}\eta_{hj}g^{ij}$ is
  a Monge metric.
\end{proposition}
\begin{proof}
  We raise indices in the expression $f_{kh,l}+f_{lk,h}+f_{hl,k}$ and obtain
  \begin{gather*}
    \eta^{lx}\eta^{hy}\eta^{kz}(f_{kh,l}+f_{lk,h}+f_{hl,k})=
    \eta^{lx}\eta^{hy}\eta^{kz}((\eta_{ki}\eta_{hj}g^{ij})_{,l}
    +(\eta_{li}\eta_{kj}g^{ij})_{,h}+(\eta_{hi}\eta_{lj}g^{ij})_{,k})=\\
    \eta^{lx}\eta^{hy}\eta^{kz}(\eta_{ki}\eta_{hj}g^{ij}_{,l}+\eta_{li}\eta_{kj}g^{ij}_{,h}+\eta_{hi}\eta_{lj}g^{ij}_{,k})\\
    +\eta^{lx}\eta^{hy}\eta^{kz}(\eta_{ki,l}\eta_{hj}g^{ij}+\eta_{ki}\eta_{hj,l}g^{ij}
    +\eta_{li,h}\eta_{kj}g^{ij}+\eta_{li}\eta_{kj,h}g^{ij}
    +\eta_{hi,k}\eta_{lj}g^{ij}+\eta_{hi}\eta_{lj,k}g^{ij})=\\
    \eta^{kx}g^{zy}_{,k}+\eta^{ky}g^{xz}_{,k}+\eta^{kz}g^{yx}_{,k}\\
    +\eta^{lx}\eta^{hy}\eta^{kz}(\eta_{ki,l}\eta_{hj}+\eta_{ki}\eta_{hj,l}
    +\eta_{li,h}\eta_{kj}+\eta_{li}\eta_{kj,h}
    +\eta_{hi,k}\eta_{lj}+\eta_{hi}\eta_{lj,k})g^{ij}.
  \end{gather*}
  The first summand vanishes in view of~\eqref{eq:53}. Since $\eta_{ij,k}=T_{ijk}$
  is completely skew-symmetric, we have $\eta_{ij,k}=-\eta_{ik,j}$, so that
  the second summand can be rewritten as
  \begin{gather*}
    -\eta^{lx}\eta^{hy}\eta^{kz}(\eta_{kl,i}\eta_{hj}+\eta_{ki}\eta_{hl,j}
    +\eta_{lh,i}\eta_{kj}+\eta_{li}\eta_{kh,j}
    +\eta_{hk,i}\eta_{lj}+\eta_{hi}\eta_{lk,j})g^{ij}=\\
    -\eta^{lx}\eta^{hy}\eta^{kz}\eta_{kl,i}\eta_{hj}g^{ij}
    -\eta^{lx}\eta^{hy}\eta^{kz}\eta_{ki}\eta_{hl,j}g^{ij}
    -\eta^{lx}\eta^{hy}\eta^{kz}\eta_{lh,i}\eta_{kj}g^{ij}\\
    -\eta^{lx}\eta^{hy}\eta^{kz}\eta_{li}\eta_{kh,j}g^{ij}
    -\eta^{lx}\eta^{hy}\eta^{kz}\eta_{hk,i}\eta_{lj}g^{ij}
    -\eta^{lx}\eta^{hy}\eta^{kz}\eta_{hi}\eta_{lk,j}g^{ij}=\\
    \eta^{lx}\eta^{kz}\eta_{kl,s}g^{sy}
    +\eta^{lx}\eta^{hy}\eta_{hl,s}g^{zs}
    +\eta^{lx}\eta^{hy}\eta_{lh,s}g^{sz}
    +\eta^{hy}\eta^{kz}\eta_{kh,s}g^{xs}
    +\eta^{hy}\eta^{kz}\eta_{hk,s}g^{sx}
    +\eta^{lx}\eta^{kz}\eta_{lk,s}g^{ys},
  \end{gather*}
  where all terms cancel in pairs because of the skew-symmetry of~$\eta_{ij}$.
\end{proof}

The quadratic line complex associated with the Monge metric $f$ will be
described explicitly in Subsection~\ref{sec:projective}.

\subsection{The structure of the metric}
\label{sec:structure-g}

In this Subsection we integrate the conditions~\eqref{eq:24}
and~\eqref{eq:30}. The result, the structure formula
(Theorem~\ref{th:structure}), expresses the metric $g$ by means of fluxes of
Hamiltonian systems of $R$; as a consequence, the compatibility conditions
reduce to algebraic equations for finitely many constants
(Theorem~\ref{th:compcond_integrated} and Lemma~\ref{lem:G26}). Throughout
this Subsection we assume that condition~1 of Theorem~\ref{th:allcond}
holds, so that the functions $W^i_\alpha$ of Corollary~\ref{cor:tails} are
defined.

\begin{theorem}[Structure formula]\label{th:structure}
  If condition~1 of Theorem~\ref{th:allcond}, \eqref{eq:24}
  and~\eqref{eq:30} hold (in particular, if $P$ and $R$ are compatible),
  then there exist constants $A^j_{kh}=-A^j_{hk}$ and $B^j_k$ such that,
  setting $Z^j_k=A^j_{kh}u^h+B^j_k$ and $r^{ij}:=\eta^{ik}Z^j_k$,
  \begin{equation}
    \label{eq:Pstruct}
    g^{ij}=r^{ij}+r^{ji}-c^{\alpha\beta}W^i_\alpha W^j_\beta,\qquad
    \Gamma^{ij}_k=r^{ij}_{,k}-c^{\alpha\beta}w^i_{\alpha k}W^j_\beta,
  \end{equation}
  that is,
  \begin{equation}
    \label{eq:23}
    g^{ij} = \eta^{ik} Z^j_k + \eta^{jk}Z^i_k
    -c^{\alpha\beta}W^i_\alpha W^j_\beta .
  \end{equation}
  For every $j$ and every $\alpha$, the vectors $(r^{ij})_i$ and
  $(W^i_\alpha)_i$ are fluxes of Hamiltonian systems of $R$.
\end{theorem}
\begin{proof}
  The condition~\eqref{eq:diff_der_Chris}, which is a
  consequence of~\eqref{eq:30}, can be written in the conserved form
  \begin{gather*}
    0=\Gamma^{ij}_{h,k}- \Gamma^{ij}_{k,h}- c^{\alpha\beta}w^j_{\beta
      h}w^i_{\alpha k} + c^{\alpha\beta}w^i_{\beta h}w^j_{\alpha k}=
    \\
    (\Gamma^{ij}_{h}+ c^{\alpha\beta}w^i_{\beta h}W^j_{\alpha })_{,k}-
    (\Gamma^{ij}_{k}+ c^{\alpha\beta}W^j_{\beta }w^i_{\alpha k})_{,h}
    -c^{\alpha\beta}w^i_{\beta h,k}W^j_{\alpha }+c^{\alpha\beta}W^j_{\beta
    }w^i_{\alpha k,h},
  \end{gather*}
  where the last two terms cancel because $c^{\alpha\beta}$ is symmetric and
  because of~\eqref{eq:w_kl}. Hence there is a matrix of functions $r^{ij}$
  such that
  \begin{equation}\label{eq:16}
    \Gamma^{ij}_k + c^{\alpha\beta}w^i_{\alpha k} W^j_\beta = r^{ij}_{,k}.
  \end{equation}
  Adding~\eqref{eq:16} to the same identity with $i$ and $j$ exchanged and
  using~\eqref{eq:2}, we see that the two sides of
  \begin{equation}
    \label{eq:19}
    g^{ij} + c^{\alpha\beta}W^i_\alpha W^j_\beta = r^{ij} + r^{ji}
  \end{equation}
  have the same derivatives; since $r^{ij}$ is defined up to an additive
  constant, we may assume that~\eqref{eq:19} holds.

  By~\eqref{eq:24}
  and~\eqref{eq:w_eta}, $\eta^{lk}\Gamma^{ij}_{k}=-\eta^{ik}\Gamma^{lj}_{k}$
  and $\eta^{lk}w^{i}_{\alpha k}=-\eta^{ik}w^{l}_{\alpha k}$, so
  that~\eqref{eq:16} gives
  \begin{equation}
    \label{eq:122}
    \eta^{lk}r^{ij}_{,k} = - \eta^{ik}r^{lj}_{,k}.
  \end{equation}
  Rewriting~\eqref{eq:30} in terms of $r^{ij}$ by means of~\eqref{eq:16},
  \begin{gather*}
      (r^{ij}_{,kl} - c^{\alpha\beta}w^i_{\alpha kl}W^j_{\beta})\eta^{kp}
      =   (r^{kj}_{,l} - c^{\alpha\beta}w^k_{\alpha l} W^j_\beta)\eta^{pi}_{,k}
      - (r^{pj}_{,k} - c^{\alpha\beta}w^p_{\alpha k} W^j_\beta)\eta^{ki}_{,l},
  \end{gather*}
  and using
  \begin{gather}
    \label{eq:173}
    c^{\alpha\beta}(w^i_{\alpha kl}\eta^{kp} + w^p_{\alpha k}\eta^{ki}_{,l} -
    w^k_{\alpha l}\eta^{pi}_{,k})W^j_\beta = 0,
  \end{gather}
  which holds by~\eqref{eq:w_kl} and~\eqref{eq:w_der}, we obtain
  \begin{equation}
    \label{eq:182}
    \eta^{kp}r^{ij}_{,kl} = r^{kj}_{,l}\eta^{pi}_{,k} - r^{pj}_{,k}\eta^{ki}_{,l}.
  \end{equation}

  In~\cite{vergallo22:_projec_hamil} the system
  \begin{align}
    \label{eq:212}
    &\eta^{lk}w^{i}_{k} = - \eta^{ik}w^{l}_{k},
    \\\label{eq:222}
    & w^i_{kl}\eta^{kp} + w^p_{k}\eta^{ki}_{,l}
      -  w^k_{l}\eta^{pi}_{,k}= 0
  \end{align}
  for the derivatives of a vector $w^i$ is solved by means of the
  parametrisation $w^i = \eta^{ik} Z_k$: $Z_{k}=A_{kh} u^h + B_k$ with
  $A_{kh}= - A_{hk}$, and there are no further conditions on the constants;
  these are the fluxes~\eqref{eq:25}. For every fixed $j$,
  \eqref{eq:122}, \eqref{eq:182} is this system for $w^i=r^{ij}$. Hence
  $r^{ij}=\eta^{ik}Z^j_k$ is, for every $j$, the flux of a Hamiltonian
  system of $R$, and~\eqref{eq:Pstruct} follows from~\eqref{eq:16}
  and~\eqref{eq:19}. For the $W_\alpha$ the last claim is
  Corollary~\ref{cor:tails}.
\end{proof}

The structure formula allows us to reformulate the compatibility conditions
in terms of the above Hamiltonian systems.

\begin{theorem}\label{th:compcond_integrated}
  Let $P$ and $R$ be Hamiltonian operators as in
  Subsection~\ref{sec:first-order-hamilt} and
  Subsection~\ref{sec:second-order-homog}.
  Then $P$ and $R$ are compatible if and only if the following conditions
  hold:
  \begin{enumerate}
  \item for every $\alpha$, the vector function $(W^i_\alpha)$ is the vector
    of fluxes of a system of conservation laws which is Hamiltonian with
    respect to $R$, \emph{i.e.} it has the form~\eqref{eq:6};
  \item there exist constants $A^j_{kh}=-A^j_{hk}$ and $B^j_k$ such that,
    setting $r^{ij}=\eta^{ik}Z^j_k$ with $Z^j_k = A^j_{kh}u^h + B^j_k$, the
    structure formula~\eqref{eq:23} holds together with
    \begin{equation}
      \label{eq:torsion-r}
      g^{is}r^{jk}_{,s}=g^{js}r^{ik}_{,s};
    \end{equation}
  \item the condition~\eqref{eq:26} holds.
  \end{enumerate}
  If these conditions hold, then the metric $f_{ab}=\eta_{ai}\eta_{bj}g^{ij}$
  is a Monge metric.
\end{theorem}
\begin{proof}
  Assume that $P$ and $R$ are compatible. Condition~1 is
  Corollary~\ref{cor:tails}, and the structure formula is
  Theorem~\ref{th:structure}. By~\eqref{eq:Pstruct}, the last condition
  in~\eqref{eq:2} and~\eqref{eq:185} yield~\eqref{eq:torsion-r}.
  Condition~3 is part of Theorem~\ref{th:allcond}.

  Conversely, let us set
  $\tilde\Gamma^{ij}_k:=r^{ij}_{,k}-c^{\alpha\beta}w^i_{\alpha k}W^j_\beta$.
  By the structure formula,
  $\tilde\Gamma^{ij}_k+\tilde\Gamma^{ji}_k=g^{ij}_{,k}$, and
  by~\eqref{eq:torsion-r} and~\eqref{eq:185} we have
  $g^{is}\tilde\Gamma^{jk}_s=g^{js}\tilde\Gamma^{ik}_s$. By the uniqueness of
  the Levi-Civita connection, $\tilde\Gamma^{ij}_k=\Gamma^{ij}_k$. Since, for
  every $j$, $r^{ij}$ and $W^i_\alpha$ are fluxes of Hamiltonian systems of
  $R$, the equations~\eqref{eq:122} and~\eqref{eq:182} hold, together
  with~\eqref{eq:w_eta} and~\eqref{eq:173}. Reversing the computations in the
  proof of Theorem~\ref{th:structure}, we obtain~\eqref{eq:24}
  and~\eqref{eq:30}. The result follows from Theorem~\ref{th:allcond}. The
  last statement is Proposition~\ref{th:Monge}.
\end{proof}

Condition~3 cannot be dropped, and the Monge property of $f$ cannot replace
it (Example~\ref{prop:independence}).

\begin{remark}\label{rem:Ham-fluxes}
  Under the assumptions of Theorem~\ref{th:compcond_integrated}, also the
  Hamiltonian property of~$P$ (Subsection~\ref{sec:first-order-hamilt}) can
  be expressed through the fluxes. Say that two vectors of fluxes $V$,
  $\tilde V$ \emph{commute} if their velocity matrices commute,
  $V^i_{,p}\tilde V^p_{,j}=\tilde V^i_{,p}V^p_{,j}$; as recalled in
  Subsection~\ref{sec:first-order-hamilt}, this is equivalent to the
  vanishing of the Jacobi bracket of the flows $u_t=\partial_xV$ and
  $u_\tau=\partial_x\tilde V$. By~\eqref{eq:16},
  condition~\eqref{eq:187}, which reads
  $\Gamma^{kj}_pw^q_{\alpha k}=\Gamma^{qj}_kw^k_{\alpha p}$, is equivalent,
  given~\eqref{eq:191}, to the commutation of every $W_\alpha$ with every
  column $r^{\cdot k}$ of $r$; by Lemma~\ref{cor:assoc_alg}, the
  curvature condition~\eqref{eq:20} is then equivalent to the commutation of
  the columns $r^{\cdot k}$ among themselves. Thus, together
  with~\eqref{eq:185} and~\eqref{eq:torsion-r}, $P$ is Hamiltonian if and
  only if the fluxes $W_\alpha$ and $r^{\cdot k}$ pairwise commute.
\end{remark}

\subsubsection{Algebraic form of the conditions}
\label{sec:algebraic-form}

By the structure formula, $g^{ij}$ and $\Gamma^{ij}_k$ are rational
functions of $u$, with denominators powers of $\det(\eta_{ij})$, whose
coefficients are polynomial in the finitely many constants
$A^i_{ak}$, $B^i_a$, $A_{\alpha ak}$, $B_{\alpha a}$, $c^{\alpha\beta}$.
Hence all the remaining conditions (compatibility and Hamiltonian property
of~$P$) become a finite system of polynomial equations for these constants.
For instance, the Monge metric of Proposition~\ref{th:Monge} is
\begin{equation}
  \label{eq:42}
  f_{ab}=\eta_{bj} Z^j_a + \eta_{ai}Z^i_b
  -c^{\alpha\beta} \eta_{ai}W^i_\alpha \eta_{bj}W^j_\beta,
\end{equation}
a quadratic polynomial in $u$ by~\eqref{eq:12} and~\eqref{eq:6}. We now
write condition~\eqref{eq:26} in this form.

Let $R$ be a second-order Hamiltonian operator in
canonical form~\eqref{eq:10}, let $c^{\alpha\beta}$ be a constant symmetric
matrix, and let
\begin{equation}
  \label{eq:fluxes-data}
  r^{ij}=\eta^{ik}Z^j_k,\quad Z^j_k=A^j_{kh}u^h+B^j_k,\qquad
  W^i_\alpha=\eta^{ik}Z_{\alpha k},\quad
  Z_{\alpha k}=A_{\alpha kh}u^h+B_{\alpha k},
\end{equation}
where $A^j_{kh}=-A^j_{hk}$ and $A_{\alpha kh}=-A_{\alpha hk}$ are constants;
by~\eqref{eq:25}, these are the fluxes of arbitrary Hamiltonian systems
of~$R$. Let $P$ be the operator of Subsection~\ref{sec:first-order-hamilt}
whose coefficients are given by~\eqref{eq:Pstruct}, with
$w^i_{\alpha k}=W^i_{\alpha,k}$. Then $g^{ij}$ is symmetric and
$g^{ij}_{,k}=\Gamma^{ij}_k+\Gamma^{ji}_k$, so that $P$ is skew-adjoint; we
do not assume that $P$ is Hamiltonian. We introduce the tensor
\begin{equation}
  \label{eq:Gdef}
  G_{abc}:=A^j_{ab}\eta_{jc}+c^{\alpha\beta}A_{\alpha ab}Z_{\beta c}
  -T_{aeb}Z^e_c ,
\end{equation}
which is skew-symmetric with respect to $a$, $b$ and is a polynomial of
degree at most two in the dependent variables. We denote by $G_{[abc]}$ its
completely skew-symmetric part.

\begin{lemma}\label{lem:G26}
  Let $P$ and $R$ be as above, and let $D^{ijp}$ denote the difference
  between the left-hand side and the right-hand side of~\eqref{eq:26}. Then
  \begin{equation}
    \label{eq:G26}
    \eta_{ai}\eta_{bj}\eta_{cp}D^{ijp}=-3\,G_{[abc]} .
  \end{equation}
  In particular, \eqref{eq:26} holds if and only if $G_{[abc]}=0$.
\end{lemma}
\begin{proof}
  Let
  $C_{xyk}:=\eta_{xi}\eta_{yj}\Gamma^{ij}_k$. By~\eqref{eq:deta}
  and~\eqref{eq:fluxes-data},
  \begin{equation*}
    \eta_{xi}r^{ij}_{,k}=A^j_{xk}-T_{xbk}r^{bj},\qquad
    \eta_{xi}w^i_{\alpha k}=A_{\alpha xk}-T_{xbk}W^b_\alpha .
  \end{equation*}
  Moreover $\eta_{yj}W^j_\beta=Z_{\beta y}$, $\eta_{yj}r^{jb}=Z^b_y$ and,
  by~\eqref{eq:Pstruct},
  $\big(r^{bj}-c^{\alpha\beta}W^b_\alpha W^j_\beta\big)\eta_{yj}
  =(g^{bj}-r^{jb})\eta_{yj}=-g^{bj}\eta_{jy}-Z^b_y$. Therefore
  \begin{equation*}
    C_{xyk}=-G_{xky}+T_{xbk}\,g^{bj}\eta_{jy} .
  \end{equation*}
  Since $G_{xky}$ is skew-symmetric with respect to its first two indices,
  $G_{xky}+G_{yxk}+G_{kyx}=3G_{[xky]}=-3G_{[xyk]}$, so that
  \begin{equation}
    \label{eq:cycC-G}
    C_{xyk}+C_{ykx}+C_{kxy}=3G_{[xyk]}+T_{xbk}g^{bj}\eta_{jy}
    +T_{ybx}g^{bj}\eta_{jk}+T_{kby}g^{bj}\eta_{jx} .
  \end{equation}
  On the other hand, contracting~\eqref{eq:26} with
  $\eta_{xi}\eta_{yj}\eta_{kp}$ and using
  $\eta^{lp}\eta_{kp}=-\delta^l_k$ and
  $\eta_{xi}\eta_{yj}\eta^{ij}_{,l}=T_{xyl}$ (which follows
  from~\eqref{eq:deta}), its left-hand side becomes
  $-(C_{xyk}+C_{ykx}+C_{kxy})$ and its right-hand side becomes
  $-(T_{xyl}g^{lp}\eta_{pk}+T_{ykl}g^{lp}\eta_{px}+T_{kxl}g^{lp}\eta_{py})$.
  By the complete skew-symmetry of $T$, the latter is the opposite of the
  sum of the last three terms in~\eqref{eq:cycC-G}, and~\eqref{eq:G26}
  follows.
\end{proof}

\subsection{An algebraic replacement for condition~\texorpdfstring{\eqref{eq:30}}{(30)}}
\label{sec:replacement-eq30}

In this Subsection we show that the second-order condition~\eqref{eq:30} in
Theorem~\ref{th:allcond} can be replaced by the algebraic
condition~\eqref{eq:232}, and that the latter is automatically satisfied under
a mild genericity assumption. We introduce the affinor $N=(N^i{}_k)$,
\begin{equation}
  \label{eq:affinor}
  N^i{}_k := \eta^{ip}g_{pk},
\end{equation}
which relates the leading coefficients of the operators $P$ and $R$.

The proof is based on a uniqueness argument. We write~\eqref{eq:30} as
the vanishing of a tensor~$Z^{ij}_{kl}$, see~\eqref{eq:Zdef}.
Condition~\eqref{eq:24} and the Hamiltonian property of the tails imply
that $Z$ has a skew-symmetry property with respect to $\eta$
(Lemma~\ref{lem:Yskew}), while the curvature condition for $P$ shows that
the skew-symmetric part of $Z$ with respect to its lower indices is the
commutator of the matrices $M_{(j)}$ (formula~\eqref{eq:Zskewkl}). A tensor
which has the first property and is symmetric in its lower indices
vanishes (Lemma~\ref{lem:uniqueness}); hence~\eqref{eq:30} holds if and only
if the matrices $M_{(j)}$ commute.

\begin{lemma}\label{lem:uniqueness}
  Let $Z^{ij}_{kl}$ be a tensor such that
  \begin{equation}
    \label{eq:Zsym}
    Z^{ij}_{kl}=Z^{ij}_{lk},\qquad
    Z^{ij}_{kl}\eta^{kp}+Z^{pj}_{kl}\eta^{ki}=0.
  \end{equation}
  Then $Z^{ij}_{kl}=0$.
\end{lemma}
\begin{proof}
  Fix the index $j$ and set $W_{akl}:=\eta_{ai}Z^{ij}_{kl}$, so that
  $Z^{ij}_{kl}=\eta^{ia}W_{akl}$. Contracting the second
  condition~\eqref{eq:Zsym} with $\eta_{xi}\eta_{yp}$ we obtain
  $W_{xyl}+W_{yxl}=0$, while the first condition yields $W_{akl}=W_{alk}$. A
  tensor which is skew-symmetric in the first two indices and symmetric in the
  last two indices vanishes:
  \begin{equation*}
    W_{abc}=-W_{bac}=-W_{bca}=W_{cba}=W_{cab}=-W_{acb}=-W_{abc}.
  \end{equation*}
  Hence $W=0$, and $Z=0$ because $\eta$ is non-degenerate.
\end{proof}

\begin{lemma}\label{lem:Hsym}
  Let
  \begin{equation}
    \label{eq:Hdef}
    H^{jk}_{sl}:=\big(\Gamma^{mk}_l\eta^{pj}_{,m}
    -\Gamma^{pk}_m\eta^{mj}_{,l}\big)\eta_{ps}.
  \end{equation}
  If~\eqref{eq:24} holds, then
  \begin{equation}
    \label{eq:Hclosed}
    H^{jk}_{sl}=\eta^{bj}\big(T_{sbm}\Gamma^{mk}_l+T_{lbm}\Gamma^{mk}_s\big);
  \end{equation}
  in particular, $H^{jk}_{sl}=H^{jk}_{ls}$.
\end{lemma}
\begin{proof}
  Using~\eqref{eq:deta} and $\eta_{ps}\eta^{pa}=-\delta^a_s$, the first
  summand in~\eqref{eq:Hdef} is $\eta^{bj}T_{sbm}\Gamma^{mk}_l$. In the second
  summand we have
  \begin{equation*}
    -\Gamma^{pk}_m\eta^{mj}_{,l}\eta_{ps}
    =\Gamma^{pk}_m\eta^{ma}\eta_{ps}T_{abl}\eta^{bj}
    =-\Gamma^{ak}_m\eta^{mp}\eta_{ps}T_{abl}\eta^{bj}
    =-\Gamma^{ak}_sT_{abl}\eta^{bj},
  \end{equation*}
  where we used~\eqref{eq:24} in the form
  $\Gamma^{pk}_m\eta^{ma}=-\Gamma^{ak}_m\eta^{mp}$. The complete
  skew-symmetry of $T$ yields $T_{abl}=-T_{lba}$, hence the result.
\end{proof}

Let us denote by $Y^{ijp}_l$ the difference between the left-hand side and the
right-hand side of~\eqref{eq:30},
\begin{equation}
  \label{eq:Ydef}
  Y^{ijp}_l:=\big(\Gamma^{ij}_{k,l}+c^{\alpha\beta}w^i_{\alpha k}w^j_{\beta
    l}\big)\eta^{kp}
  -\Gamma^{kj}_l\eta^{pi}_{,k}+\Gamma^{pj}_k\eta^{ki}_{,l},
\end{equation}
and let $Z^{ij}_{ql}:=Y^{ijp}_l\eta_{pq}$, \emph{i.e.}
\begin{equation}
  \label{eq:Zdef}
  Z^{ij}_{kl}=\Gamma^{ij}_{k,l}+c^{\alpha\beta}w^i_{\alpha k}w^j_{\beta l}
  -H^{ij}_{kl}.
\end{equation}
Clearly, \eqref{eq:30} holds if and only if $Z^{ij}_{kl}=0$.

\begin{lemma}\label{lem:Yskew}
  Assume that~\eqref{eq:24} holds and that the tensors $w^i_{\alpha k}$
  fulfill~\eqref{eq:w_eta} for every $\alpha$. Then $Y^{ijp}_l=-Y^{pji}_l$,
  or, equivalently, $Z^{ij}_{kl}\eta^{kp}+Z^{pj}_{kl}\eta^{ki}=0$.
\end{lemma}
\begin{proof}
  A direct computation yields
  \begin{multline*}
    Y^{ijp}_l+Y^{pji}_l=
    \partial_l\big(\Gamma^{ij}_k\eta^{kp}+\Gamma^{pj}_k\eta^{ki}\big)
    +c^{\alpha\beta}\big(w^i_{\alpha k}\eta^{kp}
    +w^p_{\alpha k}\eta^{ki}\big)w^j_{\beta l}
    \\
    -\Gamma^{kj}_l\big(\eta^{pi}+\eta^{ip}\big)_{,k}.
  \end{multline*}
  The first summand vanishes by~\eqref{eq:24}, the second one
  by~\eqref{eq:w_eta}, the third one by the skew-symmetry of~$\eta$.
\end{proof}

The matrices $M_{(j)}$ commute with the affinor~$N$; this will imply
that~\eqref{eq:232} is automatically satisfied in the generic case.

\begin{lemma}\label{lem:MN}
  Assume that~\eqref{eq:24} holds and that $\Gamma^{ij}_k$ fulfill
  $g^{is}\Gamma^{jk}_s=g^{js}\Gamma^{ik}_s$ (see~\eqref{eq:2}). Then
  \begin{equation*}
    \Gamma^{ij}_kN^k{}_l=N^i{}_k\Gamma^{kj}_l,\qquad j=1,\ldots,n,
  \end{equation*}
  \emph{i.e.} the matrices $M_{(j)}$ commute with $N$.
\end{lemma}
\begin{proof}
  Lowering indices, the condition $g^{is}\Gamma^{jk}_s=g^{js}\Gamma^{ik}_s$
  is equivalent to the symmetry of $g_{pk}\Gamma^{kj}_l$ with respect to
  $p$,~$l$. Then
  \begin{equation*}
    N^i{}_k\Gamma^{kj}_l=\eta^{ip}g_{pk}\Gamma^{kj}_l
    =\eta^{ip}g_{lk}\Gamma^{kj}_p.
  \end{equation*}
  On the other hand, by~\eqref{eq:24},
  \begin{equation*}
    \Gamma^{ij}_kN^k{}_l=\Gamma^{ij}_k\eta^{kp}g_{pl}
    =-\Gamma^{pj}_k\eta^{ki}g_{pl}
    =g_{lp}\Gamma^{pj}_k\eta^{ik},
  \end{equation*}
  which coincides with the previous expression up to renaming the dummy
  indices.
\end{proof}

We recall that a matrix is said to be \emph{non-derogatory} if its minimal
polynomial coincides with its characteristic polynomial; equivalently, over
$\mathbb{C}$, if it has exactly one Jordan block for each eigenvalue. The
centraliser of a non-derogatory matrix $N$ consists of the polynomials
in~$N$; in particular, it is commutative.

\begin{theorem}\label{th:replacement}\label{cor:nonderogatory}
  Let $P$ and $R$ be Hamiltonian operators.
  \begin{enumerate}
  \item $P$ and $R$ are compatible if and only if condition~1 of
    Theorem~\ref{th:allcond} holds, together with \eqref{eq:24},
    \eqref{eq:26} and~\eqref{eq:232}: the condition~\eqref{eq:30} in
    Theorem~\ref{th:allcond} can be replaced by the algebraic
    condition~\eqref{eq:232}.
  \item If~\eqref{eq:24} holds and the affinor~\eqref{eq:affinor} is
    non-derogatory on a dense open subset of the domain of the dependent
    variables, then~\eqref{eq:232} holds. Consequently, in this case $P$
    and~$R$ are compatible if and only if condition~1 of
    Theorem~\ref{th:allcond} holds, together with~\eqref{eq:24}
    and~\eqref{eq:26}.
  \end{enumerate}
\end{theorem}
\begin{proof}
  1. It is enough to prove that, if condition~1 of
  Theorem~\ref{th:allcond} holds and~\eqref{eq:24} holds,
  then~\eqref{eq:30} is equivalent to~\eqref{eq:232}. Substituting~\eqref{eq:Zdef}
  into the curvature condition~\eqref{eq:curv}, the terms containing
  $c^{\alpha\beta}$ cancel identically, and we obtain
  \begin{equation}
    \label{eq:Zskewkl}
    g^{is}\big(Z^{jk}_{sl}-Z^{jk}_{ls}\big)
    =-\big(\Gamma^{ij}_s\Gamma^{sk}_l-\Gamma^{ik}_s\Gamma^{sj}_l\big)
    -g^{is}\big(H^{jk}_{sl}-H^{jk}_{ls}\big)
    =-\big(\Gamma^{ij}_s\Gamma^{sk}_l-\Gamma^{ik}_s\Gamma^{sj}_l\big),
  \end{equation}
  where the last equality follows from Lemma~\ref{lem:Hsym}.

  If~\eqref{eq:30} holds, then $Z=0$ and~\eqref{eq:Zskewkl}
  yields~\eqref{eq:232}. Conversely, if~\eqref{eq:232} holds,
  then~\eqref{eq:Zskewkl} implies that $Z^{jk}_{sl}$ is symmetric with respect
  to $s$, $l$, because $g$ is non-degenerate. By Lemma~\ref{lem:Yskew}, $Z$
  fulfills both conditions~\eqref{eq:Zsym}, hence $Z=0$ by
  Lemma~\ref{lem:uniqueness}, \emph{i.e.} \eqref{eq:30} holds.

  2. At every point where $N$ is non-derogatory, Lemma~\ref{lem:MN} implies
  that all matrices $M_{(j)}$ belong to the centraliser of $N$, which is
  commutative. Hence~\eqref{eq:232} holds on a dense open subset and, by
  continuity, everywhere. The last statement follows from item~1.
\end{proof}

\subsection{Independence of the conditions}
\label{sec:independence}

In this Subsection we show that neither~\eqref{eq:24}
nor~\eqref{eq:26} can be dropped from Theorem~\ref{th:allcond}. The examples
are chosen to be as simple as possible, so that all the conditions can be
checked by hand.

\begin{example}\label{prop:independence}
  For each of the conditions~\eqref{eq:24} and~\eqref{eq:26} we give a pair
  of Hamiltonian operators $P$, $R$ which fulfill condition~1 of
  Theorem~\ref{th:allcond} and all the other conditions in~\eqref{eq:31},
  but not the chosen one. Let $n=4$,
  $J=\begin{pmatrix}0&I\\-I&0\end{pmatrix}$, and let $(u^1,\ldots,u^4)$ be the
  dependent variables.
  \begin{enumerate}
  \item Let $\eta=J$, $g^{ij}=\delta^{ij}+u^iu^j$, $m=1$, $w^i_{1k}=\delta^i_k$
    (\emph{i.e.} $W^i_1=u^i$) and $c^{11}=-1$. Then $P$ is Hamiltonian, and
    \eqref{eq:24} and~\eqref{eq:30} hold, but~\eqref{eq:26} does not: its
    right-hand side vanishes, while its left-hand side does not. Moreover,
    $f_{ab}=\eta_{ai}\eta_{bj}g^{ij}$ is a Monge metric.
  \item Let $\eta=J$ and let $P$ be local, with metric in upper indices
    \begin{equation*}
      (g^{ij})=\begin{pmatrix}-2u^4&u^3&1&0\\u^3&0&0&1\\1&0&0&0\\0&1&0&0\end{pmatrix}.
    \end{equation*}
    Then $\det(g^{ij})=1$, $P$ is Hamiltonian, and \eqref{eq:26}
    and~\eqref{eq:30} hold, but~\eqref{eq:24} does not.
  \end{enumerate}

  \emph{Verification.}
  1. The contravariant Christoffel symbols of $g$ are
  $\Gamma^{ij}_k=u^j\delta^i_k$; indeed
  $\Gamma^{ij}_k+\Gamma^{ji}_k=g^{ij}_{,k}$ and
  $g^{is}\Gamma^{jk}_s=g^{ij}u^k$ is symmetric in $i$, $j$. Since $\Gamma^{jk}_{s,l}=\delta^j_s\delta^k_l$ and
  $\Gamma^{ij}_s\Gamma^{sk}_l=u^ju^k\delta^i_l=\Gamma^{sj}_l\Gamma^{ik}_s$,
  the left-hand side of~\eqref{eq:curv} is
  $g^{is}(\delta^j_s\delta^k_l-\delta^j_l\delta^k_s)
  =g^{ij}\delta^k_l-g^{ik}\delta^j_l$, which coincides with the right-hand
  side of~\eqref{eq:curv} for $w^i_{1k}=\delta^i_k$ and $c^{11}=-1$.
  The remaining conditions~\eqref{eq:185}--\eqref{eq:191}
  are trivially satisfied, so that $P$ is Hamiltonian. The flux $W^i_1=u^i$
  has the form~\eqref{eq:6} with $A_{1}=J^{-1}$, $B_1=0$. We have
  $\Gamma^{ij}_k\eta^{kp}=u^j\eta^{ip}$, which is skew-symmetric in $i$, $p$,
  so that~\eqref{eq:24} holds, while the left-hand side of~\eqref{eq:26} is
  $u^j\eta^{ip}+u^p\eta^{ji}+u^i\eta^{pj}$, which does not vanish (for
  $(i,j,p)=(1,2,3)$ it equals~$u^2$); the right-hand side vanishes because
  $\eta$ is constant. The condition~\eqref{eq:30} holds because
  $\Gamma^{ij}_{k,l}=\delta^i_k\delta^j_l=-c^{11}w^i_{1k}w^j_{1l}$. Finally,
  $f_{ab}=\delta_{ab}+y_ay_b$ with $y_a=(J^{-1})_{ak}u^k$. Since
  $y_{a,c}=(J^{-1})_{ac}$ is skew-symmetric, in the cyclic sum of
  $f_{ab,c}=(J^{-1})_{ac}y_b+(J^{-1})_{bc}y_a$ the terms cancel in pairs,
  and $f$ is a Monge metric.

  2. The only non-vanishing contravariant Christoffel symbols of $g$ are the
  constants $\Gamma^{11}_4=-1$, $\Gamma^{12}_3=2$, $\Gamma^{21}_3=-1$.
  Indeed, with this choice
  $\Gamma^{ij}_k+\Gamma^{ji}_k=g^{ij}_{,k}$, and the only non-vanishing
  components of $g^{is}\Gamma^{jk}_s$ are those with $(i,j,k)=(2,1,1)$,
  $(1,2,1)$ and $(1,1,2)$, equal to $-1$, $-1$ and $2$ respectively, so that
  the torsion-free condition in~\eqref{eq:2} holds. The
  first upper index of all non-vanishing symbols belongs to $\{1,2\}$, and
  their lower index belongs to $\{3,4\}$, so that
  $\Gamma^{ij}_s\Gamma^{sk}_l=\Gamma^{sj}_l\Gamma^{ik}_s=0$ and $g$ is flat.
  The only non-vanishing components of
  $E^{ijp}:=\Gamma^{ij}_k\eta^{kp}$ are $E^{112}=1$, $E^{121}=-2$ and
  $E^{211}=1$; their sum is zero, hence the left-hand side
  of~\eqref{eq:26}, which is the cyclic sum of $E^{ijp}$, vanishes; its
  right-hand side vanishes because $\eta$ is constant. Since
  $\eta$ and $\Gamma$ are constant and $c=0$, \eqref{eq:30} holds trivially.
  Finally, for $(i,j,p)=(1,1,2)$ the left-hand side of~\eqref{eq:24} equals
  $E^{112}+E^{211}=2$.
\end{example}

\section{Compatibility with third-order operators}
\label{part:third}\label{sec:third-part}

In this Section, $R:=R_3$ denotes a third-order homogeneous Hamiltonian operator
and $f^{ij}$ its leading coefficient. We warn the reader that the symbol $f$
has a different meaning than in Section~\ref{part:second}, where it denotes the
Monge metric $\eta_{ai}\eta_{bj}g^{ij}$; in both cases $f$ is a Monge metric. Most of the results of this Section concern the
conditions obtained in~\cite{LorenzoniOpanasenkoVitolo2026} (see
also~\cite{LorenzoniVitolo2023} for a first study of the problem), which we recall
in Subsections~\ref{sec:third-order} and~\ref{sec:LOV}. The geometric
meaning of the conditions that survive the reduction is discussed in
Subsection~\ref{sec:third-geometry} of Section~\ref{part:geometry}.

\subsection{Canonical form and Hamiltonian systems}
\label{sec:third-order}

In this Subsection we recall the canonical form of third-order operators,
the conditions for the Hamiltonian property in terms of the Monge metric~$f_{ij}$ 
and of the tensor~$c_{ijk}$, the flat coframe~$\psi^\alpha$ in
which the Monge metric has constant coefficients, and the description of
the Hamiltonian systems of conservation laws. All the results of this
Subsection are known.

In the non-degenerate case, a third-order homogeneous Hamiltonian operator can
be brought to the Doyle--Pot\"emin canonical
form~\cite{doyle93:_differ_poiss,potemin86:_poiss,potemin97:_poiss}
\begin{equation*}
  R^{ij}=\ddx{}\big(f^{ij}\ddx{}+c^{ij}_ku^k_x\big)\ddx{},
\end{equation*}
and $R$ is Hamiltonian if and only if
\begin{subequations}\label{eq:L10}
  \begin{gather}
    f^{ij}_{,k}=c^{ij}_k+c^{ji}_k,\label{eq:L10a}\\
    c^{ij}_kf^{kp}=-c^{pj}_kf^{ki},\label{eq:L10b}\\
    c^{ij}_kf^{kp}+c^{jp}_kf^{ki}+c^{pi}_kf^{kj}=0,\label{eq:L10c}\\
    c^{ij}_{k,l}f^{kp}=c^{ip}_kc^{kj}_l-c^{pi}_kc^{kj}_l-c^{pj}_kc^{ik}_l
    -c^{pj}_kc^{ki}_l.\label{eq:L10d}
  \end{gather}
\end{subequations}
Let $f_{ij}$ be the inverse of $f^{ij}$ and
$c_{ijk}:=f_{iq}f_{jp}c^{pq}_k$. Then the system~\eqref{eq:L10} is
equivalent to~\cite{potemin97:_poiss,FPV14}
\begin{subequations}\label{eq:L11}
  \begin{gather}
    c_{ijk}=\tfrac13\big(f_{ik,j}-f_{ij,k}\big),\label{eq:L11a}\\
    f_{ij,k}+f_{jk,i}+f_{ki,j}=0,\label{eq:L11b}\\
    c_{ijk,l}=-f^{pq}c_{pil}c_{qjk}.\label{eq:L11c}
  \end{gather}
\end{subequations}
In particular $c_{ijk}=-c_{ikj}$, $c_{ijk}+c_{jki}+c_{kij}=0$ and
$f_{ij,k}=-c_{ijk}-c_{jik}$. Condition~\eqref{eq:L11b} says that $f_{ij}$ is
a Monge metric.

The coefficients $c^i_{jk}=f^{is}c_{sjk}$ are the Christoffel
symbols of a flat connection $\nabla[c]$ which preserves $f$ and has torsion
$2c$~\cite{balandin01:_poiss}. A frame of $\nabla[c]$-parallel covectors
$\psi^\alpha=\psi^\alpha_i\mathrm du^i$, $\alpha=1,\ldots,n$, consists of linear
forms,
\begin{equation*}
  \psi^\alpha_i=\psi^\alpha_{ik}u^k+\omega^\alpha_i,\qquad
  \psi^\alpha_{ik}=-\psi^\alpha_{ki},
\end{equation*}
and the Monge metric factorises as
$f_{ij}=\phi_{\alpha\beta}\psi^\alpha_i\psi^\beta_j$ with a constant
symmetric matrix $\phi_{\alpha\beta}$; moreover
$c_{ijk}=-\phi_{\alpha\beta}\psi^\alpha_i\psi^\beta_{jk}$. The constants
fulfill~\cite{FPV14,LorenzoniOpanasenkoVitolo2026}
\begin{subequations}
  \begin{gather}
    \phi_{\beta\gamma}\big(\psi^\beta_{il}\psi^\gamma_{jk}
    +\psi^\beta_{jl}\psi^\gamma_{ki}+\psi^\beta_{kl}\psi^\gamma_{ij}\big)=0,
    \label{eq:L2a}\\
    \phi_{\beta\gamma}\big(\omega^\beta_i\psi^\gamma_{jk}
    +\omega^\beta_j\psi^\gamma_{ki}+\omega^\beta_k\psi^\gamma_{ij}\big)=0.
    \label{eq:L2b}
  \end{gather}
\end{subequations}
We denote by $(\psi^i_\alpha)$ the inverse of the matrix $(\psi^\alpha_i)$.

A system of conservation laws $u^i_t=(V^i)_x$ is Hamiltonian with respect to
$R$ if and only if~\cite{LorenzoniOpanasenkoVitolo2026}
\begin{subequations}
  \begin{gather}
    f_{im}V^m_{,j}=f_{jm}V^m_{,i},\label{eq:L12a}\\
    f_{ks}V^k_{,ij}=c_{smj}V^m_{,i}+c_{smi}V^m_{,j},\label{eq:L12c}
  \end{gather}
\end{subequations}
and the fluxes are given by
\begin{equation*}
  V^i=\psi^i_\gamma Z^\gamma,\qquad Z^\gamma=\theta^\gamma_ku^k+\xi^\gamma,
\end{equation*}
where the constants $\theta^\gamma_k$, $\xi^\gamma$ fulfill
\begin{subequations}
  \begin{gather}
    \phi_{\beta\gamma}\big(\psi^\beta_{ij}\theta^\gamma_k
    +\psi^\beta_{jk}\theta^\gamma_i+\psi^\beta_{ki}\theta^\gamma_j\big)=0,
    \label{eq:L5a}\\
    \phi_{\beta\gamma}\big(\psi^\beta_{ik}\xi^\gamma
    +\omega^\beta_k\theta^\gamma_i-\omega^\beta_i\theta^\gamma_k\big)=0.
    \label{eq:L5b}
  \end{gather}
\end{subequations}
The projective meaning of~\eqref{eq:L2a}, \eqref{eq:L2b}
and~\eqref{eq:L5a}, \eqref{eq:L5b} is explained in
Subsection~\ref{t3:sec:proj}.

\subsection{The compatibility conditions}
\label{sec:LOV}

We recall the results of~\cite{LorenzoniOpanasenkoVitolo2026} that we need,
with the notation of Subsection~\ref{sec:first-order-hamilt} for the operator
$P$.

\begin{theorem}[{\cite[Theorem~5]{LorenzoniOpanasenkoVitolo2026}}]
  \label{th:L-compat}
  The Hamiltonian operators $P$ and $R$ are compatible if and only if the
  coefficients $w^i_{\alpha k}u^k_x$ are total $x$-derivatives of functions
  $W^i_\alpha$ which are fluxes of systems of conservation laws Hamiltonian
  with respect to $R$, and the following conditions hold (they are
  conditions (17a)--(17d) in~\cite{LorenzoniOpanasenkoVitolo2026}):
  \begin{align}
    &\Gamma^{ij}_kf^{kp}=\Gamma^{pj}_kf^{ki},\label{eq:L17a}\\
    &(\Gamma^{ij}_k-\Gamma^{ji}_k)f^{kp}+(\Gamma^{pj}_k-\Gamma^{jp}_k)f^{ki}
      +(c^{pi}_kg^{kj}-c^{pj}_kg^{ki})+(c^{ip}_kg^{kj}-c^{ij}_kg^{kp})=0,
      \label{eq:L17b}\\
    &\big(\Gamma^{ij}_{k,l}+c^{\alpha\beta}w^i_{\alpha k}w^j_{\beta l}\big)f^{kp}
      =\Gamma^{pj}_kc^{ki}_l-\Gamma^{kj}_lc^{pi}_k,\label{eq:L17c}\\
    &\begin{aligned}[t]
      &-c^{ij}_{k,l}g^{kp}-c^{pi}_{k,l}g^{kj}-c^{ji}_{k,l}g^{kp}
      +c^{pi}_{l,k}g^{kj}+c^{ij}_{l,k}g^{kp}+c^{jp}_{l,k}g^{ki}
      \\
      &+c^{ki}_l\Gamma^{pj}_k-c^{kp}_l\Gamma^{ij}_k-2c^{ki}_l\Gamma^{jp}_k
      +2c^{kp}_l\Gamma^{ji}_k-c^{jk}_l\Gamma^{ip}_k+c^{jk}_l\Gamma^{pi}_k
      -c^{ji}_k\Gamma^{pk}_l+c^{jp}_k\Gamma^{ik}_l
      \\
      &+c^{\alpha\beta}\big(w^i_{\alpha k}f^{kj}w^p_{\beta l}
      -w^j_{\alpha k}f^{kp}w^i_{\beta l}\big)=0.
    \end{aligned}\label{eq:L17d}
  \end{align}
\end{theorem}

Since the tails $w^i_{\alpha k}=W^i_{\alpha,k}$ are velocity matrices of
Hamiltonian systems of $R$, \eqref{eq:L12a} holds:
$f_{im}w^m_{\alpha j}=f_{jm}w^m_{\alpha i}$. Equivalently,
$w_\alpha=f^{\cdot\cdot}S_\alpha$ with $S_\alpha$ symmetric, and hence
\begin{equation}
  \label{t3:eq:Wsym}
  w^a_{\alpha k}f^{kc}=w^c_{\alpha k}f^{ka}.
\end{equation}
We set
\begin{equation}
  \label{t3:eq:X}
  X^{abc}_l:=c^{\alpha\beta}w^a_{\alpha k}f^{kc}w^b_{\beta l},
\end{equation}
which, by~\eqref{t3:eq:Wsym}, is symmetric with respect to $a$, $c$. The
tail terms in~\eqref{eq:L17d} are
\begin{equation}
  \label{t3:eq:tail17d}
  c^{\alpha\beta}\big(w^i_{\alpha k}f^{kj}w^p_{\beta l}
  -w^j_{\alpha k}f^{kp}w^i_{\beta l}\big)=X^{ipj}_l-X^{jip}_l .
\end{equation}

The conditions~\eqref{eq:L17a} and~\eqref{eq:L17c} were integrated
in~\cite{LorenzoniOpanasenkoVitolo2026}.

\begin{theorem}[{\cite[Theorem~14 and Corollary~13]{LorenzoniOpanasenkoVitolo2026}}]
  \label{th:L-structure}
  Let $P$ and $R$ be compatible, and write the fluxes of the tails as
  $W^i_\alpha=\psi^i_\gamma Z^\gamma_\alpha$. Then
  \begin{equation*}
    g^{ij}=\psi^i_\gamma Z^{\gamma j}+\psi^j_\gamma Z^{\gamma i}
    -c^{\alpha\beta}W^i_\alpha W^j_\beta,
  \end{equation*}
  where $Z^{\gamma j}=\theta^{\gamma j}_ku^k+\xi^{\gamma j}$ and, for every
  $j$, the constants $\theta^{\gamma j}_k$, $\xi^{\gamma j}$
  fulfill~\eqref{eq:L5a}, \eqref{eq:L5b}; equivalently
  $r^{ij}:=\psi^i_\gamma Z^{\gamma j}$ is, for every $j$, the flux of a
  Hamiltonian system of $R$, and
  $\Gamma^{ij}_k=r^{ij}_{,k}-c^{\alpha\beta}w^i_{\alpha k}W^j_\beta$.
  Moreover,
  \begin{equation*}
    g^{ij}=\psi^i_\alpha Q^{\alpha\beta}\psi^j_\beta,\qquad
    Q^{\alpha\beta}=Z^{\alpha j}\psi^\beta_j+\psi^\alpha_iZ^{\beta i}
    -c^{\gamma\delta}Z^\alpha_\gamma Z^\beta_\delta .
  \end{equation*}
  Conversely, $P$ and $R$ are compatible if the tails are Hamiltonian systems
  of $R$, the above structure formula holds, and~\eqref{eq:L17b},
  \eqref{eq:L17d} are fulfilled.
\end{theorem}

\begin{remark}
  In the structure formula only the metric $g$ appears. For the converse
  implication, one needs that the Christoffel symbols of $g$ are given by
  $\Gamma^{ij}_k=r^{ij}_{,k}-c^{\alpha\beta}w^i_{\alpha k}W^j_\beta$; by the
  uniqueness of the Levi-Civita connection, this is equivalent to
  $g^{is}r^{jk}_{,s}=g^{js}r^{ik}_{,s}$, which is part of the Hamiltonian
  property of~$P$ (compare with condition~2 of
  Theorem~\ref{th:compcond_integrated} in the second-order case).
\end{remark}

In the Discussion of~\cite{LorenzoniOpanasenkoVitolo2026} it is observed
that~\eqref{eq:L17b} and~\eqref{eq:L17d} do not seem to play any role in the
examples, and the question is raised whether they vanish identically. In the
next Subsections we show that~\eqref{eq:L17b} is independent of the other
conditions, while~\eqref{eq:L17d} is always a consequence of them.

\subsection{Independence of condition \texorpdfstring{\eqref{eq:L17b}}{(17b)}}
\label{sec:indep17b}

We show by an explicit example, with the constant-coefficient operator
$R=\partial_x^3$ and a local operator $P$ with flat metric, that
condition~\eqref{eq:L17b} does not follow from the other conditions and from
the structure formula.

\begin{example}\label{t3:prop:17b}
  Let $n\ge2$, let $R=\partial_x^3$ (\emph{i.e.} $f^{ij}=\delta^{ij}$,
  $c^{ij}_k=0$), let $a=(a^i)$ be a non-zero constant vector, and let $P$ be
  the local operator with metric
  \begin{equation*}
    g^{ij}=\delta^{ij}+a^iu^j+a^ju^i .
  \end{equation*}
  Then $P$ is Hamiltonian, $P$ fulfills \eqref{eq:L17a}, \eqref{eq:L17c}, \eqref{eq:L17d} and the structure
  formula of Theorem~\ref{th:L-structure}, but it does not fulfill \eqref{eq:L17b}.

  \emph{Verification.}
  The contravariant Christoffel symbols are the constants
  $\Gamma^{ij}_k=\delta^i_ka^j$. Indeed,
  $\Gamma^{ij}_k+\Gamma^{ji}_k=\delta^i_ka^j+\delta^j_ka^i=g^{ij}_{,k}$, and
  $g^{is}\Gamma^{jk}_s=g^{ij}a^k$ is symmetric in $i$, $j$. Since $\Gamma$ is
  constant and
  $\Gamma^{ij}_s\Gamma^{sk}_l=\delta^i_la^ja^k=\Gamma^{sj}_l\Gamma^{ik}_s$,
  the curvature vanishes, hence $P$ is Hamiltonian.

  Condition \eqref{eq:L17a} holds because $\Gamma^{ij}_kf^{kp}=\delta^{ip}a^j$ is
  symmetric in $i$, $p$. Conditions \eqref{eq:L17c} and \eqref{eq:L17d} hold trivially, because
  $\Gamma$ and $f$ are constant, $c^{ij}_k=0$ and there is no nonlocal tail.
  The structure formula holds with $\psi^\gamma_i=\delta^\gamma_i$,
  $\phi_{\alpha\beta}=\delta_{\alpha\beta}$ and
  $Z^{\gamma j}=\delta^\gamma_ka^ju^k+\tfrac12\delta^{\gamma j}$: indeed
  $\theta^{\gamma j}_k=\delta^\gamma_ka^j$, the conditions \eqref{eq:L5a} are empty
  because $\psi^\gamma_{ij}=0$, and \eqref{eq:L5b} reduces to
  $\theta^{kj}_i=\theta^{ij}_k$, which holds.

  Finally, the left-hand side of \eqref{eq:L17b} equals
  \begin{equation*}
    2\delta^{ip}a^j-\delta^{jp}a^i-\delta^{ij}a^p,
  \end{equation*}
  which does not vanish for $n\ge2$: if $a^j\neq0$ and $i=p\neq j$, it equals
  $2a^j$.
\end{example}

\subsection{Redundancy of condition \texorpdfstring{\eqref{eq:L17d}}{(17d)}}
\label{t3:sec:direct}

In this Subsection we prove that \eqref{eq:L17d} is a consequence of the other
conditions. The proof uses only the identities satisfied by $f$ and $c$ and
can be checked by hand. The idea
is to solve \eqref{eq:L17a} and \eqref{eq:L17b} algebraically and then to use the fact that the
derivative of a totally symmetric tensor is totally symmetric.

The proof is organised in four steps.
\begin{enumerate}
\item We fix the conventions on the indices and we rewrite~\eqref{eq:L17a},
  \eqref{eq:L17b} and~\eqref{eq:L17d}, with all free indices lowered by
  means of the Monge metric, as $A_{ijp}=0$, $B_{ijp}=0$ and $E_{ijpl}=0$,
  respectively.
\item We show that~\eqref{eq:L17a} and~\eqref{eq:L17b} hold if and only if
  the lowered Christoffel symbols have the normal form
  $\hat\Gamma=\sigma-\tfrac13K$, where $\sigma$ is a totally symmetric
  tensor and $K$ is an explicit expression, bilinear in $c$ and $g$
  (Lemma~\ref{t3:lem:sigma}).
\item Using~\eqref{eq:L17c}, we compute the derivatives
  $\sigma_{ijp,l}$ and the tensor $E_{ijpl}$ in terms of $\sigma$,
  $c$ and $g$ (Lemma~\ref{t3:lem:Z}).
\item We show that, up to terms that vanish by the identities fulfilled
  by $c$, $E$ equals a linear combination of the derivatives
  $\sigma_{ijp,l}$ which vanishes whenever $\sigma_{ijp,l}$ is symmetric in
  $i,j,p$ (Lemma~\ref{t3:lem:key}). Since $\sigma$ is totally
  symmetric at every point, so are its derivatives, and $E=0$ follows
  (Theorem~\ref{t3:th:direct}).
\end{enumerate}
The formulas of Lemma~\ref{t3:lem:Z} are long, but their verification,
as well as that of Lemma~\ref{t3:lem:key}, only requires the expansion of products, the
renaming of summation indices, and the identities~\eqref{t3:eq:d1}--\eqref{t3:eq:d4} on $c$.

Besides the structure constants $c^{ij}_k$ of $R$ and the Monge metric
$f^{ij}$ (with inverse $f_{ij}$), we use the following tensors with all
indices down:
\begin{equation*}
  c_{ijk}=f_{iq}f_{jp}c^{pq}_k,\qquad
  \hat g_{ij}=f_{ia}f_{jb}g^{ab},\qquad
  \hat\Gamma_{ijk}=f_{ia}f_{jb}\Gamma^{ab}_k,\qquad
  \hat X_{ijkl}=f_{ia}f_{jb}f_{kc}X^{abc}_l ,
\end{equation*}
where $X^{abc}_l$ is the tail tensor~\eqref{t3:eq:X}. The hat recalls that
$\hat g_{ij}$ is \emph{not} the inverse of $g^{ij}$, and $\hat\Gamma_{ijk}$ is
not a Christoffel symbol of the first kind: the first two indices of
$\hat\Gamma_{ijk}$ are the two upper indices of $\Gamma^{ij}_k$, in the same
order, and the third one is its lower index. In particular, no symmetry
of $\Gamma^{ij}_k$ with respect to $i,j$ is ever used: $\hat\Gamma_{ijk}$ and
$\hat\Gamma_{jik}$ are different in general.

All contractions among these tensors are written explicitly by means of
the inverse Monge metric $f^{ij}$, as in $f^{rs}c_{ril}c_{sjk}$: the indices
of $c_{ijk}$, $\hat g_{ij}$, $\hat\Gamma_{ijk}$ and of the tensors
$\sigma_{ijk}$, $Y_{ijk}$, $Q_{ijkl}$ defined below are never raised. We
recall that $c^r_{jk}=f^{rs}c_{sjk}$ are the coefficients of the flat
connection $\nabla[c]$ of Subsection~\ref{sec:third-order}, and that, by the
definition of $c_{ijk}$, $f^{ia}f^{jb}c_{abk}=c^{ji}_k$, with the two upper
indices exchanged. We shall use
the following identities, valid for the Hamiltonian operator $R$ in
Doyle--Pot\"emin form:
\begin{gather}
  \label{t3:eq:d1}
  f_{ij,l}=-c_{ijl}-c_{jil},\qquad f^{ij}{}_{,l}=c^{ij}_l+c^{ji}_l,\qquad
  c_{ijk}=-c_{ikj},\\
  \label{t3:eq:d2}
  c_{ijk,l}=-f^{rs}c_{ril}\,c_{sjk},\\
  \label{t3:eq:d3}
  Y_{ijk}:=c_{ijk}+c_{jki}+c_{kij}=0,\\
  \label{t3:eq:d4}
  Q_{mnkl}:=f^{rs}\big(c_{rml}\,c_{snk}+c_{rnl}\,c_{skm}+c_{rkl}\,c_{smn}\big)=0 .
\end{gather}
The last identity follows by differentiating~\eqref{t3:eq:d3} and
using~\eqref{t3:eq:d2}. Moreover, $g^{ij}_{,l}=\Gamma^{ij}_l+\Gamma^{ji}_l$
(Hamiltonian property of $P$) and \eqref{eq:L17c} give, together
with~\eqref{t3:eq:d1},
\begin{gather}
  \label{t3:eq:d5}
  \hat g_{ij,l}=\hat\Gamma_{ijl}+\hat\Gamma_{jil}
  -f^{rs}\big(c_{isl}+c_{sil}\big)\hat g_{rj}
  -f^{rs}\big(c_{jsl}+c_{sjl}\big)\hat g_{ir},\\
  \label{t3:eq:d6}
  \hat\Gamma_{ijp,l}=f^{rs}\Big(\hat\Gamma_{pjr}\,c_{isl}
  -c_{ips}\,\hat\Gamma_{rjl}
  -\big(c_{isl}+c_{sil}\big)\hat\Gamma_{rjp}
  -\big(c_{jsl}+c_{sjl}\big)\hat\Gamma_{irp}\Big)-\hat X_{ijpl}.
\end{gather}

With all indices lowered, condition~\eqref{eq:L17a} reads $A_{ijp}=0$, where
\begin{equation*}
  A_{ijp}:=\hat\Gamma_{ijp}-\hat\Gamma_{pji};
\end{equation*}
here the second upper index of $\Gamma$ is exchanged with the \emph{lower}
one, which is meaningful only after lowering, while the two upper indices
are never exchanged.

Condition~\eqref{eq:L17b} reads $B_{ijp}=0$, where
\begin{equation*}
  B_{ijp}:=\hat\Gamma_{ijp}-\hat\Gamma_{jip}+\hat\Gamma_{pji}-\hat\Gamma_{jpi}+K_{ijp},
  \qquad
  K_{ijp}:=f^{rs}\Big(\big(c_{ips}+c_{pis}\big)\hat g_{rj}
  -c_{jps}\,\hat g_{ri}-c_{jis}\,\hat g_{rp}\Big).
\end{equation*}

Condition~\eqref{eq:L17d} reads $E_{ijpl}=0$, where $E_{ijpl}$ is the
left-hand side of~\eqref{eq:L17d} with all indices lowered. Using the
identity
$f_{ia}f_{jb}c^{ab}_{k,l}=f^{rs}\big(c_{isl}\,c_{jrk}+c_{sil}\,c_{jrk}
+c_{jsl}\,c_{rik}\big)$, which follows from~\eqref{t3:eq:d1}
and~\eqref{t3:eq:d2}, we obtain
\begin{equation*}
  E_{ijpl}=T_{ijpl}-T_{pjil},
\end{equation*}
where
\begin{align*}
  T_{ijpl}={}&+2f^{ar}\hat\Gamma_{jir}c_{pal} -f^{ar}\hat\Gamma_{ijr}c_{pal} +f^{ar}\hat\Gamma_{prl}c_{iaj} +f^{ar}\hat\Gamma_{pir}c_{ajl} \\
&+f^{ar}f^{bs}c_{jas}c_{prl}\hat g_{bi} +f^{ar}f^{bs}c_{ial}c_{prb}\hat g_{sj} -f^{ar}f^{bs}c_{asj}c_{prl}\hat g_{bi} +f^{ar}f^{bs}c_{ajl}c_{prb}\hat g_{si} \\
  &+\hat X_{ipjl}
\end{align*}
(for the tail terms we used $\hat X_{jipl}=\hat X_{pijl}$, see~\eqref{t3:eq:X}).

\begin{lemma}\label{t3:lem:sigma}
  Conditions \eqref{eq:L17a} and \eqref{eq:L17b} hold if and only if
  \begin{equation}
    \label{t3:eq:sigmaK}
    \hat\Gamma_{ijp}=\sigma_{ijp}-\tfrac13K_{ijp}
  \end{equation}
  for a totally symmetric tensor $\sigma_{ijp}$.
\end{lemma}
\begin{proof}
  The tensor $K_{ijp}$ is symmetric with respect to $i$, $p$ and its cyclic
  sum vanishes, as one checks directly. By \eqref{eq:L17a}, the array
  $\hat\Gamma_{ijp}$ is symmetric with respect to its first and third
  index; write $\hat\Gamma=\sigma+\mu$, where $\sigma$ is the
  totally symmetric part and $\mu$ is symmetric in its first and third
  index with vanishing cyclic sum (this is a decomposition of the
  three-index array $\hat\Gamma_{ijp}$, not an assumption on $\Gamma^{ij}_k$). Then $\hat\Gamma_{ijp}-\hat\Gamma_{jip}+\hat\Gamma_{pji}-\hat\Gamma_{jpi}
  =2\mu_{ijp}-\mu_{jip}-\mu_{jpi}=3\mu_{ijp}$, because
  $\mu_{jpi}=\mu_{ipj}$ and $\mu_{ijp}+\mu_{jpi}+\mu_{pij}=0$ give
  $\mu_{jip}+\mu_{jpi}=\mu_{pij}+\mu_{jpi}=-\mu_{ijp}$. Hence \eqref{eq:L17b} is equivalent to
  $3\mu_{ijp}+K_{ijp}=0$. The converse is immediate.
\end{proof}

From now on we assume \eqref{eq:L17a}, \eqref{eq:L17b}, \eqref{eq:L17c}, so that~\eqref{t3:eq:sigmaK} holds
identically in $u$; in particular,
\begin{equation*}
  \sigma_{ijp,l}=\hat\Gamma_{ijp,l}+\tfrac13K_{ijp,l} .
\end{equation*}

\begin{lemma}\label{t3:lem:Z}
  Computing $\hat\Gamma_{ijp,l}$ by~\eqref{t3:eq:d6} and $K_{ijp,l}$
  by~\eqref{t3:eq:d1}, \eqref{t3:eq:d2}, \eqref{t3:eq:d5}, substituting~\eqref{t3:eq:sigmaK},
  and simplifying the result by means of the identities~\eqref{t3:eq:d3}
  and~\eqref{t3:eq:d4}, one obtains
  \begin{align*}
    \sigma_{ijp,l}={}&-f^{ar}\sigma_{rip}c_{ajl} -f^{ar}\sigma_{rjp}c_{ail} -f^{ar}\sigma_{rip}c_{jal} \\
&+\tfrac{2}{3}f^{ar}\sigma_{ril}c_{jap} +\tfrac{2}{3}f^{ar}\sigma_{rlp}c_{jai} +\tfrac{1}{3}f^{ar}\sigma_{rjl}c_{aip} \\
&-\tfrac{1}{3}f^{ar}\sigma_{rjl}c_{pai} +\tfrac{4}{9}f^{ar}f^{bs}c_{alp}c_{jbi}\hat g_{rs} -\tfrac{1}{3}f^{ar}f^{bs}c_{ail}c_{jrb}\hat g_{sp} \\
&+\tfrac{1}{3}f^{ar}f^{bs}c_{abi}c_{jrl}\hat g_{sp} +\tfrac{1}{3}f^{ar}f^{bs}c_{abp}c_{jrl}\hat g_{si} +\tfrac{1}{3}f^{ar}f^{bs}c_{abp}c_{sil}\hat g_{rj} \\
&-\tfrac{1}{3}f^{ar}f^{bs}c_{iap}c_{jbl}\hat g_{rs} +\tfrac{2}{9}f^{ar}f^{bs}c_{abl}c_{pri}\hat g_{sj} -\tfrac{2}{9}f^{ar}f^{bs}c_{ial}c_{jbp}\hat g_{rs} \\
&-\tfrac{2}{9}f^{ar}f^{bs}c_{jai}c_{pbl}\hat g_{rs} -\tfrac{2}{9}f^{ar}f^{bs}c_{iap}c_{lrb}\hat g_{sj} +\tfrac{1}{9}f^{ar}f^{bs}c_{jai}c_{prb}\hat g_{sl} \\
&+\tfrac{1}{9}f^{ar}f^{bs}c_{iab}c_{jrp}\hat g_{sl} -\tfrac{1}{9}f^{ar}f^{bs}c_{jap}c_{lrb}\hat g_{si} -\tfrac{1}{9}f^{ar}f^{bs}c_{jai}c_{lrb}\hat g_{sp} \\
&+\tfrac{1}{9}f^{ar}f^{bs}c_{abj}c_{isp}\hat g_{rl} +\tfrac{1}{9}f^{ar}f^{bs}c_{aip}c_{jrb}\hat g_{sl} -\tfrac{1}{9}f^{ar}f^{bs}c_{abi}c_{jrp}\hat g_{sl} \\
&+\tfrac{1}{9}f^{ar}f^{bs}c_{abj}c_{pri}\hat g_{sl} -\tfrac{1}{9}f^{ar}f^{bs}c_{abp}c_{jri}\hat g_{sl} -\tfrac{1}{9}f^{ar}f^{bs}c_{iap}c_{lbj}\hat g_{rs} \\
&-\tfrac{1}{9}f^{ar}f^{bs}c_{laj}c_{pbi}\hat g_{rs} -\tfrac{1}{9}f^{ar}f^{bs}c_{ail}c_{jbp}\hat g_{rs} +\tfrac{1}{9}f^{ar}f^{bs}c_{abl}c_{psi}\hat g_{rj}
    \\
    &-\hat X_{ijpl}.
  \end{align*}
  Similarly, substituting~\eqref{t3:eq:sigmaK} into $E_{ijpl}$ and
  using~\eqref{t3:eq:d3}, \eqref{t3:eq:d4},
  \begin{equation*}
    E_{ijpl}=\tilde T_{ijpl}-\tilde T_{pjil},
  \end{equation*}
  where
  \begin{align*}
    \tilde T_{ijpl}={}&f^{ar}\sigma_{rij}c_{pal} -f^{ar}\sigma_{ril}c_{paj} +\tfrac{1}{3}f^{ar}f^{bs}c_{abi}c_{prj}\hat g_{sl} \\
    &-\tfrac{1}{3}f^{ar}f^{bs}c_{abi}c_{prl}\hat g_{sj} +\tfrac{1}{3}f^{ar}f^{bs}c_{jai}c_{lbp}\hat g_{rs} +\tfrac{1}{3}f^{ar}f^{bs}c_{aij}c_{blp}\hat g_{rs} \\
    &-\tfrac{1}{3}f^{ar}f^{bs}c_{ajl}c_{irb}\hat g_{sp} -\tfrac{1}{3}f^{ar}f^{bs}c_{abl}c_{jri}\hat g_{sp} +\tfrac{1}{3}f^{ar}f^{bs}c_{abj}c_{lri}\hat g_{sp} \\
    &-\tfrac{1}{6}f^{ar}f^{bs}c_{aip}c_{bjl}\hat g_{rs} \\
    &+\hat X_{ipjl}.
  \end{align*}
\end{lemma}

In Lemma~\ref{t3:lem:Z}, the tensor $\tilde T$ differs from the tensor $T$
introduced above (computed with~\eqref{t3:eq:sigmaK}) by terms which are
symmetric with respect to $i$, $p$ and hence do not contribute to $E$.
Besides the symmetry of $\sigma$ and $\hat g$, the formulas of the Lemma use
all the identities~\eqref{t3:eq:d1}--\eqref{t3:eq:d4} on $c$; using only the
antisymmetry $c_{ijk}=-c_{ikj}$ (and not~\eqref{t3:eq:d3}, \eqref{t3:eq:d4})
the formula for $\sigma_{ijp,l}$ would contain $33$ terms instead of $30$.

\begin{lemma}\label{t3:lem:key}
  If~\eqref{t3:eq:d3} and~\eqref{t3:eq:d4} hold, then
  \begin{equation}
    \label{t3:eq:key}
    E_{ijpl}=\tfrac23\big(\sigma_{ipj,l}-\sigma_{pij,l}+\sigma_{jip,l}-\sigma_{jpi,l}\big)
    +\tfrac12\big(\sigma_{jlp,i}-\sigma_{ljp,i}+\sigma_{lji,p}-\sigma_{jli,p}\big),
  \end{equation}
  where each derivative $\sigma_{abc,d}$ on the right-hand side is given by the
  formula of Lemma~\ref{t3:lem:Z}, with the free indices $i,j,p,l$ renamed
  $a,b,c,d$.
\end{lemma}
\begin{proof}
  \emph{Tail-free part.} Substituting the formula of Lemma~\ref{t3:lem:Z} into
  the right-hand side of~\eqref{t3:eq:key} and simplifying by means of the
  identities $Y=0$ and $Q=0$ of~\eqref{t3:eq:d3} and~\eqref{t3:eq:d4}, one
  obtains the tail-free part of $\tilde T_{ijpl}-\tilde T_{pjil}$, that is, of
  $E_{ijpl}$.

  \emph{Tails.} The tail part of $\sigma_{abc,d}$ is $-\hat X_{abcd}$. The tensor
  $\hat X_{abcd}$ is symmetric with respect to $a,c$ and with respect to $b,d$;
  moreover $\hat X_{abcd}=\hat X_{badc}$, since $c^{\alpha\beta}=c^{\beta\alpha}$.
  Hence $\hat X_{ipjl}=\hat X_{jpil}$ and $\hat X_{jipl}=\hat X_{pijl}$, so that
  the tail part of the first bracket in~\eqref{t3:eq:key} vanishes, while
  $\hat X_{ljip}=\hat X_{jlpi}=\hat X_{jipl}$ and
  $\hat X_{ljpi}=\hat X_{jlip}=\hat X_{ipjl}$, so that the tail part of the
  second bracket is $-2(\hat X_{jipl}-\hat X_{ipjl})$. The tail part of the
  right-hand side of~\eqref{t3:eq:key} is therefore
  $\hat X_{ipjl}-\hat X_{jipl}$, which is the tail part of $E_{ijpl}$.
\end{proof}

\begin{theorem}\label{t3:th:direct}\label{t3:cor:final}
  Let $P$ and $R$ be Hamiltonian and let the tails of $P$ be Hamiltonian
  systems of $R$. If \eqref{eq:L17a}, \eqref{eq:L17b} and \eqref{eq:L17c}
  hold, then \eqref{eq:L17d} holds. Consequently, $P$ and $R$ are compatible
  if and only if the tails of $P$ are Hamiltonian systems of $R$ and
  conditions~\eqref{eq:L17a}, \eqref{eq:L17b}, \eqref{eq:L17c} hold:
  condition~\eqref{eq:L17d} can be dropped from
  Theorems~\ref{th:L-compat} and~\ref{th:L-structure}, while~\eqref{eq:L17b}
  cannot (Example~\ref{t3:prop:17b}).
\end{theorem}
\begin{proof}
  By Lemma~\ref{t3:lem:sigma}, $\sigma_{ijp}$ is totally symmetric for every
  value of $u$, hence so is $\sigma_{ijp,l}$ with respect to $i,j,p$. In each
  bracket on the right-hand side of~\eqref{t3:eq:key} the terms cancel in
  pairs, because they differ only by a permutation of the first three indices. Therefore Lemma~\ref{t3:lem:key} yields $E=0$.
\end{proof}

\section{Projective geometry of compatible pairs}
\label{part:geometry}

Except for Subsection~\ref{sr:sec:ferapontov}, where projective reciprocal
transformations are applied to compatible pairs, all the results of this
Section are statements about constant tensors on
$\mathbb{R}^{n+1}$ and about their behaviour under $\mathrm{GL}(n+1)$; the language
of line geometry is used only to interpret them, according to
Table~\ref{tab:dictionary}.

We denote by $e(u)\in\mathbb{R}^{n+1}$ the
vector of homogeneous coordinates of the point $u$ (that is, $e=(1,u)$ in
the second-order case and $e=(u,1)$ in the third-order case), and, for
$X\in\mathbb{R}^n$, by $\hat X\in\mathbb{R}^{n+1}$ the vector with vanishing
affine component, so that $e(u+X)=e(u)+\hat X$; $p=e\wedge\widehat{\mathrm du}$ is
the Pl\"ucker vector of the line through $u$ with direction $\mathrm du$. The
objects of the dictionary appear as follows.
\begin{itemize}
\item \emph{Second order.} The operator $R$ is described by the three-form
  $\omega_\eta$, through $\eta(X,Y)=\omega_\eta(e,\hat X,\hat Y)$
  (Lemma~\ref{lem:eta-omega}); a Hamiltonian flux $V$ of $R$, and in
  particular every tail of $P$, by a two-form $\mathcal{A}$, through
  $\eta(X,V)=\mathcal{A}(e,\hat X)$~\eqref{eq:linear-complex}; the Monge
  metric $f_{ab}=\eta_{ai}\eta_{bj}g^{ij}$ of a compatible pair by a quadratic form in
  $p$ (Theorem~\ref{th:quadratic-complex}).
\item \emph{Third order.} The operator $R$ is described by its Monge
  metric, \emph{i.e.} by the two-forms $\Omega^\alpha$ of its coframe,
  $\psi^\alpha(X)=\Omega^\alpha(\hat X,e)$, together with $\phi_{\alpha\beta}$
  (Subsection~\ref{t3:sec:proj}); a Hamiltonian flux $V$ by one-forms
  $z^\gamma$, through $\psi^\gamma(V)=z^\gamma(e)$; the metric of a
  compatible $P$ in the coframe by the symmetric bilinear forms
  $\mathcal{Q}^{\alpha\beta}$, through $Q^{\alpha\beta}(u)=
  \mathcal{Q}^{\alpha\beta}(e,e)$.
\item \emph{Projective reciprocal transformations} map all these objects
  into objects of the same nature, through a linear map $L$ of
  $\mathbb{R}^{n+1}$ (Subsection~\ref{sec:proj-covariance}).
\end{itemize}

\subsection{The second-order case}
\label{sec:projective}

By Corollary~\ref{cor:tails} and by~\eqref{eq:linear-complex}, every function
$W^i_\alpha$ defines the linear line complex
\begin{equation*}
  \mathcal{A}_\alpha(p)=\tfrac12\mathcal{A}_{\alpha BC}p^{BC}
  =(A_{\alpha bk}u^k+B_{\alpha b})\mathrm du^b .
\end{equation*}
Similarly, by Theorem~\ref{th:structure}, for every $j=1,\ldots,n$ the flux
$r^{ij}=\eta^{ik}Z^j_k$ defines the linear line complex
\begin{equation*}
  \zeta^j(p)=\tfrac12\mathcal{Z}^j_{BC}p^{BC}=Z^j_b\,\mathrm du^b,
  \qquad \mathcal{Z}^j_{hb}=A^j_{bh},\quad \mathcal{Z}^j_{0b}=B^j_b .
\end{equation*}
We collect the $n$ linear complexes $\zeta^j$ into the linear map
\begin{equation*}
  \hat Z\colon\wedge^2\mathbb{R}^{n+1}\to\mathbb{R}^{n+1},\qquad
  \hat Z(p)=(0,\zeta^1(p),\ldots,\zeta^n(p)),
\end{equation*}
which we call a vector-valued linear line complex.

\begin{theorem}\label{th:quadratic-complex}
  Let $P$ and $R$ be compatible. Then the Monge metric
  $f_{ab}=\eta_{ai}\eta_{bj}g^{ij}$ defines the quadratic line complex
  \begin{equation}
    \label{eq:5}
    f(p) := f_{ab}\,\mathrm du^a\mathrm du^b
    = 2\,\big\langle i_p\omega_\eta,\hat Z(p)\big\rangle
    - c^{\alpha\beta}\mathcal{A}_\alpha(p)\mathcal{A}_\beta(p),
  \end{equation}
  where $\langle\cdot,\cdot\rangle$ is the natural pairing between
  $(\mathbb{R}^{n+1})^*$ and $\mathbb{R}^{n+1}$. The right-hand side is a
  quadratic form in the Pl\"ucker coordinates of the line. Moreover, the first
  summand depends on $\hat Z(p)$ only modulo the two-plane spanned by $e$
  and~$e'$.
\end{theorem}
\begin{proof}
  By~\eqref{eq:42} and~\eqref{eq:6} we have
  \begin{equation*}
    f_{ab}\,\mathrm du^a\mathrm du^b=2(\eta_{bj}\mathrm du^b)(Z^j_a \mathrm du^a)
    -c^{\alpha\beta}\mathcal{A}_\alpha(p)\mathcal{A}_\beta(p).
  \end{equation*}
  By Lemma~\ref{lem:eta-omega}, $\eta_{bj}\mathrm du^b=(i_p\omega_\eta)_j$, and
  $Z^j_a\mathrm du^a=\zeta^j(p)$; hence
  $(\eta_{bj}\mathrm du^b)(Z^j_a\mathrm du^a)=\langle i_p\omega_\eta,\hat Z(p)\rangle$. Both
  $i_p\omega_\eta$ and $\hat Z(p)$ are linear in $p$, and the last statement
  follows from Lemma~\ref{lem:eta-omega}.
\end{proof}

\subsection{The third-order case}
\label{sec:third-geometry}\label{t3:sec:proj}

We keep the notation and conventions of Subsection~\ref{t3:sec:direct}: $\hat g_{ij}$,
$\hat\Gamma_{ijk}$, $c_{ijk}$ have all indices lowered with $f_{ij}$, and
all contractions are written explicitly by means of $f^{ij}$.

Write the Monge metric as $f_{ij}=\phi_{\alpha\beta}\psi^\alpha_i\psi^\beta_j$,
$\psi^\alpha_i=\psi^\alpha_{ik}u^k+\omega^\alpha_i$, and let
$V=\mathbb{R}^{n+1}$, with the affine coordinate in the last place. To each $\alpha$ we associate the
$2$-form $\Omega^\alpha\in\Lambda^2V^*$ with components
$\Omega^\alpha_{ik}=\psi^\alpha_{ik}$, $\Omega^\alpha_{k,n+1}=\omega^\alpha_k$, and to
an affine function $Z^\gamma=\theta^\gamma_ku^k+\xi^\gamma$ the $1$-form
$z^\gamma\in V^*$ with components $(\theta^\gamma_k,\xi^\gamma)$. Then a direct
comparison of components shows:
\begin{itemize}
\item conditions \eqref{eq:L2a}, \eqref{eq:L2b} are equivalent to
  $\phi_{\beta\gamma}\Omega^\beta\wedge \Omega^\gamma=0$ in $\Lambda^4V^*$
  (components $ijkl$ and $ijk\,n{+}1$, respectively), i.e.\ $\phi$ lies in
  the kernel of $S^2\langle\Omega^\alpha\rangle\to\Lambda^4V^*$;
\item conditions \eqref{eq:L5a}, \eqref{eq:L5b} are equivalent to
  $\phi_{\beta\gamma}\Omega^\beta\wedge z^\gamma=0$ in $\Lambda^3V^*$
  (components $ijk$ and $ik\,n{+}1$, respectively).
\end{itemize}
Thus Hamiltonian fluxes of $R$ correspond to the solutions $z$ of a linear
equation, obtained from the equation $\phi_{\beta\gamma}\Omega^\beta\wedge
\Omega^\gamma=0$ defining $R$ by replacing one of the two factors $\Omega$
with $z$; both equations are manifestly covariant under $SL(n+1)$. By the
structure formula, conditions \eqref{eq:L17a} and \eqref{eq:L17c} say that
every column $r^{\cdot j}$ of the first-order operator is given by such a
solution.

By Theorem~\ref{th:L-structure}, the metric of a first-order operator
compatible with $R$ can be written as
\begin{equation}
  \label{t3:eq:gQ}
  g^{ij}=\psi^i_\alpha Q^{\alpha\beta}\psi^j_\beta,\qquad
  Q^{\alpha\beta}=Z^{\alpha j}\psi^\beta_j+\psi^\alpha_iZ^{\beta i}
  -c^{\gamma\delta}Z^\alpha_\gamma Z^\beta_\delta ,
\end{equation}
where $(\psi^i_\alpha)$ is the inverse of $(\psi^\alpha_i)$. The components
$Q^{\alpha\beta}=\psi^\alpha_i\psi^\beta_jg^{ij}$ of $g$ in the flat coframe
of~$\nabla[c]$ are quadratic polynomials in $u$; $Q$ plays the role of the
Monge metric $f_{ab}=\eta_{ai}\eta_{bj}g^{ij}$ of the second-order case.

\subsection{Projective reciprocal transformations of compatible pairs}
\label{sr:sec:ferapontov}

In this Subsection we apply the results of Section~\ref{part:recip} to the
compatible pairs studied in Sections~\ref{part:second} and~\ref{part:third}.
We use the notation of Subsection~\ref{sr:sec:ferop}: $P$ is a Hamiltonian
operator of Ferapontov type~\eqref{sr:eq:Pfer}, its tails are
$W^i_\alpha=\varpi^i_{\alpha s}u^s_x$, and their potentials (the functions
$W^i_\alpha$ of Corollary~\ref{cor:tails}) are denoted by $V^i_\alpha$.

Let $R$ be a homogeneous Hamiltonian operator of order $2$ or $3$ in
Doyle--Pot\"emin canonical form, $R=\Dx\circ S\circ\Dx$, with
$S^{ij}=\eta^{ij}$ (order $2$) or $S^{ij}=f^{ij}\Dx+c^{ij}_ku^k_x$
(order $3$), in the notation of Sections~\ref{part:second} and~\ref{part:third}, and assume
that $P$ and $R$ are compatible: $[P,R]=0$.

By Theorem~\ref{th:allcond} and
Corollary~\ref{cor:tails} (order $2$), and by Theorem~\ref{th:L-compat}
(order $3$), the tails are total derivatives of
fluxes of Hamiltonian systems of conservation laws of~$R$:
\begin{equation}\label{sr:eq:tails-cl}
  W_\alpha=\Dx V_\alpha,\qquad V_\alpha=V_\alpha(u).
\end{equation}
Moreover, by the structure formulae (formula~\eqref{eq:Pstruct}, after
Theorem~\ref{th:structure}, for order $2$, and
Theorem~\ref{th:L-structure} for order $3$) there is a matrix $r^{ij}(u)$
such that, for every $j$, $(r^{ij})_i$ is the flux of a Hamiltonian system of
$R$, and
\begin{equation}\label{sr:eq:structure}
  g^{ij}=r^{ij}+r^{ji}-c^{\alpha\beta}V^i_\alpha V^j_\beta,\qquad
  \Gamma^{ij}_k=r^{ij}_{,k}-c^{\alpha\beta}V^i_{\alpha,k}V^j_\beta .
\end{equation}

We stress that, for a single operator, projective reciprocal
transformations~\eqref{sr:eq:projective} are not intrinsically defined: they
refer to a choice of affine coordinates $u$. Here these are the flat
coordinates of $R$.

For a projective reciprocal transformation~\eqref{sr:eq:projective} we
have $B=a^0$ and $\ell_B(X)=a^0_jX^j$, with constant coefficients $a^0_j$, so
that the operator $\cD$ of~\eqref{sr:eq:cD} and its adjoint are
\begin{equation}\label{sr:eq:cD-proj}
  (\cD X)^i=a^0\,Q^i_{,k}X^k-Q^i_x\,\partial_x^{-1}(a^0_jX^j),\qquad
  (\cD^*\tpsi)_i=a^0\,Q^k_{,i}\tpsi_k+a^0_i\,\partial_x^{-1}(Q^k_x\tpsi_k),\qquad
  Q^i_x=a^0\,Q^i_y .
\end{equation}

\begin{lemma}\label{sr:lem:Dproj}
  For a projective reciprocal transformation, put $M^i_k:=a^0Q^i_{,k}$, that is,
  $M^i_k=a^i_k-Q^ia^0_k$.
  Then, for every vector $X$ and covector $\tpsi$,
  \[
    \tfrac1{a^0}\big(\cD(\Dx X)\big)^i=\Dy\big(M^i_kX^k\big),\qquad
    \Dx\big((\cD^*\tpsi)_k\big)=M^j_k\,\Dx\tpsi_j,\qquad
    (\cD^*\tpsi)_k=M^j_k\tpsi_j+a^0_k\,\partial_y^{-1}(Q^j_y\tpsi_j) .
  \]
  In particular, for a vector-valued function $F=F(u)$, putting
  \begin{equation}\label{sr:eq:GF}
    G_F^i:=M^i_kF^k=a^i_kF^k-Q^i\,a^0_kF^k,
  \end{equation}
  we have $\frac1{a^0}\cD(\Dx F)=\Dy G_F$: total derivatives of functions of $u$
  are mapped into total derivatives of functions of $w$.
\end{lemma}

\begin{proof}
  By~\eqref{sr:eq:cD-proj},
  $\frac1{a^0}\big(\cD(\Dx X)\big)^i=Q^i_{,k}\Dx X^k-Q^i_y\,a^0_jX^j$, and
  $\Dy(M^i_kX^k)=\frac1{a^0}\big(M^i_k\Dx X^k-Q^i_x\,a^0_kX^k\big)$ is the same
  expression, because $M^i_k=a^0Q^i_{,k}$, $\Dx M^i_k=-Q^i_xa^0_k$ and
  $Q^i_x=a^0Q^i_y$. The second identity is the adjoint of the first one,
  written as $\cD^i_k\circ\Dx=\Dx\circ M^i_k$. The third
  is~\eqref{sr:eq:cD-proj}, since $a^0Q^j_{,k}=M^j_k$, $Q^j_x=a^0Q^j_y$ and
  $\partial_x^{-1}\circ a^0=\partial_y^{-1}$.
\end{proof}

By~\eqref{sr:eq:tails-cl} and Corollary~\ref{sr:cor:projFer}, every
projective reciprocal transformation maps $P$ into a weakly nonlocal
Hamiltonian operator of Ferapontov type: here the compatibility with $R$
enters only through~\eqref{sr:eq:tails-cl}, which makes the tails
conservative in the flat coordinates of $R$. The structure
formula~\eqref{sr:eq:structure} gives more: it allows us to write $P$ in
the factorized form~\eqref{sr:eq:factor} of Lemma~\ref{sr:lem:factor}
below, from which the tails of $\tilde P$ and its structure formula are
obtained explicitly.

\begin{lemma}\label{sr:lem:factor}
  Let $r^{ij}$ and $V^i_\alpha$ be functions of $u$ and $(c^{\alpha\beta})$
  a constant symmetric matrix. Then
  \begin{equation}\label{sr:eq:factor}
    \Dx\circ r^{ij}+r^{ji}\circ\Dx
    -c^{\alpha\beta}\,\Dx\circ V^i_\alpha\,\partial_x^{-1}\circ V^j_\beta\circ\Dx
  \end{equation}
  are the components of the operator of Ferapontov type~\eqref{sr:eq:Pfer} with
  \[
    g^{ij}=r^{ij}+r^{ji}-c^{\alpha\beta}V^i_\alpha V^j_\beta,\qquad
    \Gamma^{ij}_k=r^{ij}_{,k}-c^{\alpha\beta}V^i_{\alpha,k}V^j_\beta,\qquad
    W_\alpha=\Dx V_\alpha .
  \]
  In particular, by~\eqref{sr:eq:tails-cl} and~\eqref{sr:eq:structure}, an
  operator $P$ compatible with $R$ is of the form~\eqref{sr:eq:factor}.
\end{lemma}

\begin{proof}
  We have $\Dx(r^{ij}\psi_j)+r^{ji}\Dx\psi_j=(r^{ij}+r^{ji})\psi_{j,x}+r^{ij}_{,k}u^k_x\psi_j$.
  Moreover, since $\partial_x^{-1}(V^j_\beta\psi_{j,x})=V^j_\beta\psi_j
  -\partial_x^{-1}\big((\Dx V^j_\beta)\psi_j\big)$,
  \[
    \Dx\big(V^i_\alpha\,\partial_x^{-1}(V^j_\beta\psi_{j,x})\big)
    =V^i_\alpha V^j_\beta\psi_{j,x}+V^i_{\alpha,k}u^k_x\,V^j_\beta\psi_j
    -\Dx V^i_\alpha\,\partial_x^{-1}\big((\Dx V^j_\beta)\psi_j\big).
  \]
  Collecting the terms with $\psi_x$, with $\psi$ and the nonlocal ones gives
  the claim.
\end{proof}

Since
$\frac1{a^0}\cD^i_k\circ\Dx=\Dy\circ M^i_k$ (Lemma~\ref{sr:lem:Dproj}), the outer
derivatives absorb the nonlocal part of $\cD$. For local operators ($c=0$)
the computation below reduces to the transformation formula
of~\cite[Proposition~2.8]{lorenzoni23:_miura_poiss} (see
also~\cite{FerapontovPavlov2003}), and the two tails involving $w$
in~\eqref{sr:eq:Ptilde} are those found there.

\begin{theorem}\label{sr:thm:ferapontov}
  Let $P$ be a first-order homogeneous Hamiltonian operator of Ferapontov
  type~\eqref{sr:eq:Pfer}, compatible with a homogeneous Hamiltonian operator
  $R$ of order $2$ or $3$ in Doyle--Pot\"emin canonical form. Let $\tilde P$,
  $\tilde R$ be their expressions after the projective reciprocal
  transformation~\eqref{sr:eq:projective}. Then:
  \begin{enumerate}
  \item $\tilde R$ is a homogeneous Hamiltonian operator of the same order in
    Doyle--Pot\"emin form;
  \item $\tilde P$ is a first-order homogeneous Hamiltonian operator of
    Ferapontov type, explicitly
    \begin{equation}\label{sr:eq:Ptilde}
      \tilde P=\tilde P_{\mathrm{loc}}
      +c^{\alpha\beta}\,\Dy G_\alpha\,\partial_y^{-1}\circ\Dy G_\beta
      +\Dy G_r\,\partial_y^{-1}\circ\Dy w
      +\Dy w\,\partial_y^{-1}\circ\Dy G_r ,
    \end{equation}
    where $\tilde P_{\mathrm{loc}}$ is a local first-order operator with
    metric $\tilde g^{ij}=(a^0)^2Q^i_{,k}Q^j_{,l}g^{kl}$~\eqref{sr:eq:gtilde},
    $G_\alpha:=G_{V_\alpha}$, and $G_r:=G_F$ for $F^i=r^{ij}a^0_j$, the matrix
    $r$ being that of the structure formula~\eqref{sr:eq:structure}; in
    particular, all the tails of $\tilde P$ are total $y$-derivatives of
    functions of $w$;
  \item $\tilde P$ and $\tilde R$ are compatible.
  \end{enumerate}
\end{theorem}

\begin{proof}
  \emph{Item 1.} By the projective-reciprocal invariance of the
  Doyle--Pot\"emin form~\cite[Theorem~5.1]{lorenzoni23:_miura_poiss}, $\tilde R=\Dy\circ\tilde S\circ\Dy$ with
  $\tilde S^{ij}=\frac1{a^0}\,(a^0)^2Q^i_{,k}\circ S^{kl}\circ(a^0)^2Q^j_{,l}$; $\tilde R$ is
  local, homogeneous of the same order, and non-degenerate. By
  Theorem~\ref{sr:thm:main} with $J_1=J_2=R$, $[\tilde R,\tilde R]$ corresponds
  to $[R,R]=0$, so $\tilde R$ is Hamiltonian.

  \emph{Item 2: the form of $\tilde P$.} By~\eqref{sr:eq:bv},
  $\tilde P=\frac1B\cD P\cD^*$. By Lemma~\ref{sr:lem:factor}, $P=K-K^*-\Dx\circ N\circ\Dx$ with
  $K^{ij}:=\Dx\circ r^{ij}$, $(K^*)^{ij}=-r^{ji}\circ\Dx$ and
  $N^{ij}:=c^{\alpha\beta}V^i_\alpha\,\partial_x^{-1}\circ V^j_\beta$.
  For every operator $A$ in the independent variable $x$, the adjoint of
  $\frac1B\cD A\cD^*$ with respect to $\mathrm dy$ is $\frac1B\cD A^*\cD^*$,
  by~\eqref{sr:eq:pairing}; here $A^*$ is the adjoint of $A$ with respect to
  $x$, that is, with respect to $dx$, while the outer adjoint is taken with
  respect to the new independent variable $y$. By
  Lemma~\ref{sr:lem:Dproj}, with $G^i_\alpha=M^i_kV^k_\alpha$ and $G^i_r=M^i_kF^k$,
  $F^k=r^{kj}a^0_j$ (see~\eqref{sr:eq:GF}), we have, putting
  $\hat r^{ij}:=M^i_kM^j_lr^{kl}$,
  $M^i_kr^{kl}(\cD^*\tpsi)_l=\hat r^{ij}\tpsi_j+G^i_r\,\partial_y^{-1}(w^j_y\tpsi_j)$ and
  \begin{gather*}
    \big(\frac1B\cD K\cD^*\big)^{ij}=\Dy\circ M^i_kr^{kl}\circ(\cD^*)_l{}^j
    =\Dy\circ\hat r^{ij}+\Dy\circ G^i_r\,\partial_y^{-1}\circ w^j_y,\\
    \big(\frac1B\cD\,\Dx\circ N\circ\Dx\,\cD^*\big)^{ij}
    =\Dy\circ M^i_kN^{kl}M^j_l\circ B\,\Dy
    =c^{\alpha\beta}\,\Dy\circ G^i_\alpha\,\partial_y^{-1}\circ G^j_\beta\circ\Dy ,
  \end{gather*}
  where we used $\partial_x^{-1}\circ B=\partial_y^{-1}$. Hence
  \[
    \tilde P^{ij}=\Dy\circ\hat r^{ij}+\hat r^{ji}\circ\Dy
    +\Dy\circ G^i_r\,\partial_y^{-1}\circ w^j_y-w^i_y\,\partial_y^{-1}\circ G^j_r\circ\Dy
    -c^{\alpha\beta}\,\Dy\circ G^i_\alpha\,\partial_y^{-1}\circ G^j_\beta\circ\Dy .
  \]
  The two middle terms become
  \begin{align*}
    \Dy\circ G^i_r\,\partial_y^{-1}\circ w^j_y
    &=\Dy\circ G^i_rw^j-\Dy\circ G^i_r\,\partial_y^{-1}\circ w^j\circ\Dy,\\
    w^i_y\,\partial_y^{-1}\circ G^j_r\circ\Dy
    &=\Dy\circ w^i\,\partial_y^{-1}\circ G^j_r\circ\Dy-w^iG^j_r\circ\Dy,
  \end{align*}
  so that their difference is
  $\Dy\circ G^i_rw^j+w^iG^j_r\circ\Dy
  -\Dy\circ\big(G^i_r\,\partial_y^{-1}\circ w^j+w^i\,\partial_y^{-1}\circ G^j_r\big)\circ\Dy$.
  Therefore
  \[
    \tilde P^{ij}=\Dy\circ\tilde r^{ij}+\tilde r^{ji}\circ\Dy
    -\tilde c^{\mu\nu}\,\Dy\circ\tilde G^i_\mu\,\partial_y^{-1}\circ\tilde G^j_\nu\circ\Dy,
    \qquad \tilde r^{ij}:=\hat r^{ij}+G^i_r\,w^j,
  \]
  with $(\tilde G_\mu)=(G_\alpha,w,G_r)$ and
  $\tilde c=\operatorname{diag}\big(c,\left(\begin{smallmatrix}0&1\\1&0
  \end{smallmatrix}\right)\big)$. By Lemma~\ref{sr:lem:factor} in the new
  coordinates, $\tilde P$ is of Ferapontov type with
  tails~\eqref{sr:eq:Ptilde}, and its metric is
  \begin{equation}\label{sr:eq:gtilde}
    \tilde g^{ij}=\tilde r^{ij}+\tilde r^{ji}-\tilde c^{\mu\nu}\tilde G^i_\mu\tilde G^j_\nu
    =M^i_kM^j_lg^{kl}=(a^0)^2\,Q^i_{,k}Q^j_{,l}\,g^{kl},
  \end{equation}
  which is non-degenerate. (If the $\tilde G_\mu$ are linearly dependent
  over $\mathbb{R}$, one rewrites the tail in a basis of their span; the
  resulting matrix is still constant and symmetric, and it can be made
  non-degenerate by discarding its kernel.)

  \emph{Item 2: the Hamiltonian property, and item 3.} Since the tails of
  $P$ are total derivatives~\eqref{sr:eq:tails-cl}, $\tilde P$ is a
  Hamiltonian operator of Ferapontov type by Corollary~\ref{sr:cor:projFer}
  (that is, by Theorem~\ref{sr:prop:general}). Since $\tilde P$ and $\tilde R$
  are weakly nonlocal, Theorem~\ref{sr:thm:main} applies with $J_1=P$,
  $J_2=R$: the trivector $[\tilde P,\tilde R]$ corresponds to
  $[P,R]=0$ through~\eqref{sr:eq:components}, hence $\tilde P$ and $\tilde R$
  are compatible. Since $\tilde P$ is Hamiltonian, in a
  representation with linearly independent tails and non-degenerate
  $\tilde c$, its coefficients fulfil the conditions of Ferapontov
  (Subsection~\ref{sec:first-order-hamilt}).
\end{proof}

\subsection{Projective covariance of the geometric data}
\label{sec:proj-covariance}

The geometric objects of Subsections~\ref{sec:projective}
and~\ref{sec:third-geometry} are not arbitrary tensors on
$\mathbb{R}^{n+1}$: each of them encodes a property of Hamiltonian operators
or of their compatibility. The three-form $\omega_\eta$, or the two-forms
$\Omega^\alpha$ subject to $\phi_{\beta\gamma}\Omega^\beta\wedge\Omega^\gamma=0$,
encode the fact that $R$ is a Hamiltonian operator in Doyle--Pot\"emin form;
the linear complexes $\mathcal{A}$, or the one-forms $z$ subject to
$\phi_{\beta\gamma}\Omega^\beta\wedge z^\gamma=0$, encode the fact that a
flux defines a Hamiltonian system of conservation laws of $R$; the quadratic
line complex~\eqref{eq:5}, or the matrix of quadrics $Q$ of
Theorem~\ref{th:L-structure}, encodes the metric of a first-order operator
compatible with $R$, through the structure formula.

All these properties are statements about Hamiltonian operators, their
Hamiltonian systems and the vanishing of Schouten brackets. By
Theorem~\ref{sr:thm:main}, the Schouten bracket transforms as a trivector
under Miura-reciprocal transformations, provided that the transformed
bivectors are again weakly nonlocal; by Theorem~\ref{sr:thm:ferapontov} this
is the case for a compatible pair $(P,R)$ and a projective reciprocal
transformation~\eqref{sr:eq:projective}. Hence $\tilde R$ is again a
Hamiltonian operator in Doyle--Pot\"emin form of the same order, $\tilde P$
is again a Hamiltonian operator of Ferapontov type compatible with $\tilde R$,
and the tails of $\tilde P$ are again Hamiltonian systems of conservation
laws of~$\tilde R$ (by Theorem~\ref{thm:A} or~\ref{thm:B}). Therefore the
geometric objects attached to $(\tilde P,\tilde R)$ are of the same nature as
those attached to $(P,R)$: a three-form, or two-forms with the same matrix~$\phi$ 
fulfilling the same quadratic relation, for~$\tilde R$; linear
complexes, or one-forms, for the Hamiltonian fluxes of~$\tilde R$, and in
particular for the tails of~$\tilde P$; a quadratic line complex of the
form~\eqref{eq:5}, or a matrix of quadrics as in
Theorem~\ref{th:L-structure}, for the metric of $\tilde P$. No new type of
object appears: the only change is in the number of tails, since $\tilde P$
has the two additional tails $\Dy w$ and $\Dy G_r$ of~\eqref{sr:eq:Ptilde},
which contribute two further terms to the structure formula.

Moreover, the transformation~\eqref{sr:eq:projective} is induced by the
linear map $L=(a^I_J)$ of $\mathbb{R}^{n+1}$, which acts on homogeneous
coordinates by $a^I_J\,e^J(u)=a^0(u)\,e^I(\tilde u)$, and the relations that
characterise the objects above, such as
$\phi_{\beta\gamma}\Omega^\beta\wedge\Omega^\gamma=0$ and
$\phi_{\beta\gamma}\Omega^\beta\wedge z^\gamma=0$, are covariant under
$\mathrm{GL}(n+1)$. Accordingly, the objects attached to $(\tilde P,\tilde R)$ are
obtained from those attached to $(P,R)$ by the natural action
$L_*$ of $L$ on forms, $(L_*\mu)(x_1,\ldots)=\mu(L^{-1}x_1,\ldots)$; this
can be checked directly from the transformation rules of the leading
coefficients of $R$ and of the metric~\eqref{sr:eq:gtilde}. In this sense
the projective invariance of compatible pairs (Theorem~\ref{thm:D}) is the
analytic counterpart of the projective nature of the geometric data.

We end this Subsection with a table that compares the projective-geometric
objects, and the main results, in the second- and third-order cases
(Table~\ref{tab:comparison}).

\begin{table}[ht]
\centering
\small
\renewcommand{\arraystretch}{1.3}
\begin{tabular}{>{\raggedright\arraybackslash}p{0.22\textwidth}|>{\raggedright\arraybackslash}p{0.35\textwidth}|>{\raggedright\arraybackslash}p{0.35\textwidth}}
  & second order, $R=\ddx{}\eta\ddx{}$ & third order,
    $R=\ddx{}(f\ddx{}+c\,u_x)\ddx{}$\\
  \hline
  projective datum of $R$ & three-form $\omega_\eta$; linear line congruence
    $X_\omega$~\eqref{eq:3} & Monge metric $f$; quadratic line complex,
    $\phi_{\beta\gamma}\Omega^\beta\wedge\Omega^\gamma=0$\\
  linear coframe & $\eta_{ij}$ & $\psi^\alpha_i$\\
  first derivatives of the coframe & three-form $T_{ijk}$ & torsion
    $c_{ijk}$ of $\nabla[c]$\\
  Hamiltonian fluxes of~$R$ & linear line complexes $Z_b\,\mathrm du^b$
    (Cor.~\ref{cor:tails}) & $1$-forms $z$ with
    $\phi_{\beta\gamma}\Omega^\beta\wedge z^\gamma=0$\\
  metric of $P$ in the coframe & $f_{ab}=\eta_{ai}\eta_{bj}g^{ij}$, a Monge metric
    (Prop.~\ref{th:Monge}) & $Q^{\alpha\beta}=\psi^\alpha_i\psi^\beta_jg^{ij}$
    (Thm.~\ref{th:L-structure})\\
  independent condition & \eqref{eq:26}
    (Ex.~\ref{prop:independence}) & \eqref{eq:L17b}
    (Ex.~\ref{t3:prop:17b})\\
  projective invariance & \multicolumn{2}{c}{Theorem~\ref{sr:thm:ferapontov}}
\end{tabular}
\caption{Second- and third-order cases compared.}
\label{tab:comparison}
\end{table}

\section*{Acknowledgements and disclosure of AI assistance}

The authors acknowledge the contribution of Claude Opus~5.5 (Anthropic), an
AI model that was used as a research assistant during the preparation of this
paper.

The authors
take full responsibility for the mathematical content, the interpretation of
the results, and the final text.


\small
\begin{thebibliography}{10}

\bibitem{balandin01:_poiss}
A.~V. Balandin and G.~V. Potemin.
\newblock On non-degenerate differential-geometric {P}oisson brackets of third
  order.
\newblock {\em Russian Math. Surveys}, 56(5):976--977, 2001.

\bibitem{KrasilshchikVinogradov:SCLDEqMP}
A.~V. Bocharov, V.~N. Chetverikov, S.~V. Duzhin, N.~G. Khor{\cprime}kova, I.~S.
  Krasil{\cprime}shchik, A.~V. Samokhin, Yu.~N. Torkhov, A.~M. Verbovetsky, and
  A.~M. Vinogradov.
\newblock {\em Symmetries and Conservation Laws for Differential Equations of
  Mathematical Physics}.
\newblock Amer. Math. Soc., 1999.
\newblock I. S. Krasil{\cprime}shchik and A. M. Vinogradov editors.

\bibitem{bolsinov:_applic_nijen_iii}
A.~V. Bolsinov, A.~Yu. Konyaev, and V.~S. Matveev.
\newblock Applications of {N}ijenhuis geometry {III}: {F}robenius pencils and
  compatible non-homogeneous {P}oisson structures.
\newblock {\em J. Geom. Anal.}, 33:193, 2023, DOI:
  \url{https://doi.org/10.1007/s12220-023-01237-6}, arXiv:
  \url{https://arxiv.org/abs/2112.09471}.

\bibitem{m.20:_weakl_poiss}
M.~Casati, P.~Lorenzoni, D.~Valeri, and R.~Vitolo.
\newblock Weakly nonlocal {P}oisson brackets: tools, examples, computations.
\newblock {\em Computer Physics Communications}, 274:108284, 2022.
\newblock DOI: 10.1016/j.cpc.2022.108284, arXiv:2101.06467.

\bibitem{CLV19}
M.~Casati, P.~Lorenzoni, and R.~Vitolo.
\newblock Three computational approaches to weakly nonlocal {P}oisson brackets.
\newblock {\em Stud. Appl. Math.}, 144(4):412--448, 2020.
\newblock DOI: 10.1111/sapm.12302, arXiv:1903.08204.

\bibitem{DePoiFaenziMezzettiRanestad2017}
P.~De~Poi, D.~Faenzi, E.~Mezzetti, and K.~Ranestad.
\newblock Fano congruences of index~3 and alternating 3-forms.
\newblock {\em Ann. Inst. Fourier (Grenoble)}, 67(5):2099--2165, 2017.
\newblock arXiv:1606.04715.

\bibitem{Dorfman}
I.~Ya. Dorfman.
\newblock {\em Dirac Structures and Integrability of Nonlinear Evolution
  Equations}.
\newblock Nonlinear Science: Theory and Applications. John Wiley \& Sons,
  Chichester, 1993.

\bibitem{doyle93:_differ_poiss}
P.~W. Doyle.
\newblock Differential geometric {P}oisson bivectors in one space variable.
\newblock {\em J. Mathematical Phys.}, 34(4):1314--1338, 1993.

\bibitem{dubrovin01:_normal_pdes_froben_gromov_witten}
B.~Dubrovin and Y.~Zhang.
\newblock Normal forms of integrable {PDE}s, {F}robenius manifolds and
  {G}romov--{W}itten invariants, 2001.
\newblock Preprint, arXiv:math/0108160.

\bibitem{DubrovinNovikov:PBHT}
B.~A. Dubrovin and S.~P. Novikov.
\newblock Poisson brackets of hydrodynamic type.
\newblock {\em Soviet Math. Dokl.}, 30:651--654, 1984.
\newblock \url{http://www.mi-ras.ru/~snovikov/88.pdf}.

\bibitem{ferapontov91:_nloc_hamil}
E.~V. Ferapontov.
\newblock Differential geometry of nonlocal {H}amiltonian operators of
  hydrodynamic type.
\newblock {\em Funktsional. Anal. i Prilozhen.}, 25(3):37--48, 1991.
\newblock In Russian; translated in Funct. Anal. Appl. 25 (1991), no.~3,
  195--204.

\bibitem{F95:_nl_ho}
E.~V. Ferapontov.
\newblock Nonlocal {H}amiltonian operators of hydrodynamic type: differential
  geometry and applications.
\newblock {\em Amer. Math. Soc. Transl.}, 170(2):33--58, 1995.

\bibitem{FerapontovPavlov2003}
E.~V. Ferapontov and M.~V. Pavlov.
\newblock Reciprocal transformations of {H}amiltonian operators of hydrodynamic
  type: nonlocal {H}amiltonian formalism for linearly degenerate systems.
\newblock {\em J. Math. Phys.}, 44(3):1150--1172, 2003.
\newblock arXiv:nlin/0212026.

\bibitem{FPV14}
E.~V. Ferapontov, M.~V. Pavlov, and R.~F. Vitolo.
\newblock Projective-geometric aspects of homogeneous third-order {H}amiltonian
  operators.
\newblock {\em J. Geom. Phys.}, 85:16--28, 2014.
\newblock DOI: 10.1016/j.geomphys.2014.05.027, arXiv:1401.7235.

\bibitem{FPV16}
E.~V. Ferapontov, M.~V. Pavlov, and R.~F. Vitolo.
\newblock Towards the classification of homogeneous third-order {H}amiltonian
  operators.
\newblock {\em Int. Math. Res. Not.}, 22:6829--6855, 2016.
\newblock arXiv:1508.02752.

\bibitem{FPV17:_system_cl}
E.~V. Ferapontov, M.~V. Pavlov, and R.~F. Vitolo.
\newblock Systems of conservation laws with third-order {H}amiltonian
  structures.
\newblock {\em Lett. Math. Phys.}, 108(6):1525--1550, 2018.
\newblock arXiv:1703.06173.

\bibitem{GubbiottivanGeemenVergallo2024}
G.~Gubbiotti, B.~van Geemen, and P.~Vergallo.
\newblock Line geometry of pairs of second-order {H}amiltonian operators and
  quasilinear systems.
\newblock {\em Proceedings of the Royal Society A: Mathematical, Physical and
  Engineering Sciences}, 480(2303):20240280, 2024.
\newblock DOI: 10.1098/rspa.2024.0280.

\bibitem{KerstenKrasilshchikVerbovetsky:HOpC}
P.~Kersten, I.~Krasil{\cprime}shchik, and A.~Verbovetsky.
\newblock Hamiltonian operators and $\ell^*$-coverings.
\newblock {\em J. Geom. Phys.}, 50:273--302, 2004.
\newblock arXiv:math/0304245.

\bibitem{konyaev:_geomet_poiss}
A.~Yu. Konyaev.
\newblock Geometry of inhomogeneous {P}oisson brackets, multicomponent {H}arry
  {D}ym hierarchies and multicomponent {H}unter--{S}axton equations.
\newblock {\em Russ. J. Math. Phys.}, 29:518--541, 2022, DOI:
  \url{https://doi.org/10.1134/S1061920822040100}, arXiv:
  \url{https://arxiv.org/abs/2112.05635}.

\bibitem{LiuZhang2011}
Si-Qi Liu and Youjin Zhang.
\newblock Jacobi structures of evolutionary partial differential equations.
\newblock {\em Adv. Math.}, 227(1):73--130, 2011.
\newblock arXiv:0910.2085.

\bibitem{LorenzoniOpanasenkoVitolo2026}
P.~Lorenzoni, S.~Opanasenko, and R.~Vitolo.
\newblock Compatible pairs of {H}amiltonian operators of the first and third
  orders.
\newblock {\em J. Phys. A: Math. Theor.}, 59:255202, 2026.
\newblock DOI: 10.1088/1751-8121/ae751d, arXiv:2602.14739.

\bibitem{LorenzoniSavoldiVitolo2018}
P.~Lorenzoni, A.~Savoldi, and R.~Vitolo.
\newblock Bi-{H}amiltonian systems of {K}d{V} type.
\newblock {\em J. Phys. A: Math. Theor.}, 51:045202, 2018.

\bibitem{lorenzoni23:_miura_poiss}
P.~Lorenzoni, S.~Shadrin, and R.~Vitolo.
\newblock Miura-reciprocal transformations and localizable {P}oisson pencils.
\newblock {\em Nonlinearity}, 37:025001, 2024.
\newblock arXiv:2301.04475.

\bibitem{LorenzoniVitolo2020}
P.~Lorenzoni and R.~Vitolo.
\newblock Weakly nonlocal {P}oisson brackets, {S}chouten brackets and
  supermanifolds.
\newblock {\em J. Geom. Phys.}, 149:103573, 2020.
\newblock arXiv:1909.07695.

\bibitem{LorenzoniVitolo2023}
P.~Lorenzoni and R.~Vitolo.
\newblock Projective-geometric aspects of bi-{H}amiltonian structures of {K}d{V}
  type.
\newblock In I.~S. Krasil{\cprime}shchik, A.~B. Sossinsky, and A.~M.
  Verbovetsky, editors, {\em Alexandre {V}inogradov Memorial Conference on
  Diffieties, Cohomological Physics, and Other Animals}, volume 788 of {\em
  Contemp. Math.}, pages 165--178. Amer. Math. Soc., 2023.
\newblock DOI: 10.1090/conm/788/15825.

\bibitem{LorenzoniVitolo2024}
P.~Lorenzoni and R.~Vitolo.
\newblock Bi-{H}amiltonian structures of {K}d{V} type, cyclic {F}robenius
  algebrae and {M}onge metrics.
\newblock {\em J. Phys. A: Math. Theor.}, 57:485202, 2024.
\newblock DOI: 10.1088/1751-8121/ad8fe6, arXiv:2311.13932.

\bibitem{Magri:SMInHEq}
F.~Magri.
\newblock A simple model of the integrable {H}amiltonian equation.
\newblock {\em J. Math. Phys.}, 19:1156--1162, 1978.

\bibitem{Olver}
P.~J. Olver.
\newblock {\em Applications of {L}ie Groups to Differential Equations}.
\newblock Graduate Texts in Mathematics 107. Springer, New York, second
  edition, 1993.

\bibitem{potemin86:_poiss}
G.~V. Potemin.
\newblock On {P}oisson brackets of differential-geometric type.
\newblock {\em Soviet Math. Dokl.}, 33(1), 1986.

\bibitem{potemin97:_poiss}
G.~V. Potemin.
\newblock On third-order {P}oisson brackets of differential geometry.
\newblock {\em Russian Math. Surveys}, 52:617--618, 1997.

\bibitem{vergallo20:_homog_hamil}
P.~Vergallo and R.~Vitolo.
\newblock Homogeneous {H}amiltonian operators and the theory of coverings.
\newblock {\em Differential Geom. Appl.}, 75:101713, 2021.
\newblock arXiv:2007.15294.

\bibitem{vergallo22:_projec_hamil}
P.~Vergallo and R.~Vitolo.
\newblock Projective geometry of homogeneous second order {H}amiltonian
  operators.
\newblock {\em Nonlinearity}, 36:5311, 2023, DOI:
  \url{https://doi.org/10.1088/1361-6544/acf269}, arXiv:
  \url{https://arxiv.org/abs/2203.04237}.

\bibitem{ZongWangZhang2026}
H.~Zong, Z.~Wang, and Y.~Zhang.
\newblock Integrable couplings and bi-{H}amiltonian structures of generalized
  isospectral-nonisospectral {C}-{K}d{V} hierarchies.
\newblock {\em J. Appl. Anal. Comput.}, 16(3):1367--1400, 2026, DOI:
  \url{https://doi.org/10.11948/20250130}.

\end{thebibliography}
\end{document}